\documentclass[onecolumn]{IEEEtran}
\usepackage{amssymb,amsfonts,amsmath,amsthm}
\usepackage{graphicx}
\usepackage{overpic}
\usepackage{subfigure}
\usepackage{color}
\usepackage{cases}
\usepackage{enumerate}
\usepackage{framed}
\definecolor{shadecolor}{rgb}{0.92,0.92,0.92}
\usepackage{listings}
\usepackage{float}
\usepackage{mathrsfs}
\usepackage[top=1.0in, bottom=1.08in, left=0.75in, right=0.75in]{geometry}
\usepackage{pgf}
\usepackage{tikz}
\usetikzlibrary{arrows, automata, positioning, calc, shapes}
\usepackage{comment}
\usepackage[numbers,sort&compress]{natbib}
\usepackage[hidelinks]{hyperref}
\usepackage{bm} 
\usepackage[ruled,linesnumbered]{algorithm2e}
\usepackage{multirow}
\usepackage[normalem]{ulem}

\newtheorem{theorem}{Theorem}

\newtheorem{example}{Example}
\newtheorem{definition}{Definition}
\newtheorem{lemma}{Lemma}

\newtheorem{remark}{Remark}
\newtheorem{construction}{Construction}
\newtheorem{problem}{Problem}
\newtheorem{proposition}{Proposition}

\newtheorem{corollary}{Corollary}

\ExplSyntaxOn

\clist_map_inline:nn
  {A,B,C,D,E,F,G,H,I,J,K,L,M,N,O,P,Q,R,S,T,U,V,W,X,Y,Z}
  {
    \cs_new:cpn { s#1 }  { \mathscr{#1} }
    \cs_new:cpn { c#1 }  { \mathcal{#1} }
    \cs_new:cpn { bb#1 } { \mathbb{#1} }
  }

\clist_map_inline:nn
  {a,b,c,d,e,g,h,i,j,k,l,n,o,p,q,r,s,t,u,v,w,x,y,z}
  {
    \cs_new:cpn { b#1 } { \bm{#1} }
  }

\cs_new:Npn \bbf { \bm{f} }
\cs_new:Npn \bbm { \bm{m} }

\ExplSyntaxOff

\newcommand{\qbin}[2]{\genfrac{[}{]}{0pt}{}{#1}{#2}_q}

\title{Random Sampling PIR for Coded DNA Storage}
\author{Chen Wang, Natalia Silberstein, and Eitan Yaakobi
\thanks{This research was partially funded by the European Union (DiDAX, 101115134). Views and opinions expressed are however those of the authors only and do not necessarily reflect those of the European Union or the European Research Council Executive Agency. Neither the European Union nor the granting authority can be held responsible for them. This research was also partially supported in part by the Israel Science Foundation (ISF) Grant 2462/24. The research of C. Wang was supported in part at the Technion by a fellowship from the Lady Davis Foundation.}
\thanks{Chen~Wang, Natalia~Silberstein, and Eitan~Yaakobi are with the Department of Computer Science, Technion --- Israel Institute of Technology, Haifa 3200003, Israel (e-mails:~\href{mailto:cwang@campus.technion.ac.il}{cwang@campus.technion.ac.il}, \href{mailto:natalys@cs.technion.ac.il}{natalys@cs.technion.ac.il}, \href{mailto:yaakobi@cs.technion.ac.il}{yaakobi@cs.technion.ac.il})}}
\date{\today}
\allowdisplaybreaks
\begin{document}
\maketitle

\begin{abstract}
In DNA storage, reads from unordered pools of synthetic strands are commonly modeled as uniform random samples with replacement. We extend sequential random sampling DNA private information retrieval (SRS DNA PIR) from a single uncoded server to $s \geq 1$ non-colluding servers with replicated coded storage. Each server stores the same $n$ files obtained by encoding $k$ information files with a rank-$k$ generator matrix $G \in \bbF_q^{k \times n}$. To retrieve a uniformly chosen information file while protecting its identity, the user adaptively decides which server to query and when to stop. The download cost is the expected total number of queries. The privacy leakage is the maximum mutual information between the desired file index and the response sequence of any individual server, including its length, with zero leakage corresponding to perfect privacy.

With a single server, perfect privacy requires full recovery. We derive a lower bound on the download cost in terms of privacy leakage for every $G$. For systematic maximum distance separable (MDS) codes and $q$-ary simplex codes, we derive achievable cost--leakage tradeoffs and compute the exact leakage at minimum cost. In the MDS case, the ratio of this leakage to the index entropy $\log k$ is asymptotically equivalent to the code rate $k/n$ as $k \to \infty$. When $k = 2$, we characterize the optimal tradeoff both for a fixed $G$ and over all generator matrices of arbitrary length. With multiple servers, our perfectly private schemes are asymptotically optimal for every fixed $G$ as $s \to \infty$. For a download cost of $k + o(1)$, we characterize the asymptotic number of servers required by our MDS construction at all code rates and show that two servers are necessary and sufficient for simplex codes over any fixed finite field.
\end{abstract}

\section{Introduction}

The continued growth of digital data has motivated the search for new storage media~\cite{rydning2022worldwide}. The high information density and long-term durability of DNA make it a promising medium for archival storage~\cite{church2012next,goldman2013towards}. In a typical DNA storage system, digital data are encoded into DNA sequences. The corresponding strands are synthesized and stored in an unordered pool containing many copies of each strand. To reconstruct the data, a user sequences strands sampled from the pool. Without selective access, the user can identify a strand by its index after sequencing but cannot choose which strand to read next. Some sequences may be read repeatedly before others appear even once. The readout process is commonly modeled as uniform random sampling with replacement~\cite{daniella2023cover}. Since sequencing remains a major bottleneck in DNA storage~\cite{anavy2019data,erlich2017dna,organick2018random,yazdi2017portable}, a central question is how many reads are needed on average to recover the entire database~\cite{bodur2025random,bertuzzo2025coverage,abraham2024covering} or a single desired file~\cite{gruica2024combinatorial,gruica2024geometry}.

Retrieving a single file also raises a privacy concern. Even when the contents of an archive are public, the choice of a particular document may reveal the interests of the user. Private information retrieval (PIR), introduced by Chor \emph{et al.}~\cite{chor1998private}, enables a user to retrieve a file without revealing its index to any individual server. Subsequent work has studied the communication complexity of PIR~\cite{dvir2016pir,ghasemi2025improved}, the storage overhead of coded schemes~\cite{fazeli2015codes}, and the achievable rates and capacity of PIR for replicated and coded databases~\cite{sun2017capacity,banawan2018capacity,zhang2019general}. Conventional PIR protocols typically require servers to access specific database entries and compute responses to user queries. In the random sampling model, however, the DNA pool serves as a passive storage medium, and the server cannot perform computations on the stored data. Instead, each query simply returns a strand sampled uniformly at random from the pool. Although the user never specifies which strand to read, the server may still infer the desired file index from the sequence of responses and the point at which the user stops sampling.

To enable private retrieval under these physical constraints, Wang \emph{et al.}~\cite{wang2026sequential} introduced sequential random sampling DNA PIR (SRS DNA PIR) for a single server storing $k$ uncoded information files. The user seeks a uniformly chosen information file $X$ among the $k$ files. Each query returns one file sampled uniformly with replacement, and the user decides after each response whether to continue or stop. The \emph{download cost} is the expected number of queries, and the \emph{privacy leakage} is the mutual information between the desired file index and the response sequence. Two stopping strategies illustrate the tradeoff between these quantities. Stopping at the first occurrence of $X$ achieves the minimum download cost of $k$, but the final response identifies $X$ and leaks $\log k$ bits. Waiting until all $k$ files have appeared makes the response sequence independent of $X$. This achieves perfect privacy at a cost of $kH_k$, where $H_k$ is the $k$-th harmonic number. Subsequent work~\cite{wang2026sequentialcolluding} extended SRS DNA PIR to a setting in which an uncoded database is partitioned among multiple colluding servers. Erdo{\u{g}}an \emph{et al.}~\cite{erdougan2026private} studied a related model with two replicated servers. Their model allows selective access via biochemical primers but precludes computation within the storage containers.

The gap between $k$ and $kH_k$ in the uncoded single-server setting motivates us to investigate how coding and replication can reduce the cost of private retrieval. Without privacy constraints, linear coding can reduce the expected number of reads needed for both single-file recovery~\cite{boruchovsky2025making,wang2026randomisit} and full recovery~\cite{daniella2023cover,kong2026coverage,gross2026optimal}. Coding can also limit what the server learns from the stopping decision. Since a single read may make several information files recoverable simultaneously, stopping as soon as the desired file becomes recoverable need not reveal its identity. Furthermore, replicating the encoded database across non-colluding servers, as in conventional PIR~\cite{sun2017capacity}, allows the user to combine reads from different servers while each server observes only its own responses. This may enable perfectly private retrieval without requiring full recovery.

We therefore extend SRS DNA PIR to replicated coded storage. In our setting, a rank-$k$ generator matrix $G \in \bbF_q^{k \times n}$ encodes $k$ information files $\bx = (x_1,\ldots,x_k)$ into $n$ stored files $\by = \bx G$. Each of the $s \geq 1$ non-colluding servers stores an identical copy of $\by$. To recover a uniformly chosen information file $X$, the user queries one server at a time. The selected server samples a stored file uniformly with replacement and returns it together with its index. After each response, the user either stops or selects the next server based on the reads collected so far. The download cost is the expected total number of queries across all servers. The privacy leakage is the maximum mutual information between the desired file index and the response sequence observed by any individual server. Perfect privacy requires each such sequence, including its length, to be independent of $X$.

A single server observes every response and can rule out any information file that remains unrecoverable when the user stops. Perfect privacy therefore requires enough reads to recover all $k$ information files. As shown in Theorem~\ref{thm:single_full}, the minimum cost under perfect privacy equals the expected full-recovery time. This makes two families of codes particularly relevant. For fixed $q$ and $k$, systematic maximum distance separable (MDS) codes minimize the full-recovery cost at any length for which they exist~\cite{daniella2023cover}. When the length is unrestricted, $q$-ary simplex codes minimize this cost~\cite{kong2026coverage,gross2026optimal}.

Table~\ref{tab:coding_gain} illustrates the effect of coding for $k = 50$. Without privacy constraints, all three storage configurations have a minimum download cost of $50$. With a single server, perfect privacy increases this cost to nearly $225$ reads for uncoded storage. Encoding the same $50$ files into $100$ files with a systematic MDS code reduces the cost to fewer than $69$ reads. Coding also reduces the number of servers our schemes need to achieve perfect privacy with at most $51$ reads on average.

\begin{table}[t]
\centering
\caption{Perfectly private retrieval of one of $50$ information files}\label{tab:coding_gain}
\renewcommand{\arraystretch}{1.2}
\begin{tabular}{@{}lccccc@{}}
\hline
& & & \multicolumn{3}{c}{Servers sufficient for a cost of at most $51$}\\
\cline{4-6}
& & & Cost bound & \multicolumn{2}{c}{Exact cost formula}\\
\cline{4-4}\cline{5-6}
Storage & Files per server & Cost with one server & One read & One read & Two reads\\
\hline
Uncoded & $50$ & $224.96$ & $270$ & $257$ & $147$\\
Systematic MDS & $100$ & $68.82$ & $81$ & $81$ & $42$\\
Binary simplex & $2^{50} - 1$ & $51.61$ & \multicolumn{3}{c}{$2$}\\
\hline
\end{tabular}
\end{table}

The single-server costs follow from Theorem~\ref{thm:single_full} and~\eqref{eq:all_costs}. In the first two rows, the user requests either one or two reads from each server contacted before the final server. Section~\ref{subsec:systematic_mds_single_read_multiple_servers} derives the corresponding server counts using the bound and the exact cost formula in Theorem~\ref{thm:perfect_private_multiple_servers_recovery_balanced}. The two-server result for the binary simplex code follows from Theorem~\ref{thm:two_servers_simplex_asymptotic}.

Our main results address the following two questions.

\begin{figure}[t]
\centering
\includegraphics[width=0.5\textwidth]{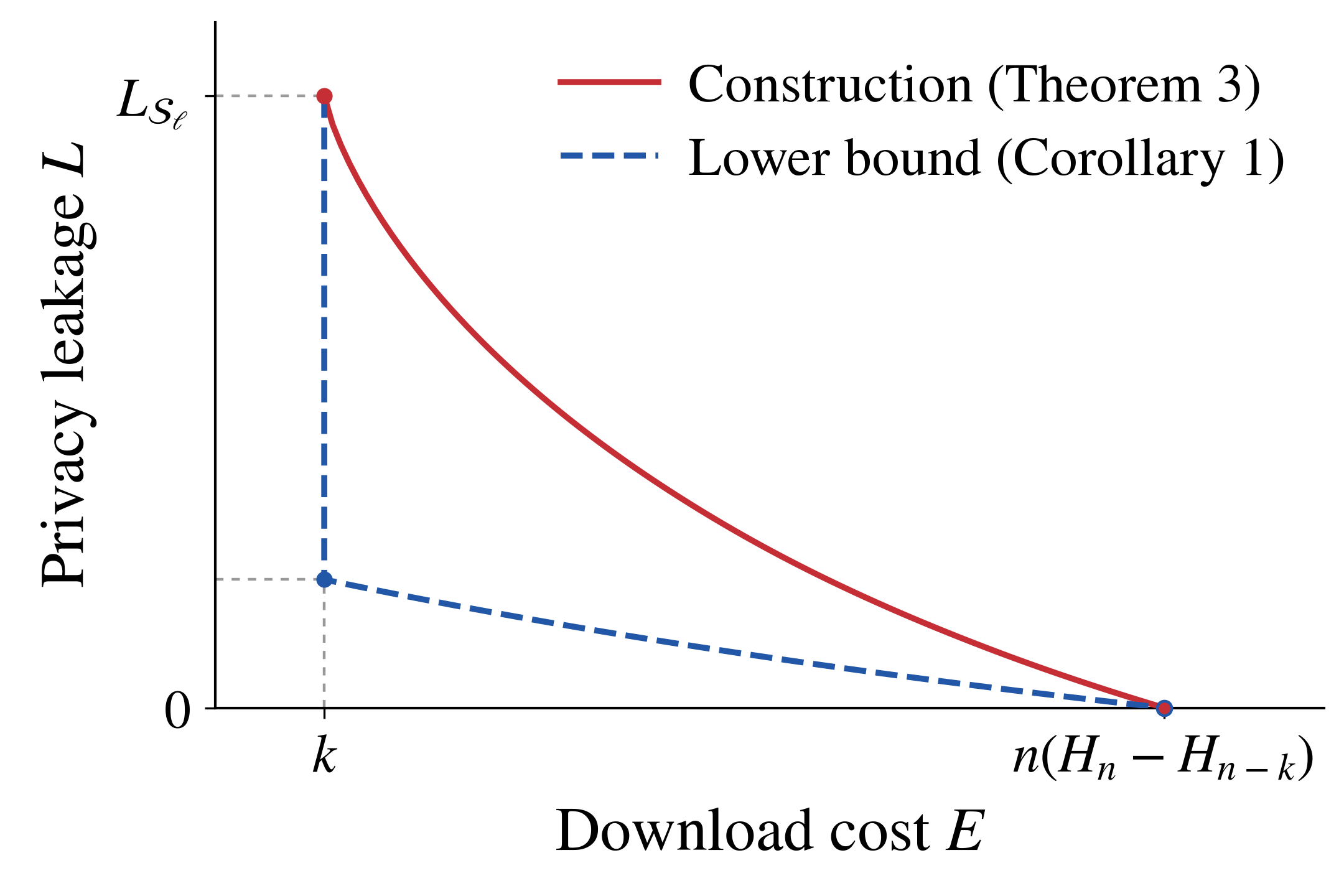}
\caption{Single-server cost--leakage tradeoff for systematic MDS codes. The solid curve represents the achievable tradeoff in Theorem~\ref{thm:randomized_mds_cost_leakage} and the dashed curve represents the lower bound in Corollary~\ref{coro:lower_bound_single_general}. The curves are not drawn to scale.}\label{fig:illustration}
\end{figure}

\begin{enumerate}
\item \textbf{How much can a user save by allowing some privacy leakage with a single server?} We derive a lower bound on the download cost in terms of privacy leakage for every generator matrix $G$. For systematic MDS and simplex codes, we determine the leakage at minimum cost and show how additional reads can reduce it. Figure~\ref{fig:illustration} illustrates the bounds for systematic MDS codes. When $k = 2$, we characterize the optimal cost--leakage tradeoff for every fixed $G$. Allowing $G$ to vary over all code lengths, we also determine the optimal leakage at each feasible download cost. We show how to choose generator matrices that approach this optimum arbitrarily closely.

\item \textbf{How much can multiple servers reduce the cost of perfect privacy?} For any fixed generator matrix $G$, we construct perfectly private schemes and prove that their download cost is asymptotically optimal as the number of servers grows. For systematic MDS codes of arbitrary rate, we determine the asymptotic number of servers our construction needs to approach the minimum cost of $k$. For simplex codes over any fixed finite field, two servers are necessary and sufficient to achieve a download cost of $k + o(1)$ as $k \to \infty$.
\end{enumerate}

Section~\ref{sec:preliminaries} introduces the model and formulates the optimization problems. After establishing a general single-server lower bound in Section~\ref{sec:lower_bound}, we study systematic MDS and simplex codes in Sections~\ref{sec:MDS_SRS} and~\ref{sec:simplex_single_server}, respectively. Section~\ref{sec:two_files} resolves the two-file case. Section~\ref{sec:multiple_servers} addresses perfectly private retrieval with multiple servers, and Section~\ref{sec:conclusion} concludes with open problems.

\section{System Model and Preliminaries}\label{sec:preliminaries}

We first describe the sampling process and the conditions for recovering information files. We then define the observations available to each server and the optimization problems for private retrieval.

\subsection{Notation and Sampling Model}\label{subsec:notations}

For positive integers $m \leq n$, let $[m,n] = \{m,m + 1,\ldots,n\}$ and $[n] = [1,n]$. Let $q$ be a prime power and let $\bbF_q$ denote the field with $q$ elements. Fix integers $1 \leq k \leq n$. For $i \in [k]$, let $\be_i$ denote the $i$-th standard basis vector of $\bbF_q^k$. Write $H_n = \sum_{j = 1}^{n} \frac {1}{j}$ and $H_0 = 0$. For an event $A$, let $\mathbf{1}_A$ be its indicator. We use $\log$ for the base-$2$ logarithm and $\ln$ for the natural logarithm. For vector spaces $U$ and $V$ over the same field, we write $U \leq V$ if $U$ is a subspace of $V$ and $U < V$ if the inclusion is proper. We denote the dimension of $U$ by $\dim U$.

For a nonnegative integer $a$, the falling factorial is defined as $(a)_b = a(a - 1)\cdots(a - b + 1)$ for an integer $1 \leq b \leq a$, with $(a)_0 = 1$ and $(a)_b = 0$ for all integers $b > a$. We use $\binom{a}{b}$ to denote the ordinary binomial coefficient and $\qbin {a}{b}$ to denote the Gaussian binomial coefficient, representing the number of $b$-dimensional subspaces of $\bbF_q^a$. Both ordinary and Gaussian binomial coefficients are zero when their lower index lies outside $\{0,\ldots,a\}$.

We use the standard notation from information theory~\cite{cover2006elements}. For a finite-valued random variable $A$ with distribution $p$, its entropy is $H(A) = -\sum_a p(a) \log p(a)$, with $0 \log 0 = 0$. For a discrete random variable $B$, let $H(A \mid B = b)$ be the entropy of the conditional distribution of $A$ given $B = b$ whenever $\Pr (B = b) > 0$. Then
\[ H(A \mid B) = \sum_{b:~ \Pr (B = b) > 0} \Pr (B = b)H(A \mid B = b),~ I(A;B) = H(A) - H(A \mid B). \]
For a binary variable with success probability $u \in [0,1]$, write $h_2(u) = -u \log u - (1 - u) \log (1 - u)$. We use the fact that $I(A;B) = 0$ exactly when $A$ and $B$ are independent.

In the DNA-based data storage system considered here, the database consists of $k$ information files $\bx = (x_1,\ldots,x_k) \in \bbF_q^k$. A public generator matrix $G = [\bg_1,\ldots,\bg_n] \in \bbF_q^{k \times n}$ of rank $k$ encodes them into $n$ stored files $\by = \bx G$. Each stored file $y_j = \bx\bg_j$ is represented by a DNA strand in an unordered pool. Following~\cite{wang2026sequential}, we model each pool as a random sampling server, where each query returns $(J,y_J)$, where $J$ is drawn independently and uniformly from $[n]$. Sampling is with replacement. 

Let $J_t$ be the index returned on query $t$, and write $R_t = (J_t,y_{J_t})$. For a response sequence $R = (R_1,\ldots,R_t)$, define
\[ \operatorname{span} (R) = \operatorname{span} (\bg_{J_1},\ldots,\bg_{J_t}),~ \operatorname{span} (\emptyset) = \{0\}. \]
When the indices are clear from context, we represent $R$ by either the sequence of sampled columns $(\bg_{J_1},\ldots,\bg_{J_t})$ or the corresponding sequence of stored values $(y_{J_1},\ldots,y_{J_t})$.

The responses determine $x_i$ for every message if and only if $\be_i \in \operatorname{span} (R)$. Indeed, if $\be_i = \sum_{\ell = 1}^{t} a_\ell\bg_{J_\ell}$ for some $a_\ell \in \bbF_q$, then $x_i = \sum_{\ell = 1}^{t} a_\ell y_{J_\ell}$. Conversely, suppose that $\be_i$ lies outside the sampled span. Extend a basis of that span by $\be_i$ and then to a basis of $\bbF_q^k$. There is a row vector $\bz$ whose product with $\be_i$ is $1$ and whose product with every other vector of this basis is zero. Thus $\bz\bg_{J_\ell} = 0$ for all $\ell \in [t]$. The messages $\bx$ and $\bx + \bz$ give the same responses but differ in file $i$.

Let $M(R)$ count the distinct sampled indices and let $D(R)$ count the recoverable information files. Thus,
\[ M(R) = |\{J_1,\ldots,J_t\}|,~ D(R) = |\{i \in [k]:~ \be_i \in \operatorname{span} (R)\}|. \]
The standard basis vectors are linearly independent, so $D(R) \leq \dim \operatorname{span} (R) \leq M(R)$. Distinct indices count separately in $M(R)$ even if their columns coincide.

Consider an infinite sequence of independent uniform draws $J_1,J_2,\ldots$ from $[n]$. Write $R_{\leq t} = (R_1,\ldots,R_t)$ for the first $t$ responses, with $R_{\leq 0} = \emptyset$. The first times at which file $i$ and the entire database become recoverable are
\[ \tau_{\be_i} = \min \{t \geq 0:~ \be_i \in \operatorname{span} (R_{\leq t})\},~ \tau_{\mathrm{all}} = \min \{t \geq 0:~ \operatorname{span} (R_{\leq t}) = \bbF_q^k\}. \]
We define the average and maximum expected recovery times of the information files and the expected full-recovery time by
\[ E_{\mathrm{avg}}[G] = \frac {1}{k} \sum_{i = 1}^{k} \bbE[\tau_{\be_i}],~ E_{\max}[G] = \max_{i \in [k]} \bbE[\tau_{\be_i}],~ E_{\mathrm{all}}[G] = \bbE[\tau_{\mathrm{all}}]. \]
After $r$ distinct indices have appeared, the next draw gives a new index with probability $(n - r)/n$. The expected time to collect all indices is therefore $\sum_{r = 0}^{n - 1} n/(n - r) = nH_n$. Since $G$ has rank $k$, all three costs are at most $nH_n$.

Any two generator matrices of the same code differ by an invertible row transformation. This transformation preserves the rank of each set of columns, so $E_{\mathrm{all}}[G]$ depends only on the code. It can change which standard basis vectors lie in a sampled span. Example~\ref{ex:avg_max_costs} shows how this affects both $E_{\mathrm{avg}}[G]$ and $E_{\max}[G]$.

\begin{example}\label{ex:avg_max_costs}
Over $\bbF_3$, consider the matrices
\[
G_1 = \begin{bmatrix}
1 & 0 & 1\\
0 & 1 & 1
\end{bmatrix},~
G_2 = \begin{bmatrix}
1 & 1 & 2\\
0 & 1 & 1
\end{bmatrix}.
\]
Adding the second row of $G_1$ to its first row gives $G_2$, so the matrices generate the same $[3,2]$ code. Any two columns of either matrix span $\bbF_3^2$. After the first read, each new read has probability $2/3$ of giving a different column. Thus full recovery takes $1 + 3/2 = 5/2$ reads on average.

Suppose $\be_i$ is a column. The first read recovers $x_i$ with probability $1/3$. If the first read misses $\be_i$, the user must wait for a second distinct column. Hence, the expected recovery time is $1 + (2/3)(3/2) = 2$ for each file under $G_1$ and for $x_1$ under $G_2$. Since no column of $G_2$ is proportional to $\be_2$, the recovery time of $x_2$ under $G_2$ equals the full-recovery time. Therefore,
\[ E_{\mathrm{avg}}[G_1] = E_{\max}[G_1] = 2,~ E_{\mathrm{avg}}[G_2] = \frac {9}{4},~ E_{\max}[G_2] = \frac {5}{2}. \]

The same dependence occurs without redundancy. The binary matrices $[\be_1,\be_2]$ and $[\be_1,\be_1 + \be_2]$ both generate $\bbF_2^2$. Sampling any specified column takes two reads on average. Only file $2$ under the second matrix requires both columns, which takes $1 + 2 = 3$ reads on average. Hence the pairs of average and maximum expected recovery times are $(2,2)$ and $(5/2,3)$, respectively.
\end{example}

The next example shows how the user can recover $x_1$ without sampling the column $\be_1$.

\begin{example}\label{exm:random_query}
Let $q = 2$, $k = 2$, $n = 3$, and
\[
G = \begin{bmatrix}
1 & 0 & 1\\
0 & 1 & 1\\
\end{bmatrix}.
\]
The encoded files are $\by = (x_1,x_2,x_1 + x_2)$. Suppose the user wishes to recover $x_1$. A potential response sequence is
\[ \br = (x_2,x_2,x_1 + x_2). \]
Subtracting the first response from the last gives $x_1$. The sampled span is $\operatorname{span} (\be_2,\be_2,\be_1 + \be_2) = \operatorname{span} (\be_1,\be_2)$, so $M(\br) = D(\br) = 2$. File $1$ first becomes recoverable on the third query.
\end{example}

We use two families of codes as benchmarks. A systematic $[n,k]$ MDS code has a generator matrix $G_{\mathrm{MDS}} = [I_k \mid P]$ in which any $k$ columns are linearly independent. A projective point of $\bbF_q^k$ is a one-dimensional subspace. A simplex generator matrix $G_{\mathrm{sim}}$ contains one nonzero representative of each projective point. Since each point contains $q - 1$ nonzero vectors, the simplex code has length $(q^k - 1)/(q - 1)$.

The full-recovery costs of these two families are known~\cite{daniella2023cover,bertuzzo2025coverage}.
\begin{equation}\label{eq:all_costs} E_{\mathrm{all}}[G_{\mathrm{MDS}}] = n(H_n - H_{n - k}),~ E_{\mathrm{all}}[G_{\mathrm{sim}}] = \sum_{r = 0}^{k - 1} \frac {q^k - 1}{q^k - q^r}. \end{equation}
For either matrix, every information file has expected recovery time $k$~\cite{daniella2023cover,gruica2024combinatorialarxiv}. In particular,
\begin{equation}\label{eq:ave_costs} E_{\mathrm{avg}}[G_{\mathrm{MDS}}] = E_{\max}[G_{\mathrm{MDS}}] = E_{\mathrm{avg}}[G_{\mathrm{sim}}] = E_{\max}[G_{\mathrm{sim}}] = k. \end{equation}
For $k \geq 2$, Sections~\ref{sec:MDS_SRS} and~\ref{sec:simplex_single_server} derive these expectations directly for systematic MDS codes and simplex codes, respectively.

For fixed $q,n,k$, full recovery requires at least $k$ distinct indices. An MDS code attains this lower bound on every sample path whenever such a code exists~\cite{daniella2023cover}. For fixed $q,k$ and unrestricted length, the simplex code minimizes $E_{\mathrm{all}}[G]$~\cite{kong2026coverage,gross2026optimal}. More precisely, for independent draws from any distribution on $\bbF_q^k$ with spanning support, the expected time to span the space is at least the simplex cost in~\eqref{eq:all_costs}. Equality holds exactly when the zero vector has probability zero and all projective points have equal probability mass~\cite[Theorem IV.1]{gross2026optimal}. Uniform sampling of column indices induces such a distribution for $G_{\mathrm{sim}}$.

\subsection{Sequential Schemes and Privacy}\label{subsec:privacy}

In sequential random sampling DNA private information retrieval (SRS DNA PIR), the user seeks to recover a desired file while minimizing the download cost and protecting the privacy of its index. The SRS DNA PIR model was introduced in~\cite{wang2026sequential} for a single server storing an uncoded database and extended in~\cite{wang2026sequentialcolluding} to multiple servers storing disjoint portions of an uncoded database. In this work, we introduce linear coding into the SRS DNA PIR model and consider $s \geq 1$ non-colluding servers, each storing an identical copy of the encoded database $\by = \bx G$. Let $X$ denote the desired file, chosen uniformly at random from the $k$ information files. Throughout this paper, we identify each information file with its index in $\bx$, even when different files have identical contents. Privacy concerns only the index of the desired file, irrespective of its content.

\begin{definition}[SRS DNA PIR scheme]\label{def:scheme}
An SRS DNA PIR scheme $\cS$ for a generator matrix $G$ and $s$ servers is defined as follows.
\begin{itemize}
\item \textbf{Desired file.} The user wishes to recover a file $X$ chosen uniformly at random from the $k$ information files.

\item \textbf{Querying and stopping rule.} The user queries one server at a time using a private random seed $\Phi$. The desired file $X$, the seed $\Phi$, and all the independent draws at the servers are mutually independent. After $t \geq 0$ queries, let $(Q_\ell,R_\ell)_{\ell = 1}^{t}$ be the history of server choices and responses. The history is empty at $t = 0$. The user applies the deterministic rule
\[ \cS\bigl(X,\Phi,(Q_\ell,R_\ell)_{\ell = 1}^{t}\bigr) \in \{0\} \cup [s]. \]
The user stops if the rule returns $0$. Otherwise, the returned value $w$ specifies the next server $Q_{t + 1} = w$. That server supplies a fresh response $R_{t + 1}$.

\item \textbf{Stopping time and response sequences.} Let $\tau$ be the total number of queries. We require $\Pr (\tau < \infty) = 1$ and $\bbE[\tau] < \infty$. Write $Q = (Q_1,\ldots,Q_\tau)$ and $R = (R_1,\ldots,R_\tau)$ for the global query and response sequences. For each $w \in [s]$, the local transcript $R^w$ consists of the responses with $Q_\ell = w$ in chronological order. Its length is $\tau_w$, with $R^w = \emptyset$ if $\tau_w = 0$. Thus $\tau = \sum_{w = 1}^{s} \tau_w$.

\item \textbf{Recovery.} At termination, the user must recover the desired file with zero error. Equivalently,
\[ \Pr \bigl(\be_i \in \operatorname{span} (R) \mid X = x_i\bigr) = 1,~ i \in [k]. \]
\end{itemize}

The performance of a scheme $\cS$ is evaluated using the following two metrics.

\begin{itemize}
\item \textbf{Download cost.} The download cost $E_{\cS}$ is the expected total number of queries, given by
\[ E_{\cS} = \bbE[\tau] = \bbE\left[\sum_{w = 1}^{s} |R^w|\right]. \]

\item \textbf{Privacy leakage.} Each server observes only its own local transcript, including its length. The privacy leakage $L_{\cS}$ is the maximum mutual information between the desired file $X$ and the local transcript of any individual server, given by
\[ L_{\cS} = \max_{w \in [s]} I(X;R^w) = \max_{w \in [s]} \bigl(\log k - H(X \mid R^w)\bigr). \]
A scheme is \emph{perfectly private} if $L_{\cS} = 0$, or equivalently, if $R^w$ is independent of $X$ for every $w \in [s]$.
\end{itemize}
\end{definition}

\begin{example}[Continuation of Example~\ref{exm:random_query}]\label{ex:two_stopping_rules}
Consider the same parameters and generator matrix $G$ as in Example~\ref{exm:random_query}, and suppose that $s = 1$. The user wishes to recover $X = x_1$ and receives the response sequence
\[ \br = (x_2,x_2,x_1 + x_2). \]
We compare two stopping rules and examine how each affects the download cost and privacy leakage.
\begin{itemize}
\item \textbf{Stopping upon recovery of the desired file.} The user stops as soon as the desired file becomes recoverable. Upon observing $\br$, the server can determine that $X = x_1$, since the user would have stopped after the first query if $X = x_2$. Thus, $H(X \mid R = \br) = 0$, and the observation of $\br$ reduces the entropy of $X$ by one bit. More generally, the server can identify the desired file whenever the first response is $x_1$ or $x_2$. If the first response is $x_1 + x_2$, both files become recoverable simultaneously upon receiving the first different response, and the two desired files remain equally likely. Since each stored file is sampled with probability $1/3$, the privacy leakage is
\[ L_{\cS} = H(X) - H(X \mid R) = 1 - \frac {1}{3} = \frac {2}{3}~\text{bits}. \]
By~\eqref{eq:ave_costs}, the expected download cost is $E_{\cS} = 2$.

\item \textbf{Stopping upon recovery of all information files.} The user stops as soon as both information files become recoverable. For the response sequence $\br$, the user stops after the third query regardless of the desired file. Hence, $H(X \mid R = \br) = 1$. More generally, the stopping rule depends only on the sampled columns, so the response sequence $R$ is independent of $X$. The scheme therefore achieves perfect privacy with $L_{\cS} = 0$. By~\eqref{eq:all_costs}, the expected download cost is $E_{\cS} = 5/2$.
\end{itemize}
\end{example}

Each server observes only its own transcript, including its length. It does not observe the global query order or the times at which other servers receive queries. Because all servers sample from identical copies, the next index is uniform. Write $\cF_t$ for the information generated by $X$, $\Phi$, and the first $t$ draws. On $\{\tau > t\}$ we have
\[ \Pr (J_{t + 1} = j \mid \cF_t) = \frac {1}{n},~ j \in [n]. \]
We can therefore generate an infinite sequence of independent uniform indices in advance, independently of $X$ and $\Phi$. Each query uses the next index in this sequence. Only the prefix through time $\tau$ is observed. We call the draws in the infinite sequence virtual draws. The decision to stop by time $t$ depends only on $\cF_t$, so $\tau$ is a stopping time.

A user can discard parts of a transcript or process it using independent randomness. The following form of the data-processing inequality controls the resulting leakage~\cite{cover2006elements}.
\begin{theorem}[Data-processing inequality]\label{thm:data_processing_inequality}
Let $A$ be finite-valued and let $B$ and $C$ be discrete. If the conditional distribution of $C$ given $(A,B)$ depends only on $B$, then $I(A;C) \leq I(A;B)$.
\end{theorem}

For one server, let $R = R^1$ and $L_{\cS} = \log k - H(X \mid R)$. Consider a terminal transcript $\br$ of positive probability. Zero-error recovery restricts the posterior distribution of $X$ to the $D(\br)$ recoverable indices. A distribution supported on at most $m$ points has entropy at most $\log m$~\cite{cover2006elements}. Hence
\begin{equation}\label{eq:basic_entropy_bound}
  H(X \mid R = \br) \leq \log D(\br),~ H(X \mid R) \leq \bbE[\log D(R)].
\end{equation}
Section~\ref{sec:lower_bound} uses this entropy bound to obtain a lower bound on the download cost.

Perfect privacy has a particularly simple consequence for one server. Every index must remain possible after every terminal transcript of positive probability.
\begin{theorem}\label{thm:single_full}
For a single server and a rank-$k$ matrix $G$, the minimum download cost under perfect privacy is $E_{\mathrm{all}}[G]$.
\end{theorem}
\begin{IEEEproof}
Independence gives $\Pr (X = x_i \mid R = \br) = 1/k$ for every $i \in [k]$ and every terminal transcript $\br$ of positive probability. By zero-error recovery, $\operatorname{span} (\br)$ contains every standard basis vector. Hence $\tau \geq \tau_{\mathrm{all}}$ almost surely. Stopping at $\tau_{\mathrm{all}}$ attains this lower bound, and the resulting transcript is independent of $X$ because the stopping rule uses only the sampled indices.
\end{IEEEproof}

Theorem~\ref{thm:single_full} transfers the full-recovery optimality results in Section~\ref{subsec:notations} to perfectly private retrieval from one server. With several servers, a single local transcript need not permit recovery of all files.

\subsection{Optimization Problems}
For fixed $G$ and $s$, the achievable region is
\[ \cA(G,s) = \{(E_{\cS},L_{\cS}):~ \cS\text{ is an SRS DNA PIR scheme for }G\text{ with }s\text{ servers}\}. \]
We write $\cA(G) = \cA(G,1)$. An achievable pair is Pareto optimal if no other achievable pair improves one metric without increasing the other.

Without a privacy constraint, the user can stop as soon as the desired file is recoverable. Given $X = x_i$, every scheme satisfies $\tau \geq \tau_{\be_i}$ on the infinite sample sequence defined above. Since this sequence is independent of $X$, averaging over the uniform index gives
\[ E_{\min}[G] = \frac {1}{k} \sum_{i = 1}^{k} \bbE[\tau_{\be_i}] = E_{\mathrm{avg}}[G]. \]
Here $E_{\min}[G]$ denotes the minimum cost without a privacy constraint. It is the same for every $s \geq 1$.

If we can choose the matrix, the minimum cost for fixed $q,n,k$ and the infimum over lengths are
\[ E(q,n,k) = \min_{\substack{G \in \bbF_q^{k \times n}\\ \operatorname{rank} (G) = k}} E_{\mathrm{avg}}[G],~ E(q,k) = \inf_{n \geq k} E(q,n,k). \]
The minimum exists because the set of rank-$k$ matrices of fixed size is finite and nonempty. For example, when $n = k + 1$, a single parity check code attains $E(q,k + 1,k) = k$ over every field~\cite{wang2026randomisit}. An infimum over lengths need not be attained. Section~\ref{sec:two_files} shows this for $k = 2$.

For any finite $E \geq 0$, define the optimal leakage at cost $E$ by
\[ L(G,s,E) = \inf \{\ell:~ (E,\ell) \in \cA(G,s)\}. \]
We use $\inf \emptyset = +\infty$ throughout. Thus $L(G,s,E) = +\infty$ if $E < E_{\mathrm{avg}}[G]$. For any $E \geq E_{\mathrm{avg}}[G]$, the user can attain cost $E$ by adding independent reads at a fixed server after recovery. To add an expected $a \geq 0$ reads, choose $\lfloor a\rfloor + 1$ reads with probability $a - \lfloor a\rfloor$ and $\lfloor a\rfloor$ reads otherwise. Each extended local transcript is a function of its original transcript and independent randomness. By Theorem~\ref{thm:data_processing_inequality}, this operation cannot increase leakage.

Optimizing over matrices of a fixed length and then over lengths gives
\[ L(q,n,k,s,E) = \min_{\substack{G \in \bbF_q^{k \times n}\\ \operatorname{rank} (G) = k}} L(G,s,E),~ L(q,k,s,E) = \inf_{n \geq k} L(q,n,k,s,E). \]
For a single server, we abbreviate $L(G,1,E)$ to $L(G,E)$. We retain the server count in $L(q,n,k,1,E)$ and $L(q,k,1,E)$ to distinguish the two optimization problems.

By Theorem~\ref{thm:single_full}, perfect privacy with a single server requires full recovery. To reduce the download cost, we consider either allowing some privacy leakage or using multiple non-colluding servers. This leads to the following two problems.

\begin{problem}
\begin{enumerate}
\item \textbf{Single-server setting.} For a fixed generator matrix $G$, characterize the optimal cost--leakage tradeoff $L(G,E)$ as a function of $E$. If the generator matrix can also be chosen, determine $L(q,n,k,1,E)$ for fixed length and $L(q,k,1,E)$ for unrestricted length.

\item \textbf{Multi-server setting.} For a fixed generator matrix $G$, determine the asymptotically optimal download cost under perfect privacy as $s \to \infty$ and the number of servers needed to approach this cost.
\end{enumerate}
\end{problem}

We now extend the two schemes illustrated in Example~\ref{ex:two_stopping_rules} to arbitrary generator matrices and any number of servers. For a single server, the full-recovery scheme minimizes the download cost under perfect privacy, while the least-cost scheme minimizes the download cost without a privacy constraint.

\begin{construction}\label{cons:full_least}
For any generator matrix $G$ and $s \geq 1$ servers, the user selects a server in advance, independently of $X$, and sends every query to that server.
\begin{itemize}
\item The \emph{full-recovery scheme} $\cS_f$ stops as soon as all $k$ information files become recoverable.
\item The \emph{least-cost scheme} $\cS_\ell$ stops as soon as the desired file $X$ becomes recoverable.
\end{itemize}
\end{construction}

The local transcript of the fixed server under $\cS_f$ is independent of $X$. Every other server observes the empty sequence. Hence $L_{\cS_f} = 0$ and $E_{\cS_f} = E_{\mathrm{all}}[G]$. The least-cost scheme has $E_{\cS_\ell} = E_{\mathrm{avg}}[G]$. The next lemma extends the probabilistic mixture argument of~\cite{wang2026sequential,wang2026sequentialcolluding} to coded databases and replicated servers.

\begin{lemma}\label{lem:mixture_scheme}
Fix a generator matrix $G$ and $s \geq 1$ servers. For any two schemes $\cS_1,\cS_2$ and any $0 \leq \lambda \leq 1$, there is a mixture $\cS_\lambda$ satisfying
\[ E_{\cS_\lambda} = \lambda E_{\cS_1} + (1 - \lambda)E_{\cS_2},~ L_{\cS_\lambda} \leq \lambda L_{\cS_1} + (1 - \lambda)L_{\cS_2}. \]
\end{lemma}
\begin{IEEEproof}
For $\lambda \in \{0,1\}$, use the corresponding scheme. For $0 < \lambda < 1$, choose $C \in \{1,2\}$ with $\Pr (C = 1) = \lambda$ and $\Pr (C = 2) = 1 - \lambda$, independently of $X$, the private seeds of both schemes, and all server samples. Execute $\cS_C$. The mixture inherits zero-error recovery and almost-sure termination from both schemes.

The expected download cost of $\cS_\lambda$ is
\[ E_{\cS_\lambda} = \bbE[\tau \mid C = 1] \Pr (C = 1) + \bbE[\tau \mid C = 2] \Pr (C = 2) = \lambda E_{\cS_1} + (1 - \lambda)E_{\cS_2}. \]
Fix a server $w \in [s]$. The conditional mutual information $I(X;R^w \mid C)$ is the average of $I(X;R^w \mid C = j)$ with weights $\Pr (C = j)$. Given $C = j$, the joint law of $(X,R^w)$ is the law under $\cS_j$. The chain rule for mutual information, $I(X;C) = 0$, and nonnegativity of conditional mutual information~\cite{cover2006elements} give
\begin{align*}
I(X;R^w) &= I(X;C,R^w) - I(X;C \mid R^w) \\
&= I(X;C) + I(X;R^w \mid C) - I(X;C \mid R^w) \\
&= \lambda I(X;R^w \mid C = 1) + (1 - \lambda)I(X;R^w \mid C = 2) - I(X;C \mid R^w) \\
&\leq \lambda I(X;R^w \mid C = 1) + (1 - \lambda)I(X;R^w \mid C = 2) \\
&\leq \lambda L_{\cS_1} + (1 - \lambda)L_{\cS_2}.
\end{align*}
Taking the maximum over $w \in [s]$ proves the leakage bound.
\end{IEEEproof}

By mixing the two schemes in Construction~\ref{cons:full_least}, we obtain an upper bound on $L(G,s,E)$ throughout the interval $E_{\mathrm{avg}}[G] \leq E \leq E_{\mathrm{all}}[G]$. If $E_{\mathrm{avg}}[G] < E_{\mathrm{all}}[G]$, choose $\cS_\ell$ with probability $(E_{\mathrm{all}}[G] - E)/(E_{\mathrm{all}}[G] - E_{\mathrm{avg}}[G])$ and $\cS_f$ otherwise. This gives
\[ L(G,s,E) \leq \frac {E_{\mathrm{all}}[G] - E}{E_{\mathrm{all}}[G] - E_{\mathrm{avg}}[G]}L_{\cS_\ell}. \]
If the two costs coincide, $\cS_f$ achieves zero leakage at the minimum cost. Sections~\ref{sec:MDS_SRS} and~\ref{sec:simplex_single_server} compute $L_{\cS_\ell}$ for our two benchmark families.

\section{Single-Server Lower Bounds on Download Cost}\label{sec:lower_bound}

The posterior entropy bounds how many files must be recoverable on average when the user stops. We relate this number to the time needed to sample distinct column indices. To express the resulting bound at noninteger arguments, we extend the harmonic numbers to the nonnegative real line.

\begin{definition}[Continuous harmonic number]
For a real number $x \geq 0$, define $H_x$ by
\[ H_x = \int_0^1 \frac {1 - t^x}{1 - t}\,\mathrm{d}t. \]
\end{definition}

The integrand tends to $x$ as $t \to 1$, so the integral is finite. For a positive integer $x$, expanding the integrand as a geometric sum gives the usual harmonic number. The integral also gives $H_0 = 0$ and agrees with $H_x = \psi(x + 1) + \gamma$, where $\psi$ is the digamma function and $\gamma$ is the Euler--Mascheroni constant~\cite{abramowitz1965handbook}. For each $t \in (0,1)$, the function $x \mapsto 1 - t^x$ is strictly increasing and strictly concave. Integration with the positive weight $1/(1 - t)$ preserves these properties. Hence $g_n(x) = n(H_n - H_{n - x})$ is increasing and convex on $[0,n]$.

The next bound extends the distinct-file argument for uncoded sampling~\cite{wang2026sequential,wang2026sequentialcolluding}. A new column may make several files recoverable at once, but the total number of recoverable files cannot exceed the number of distinct sampled indices.
\begin{lemma}\label{lem:lower_bound_single_general}
For every rank-$k$ matrix $G \in \bbF_q^{k \times n}$ and every single-server SRS DNA PIR scheme $\cS$,
\[ E_{\cS} \geq n\left(H_n - H_{n - k \cdot 2^{-L_{\cS}}}\right). \]
\end{lemma}
\begin{IEEEproof}
Let $D_t = D(R_{\leq t})$ and $M_t = M(R_{\leq t})$ on the infinite sample sequence. At termination $1 \leq D_\tau \leq M_\tau$. The posterior entropy bound in \eqref{eq:basic_entropy_bound} gives $H(X \mid R) \leq \bbE[\log D_\tau]$. Since $\log$ is concave and $1 \leq D_\tau \leq k$, Jensen's inequality and the definition of leakage give
\[ \log \bbE[D_\tau] \geq \bbE[\log D_\tau] \geq \log k - L_{\cS}, \]
which implies $\bbE[D_\tau] \geq k \cdot 2^{-L_{\cS}}$.

For each integer $0 \leq m < n$, we have $g_n(m + 1) - g_n(m) = n/(n - m)$. Given the first $t$ draws, the next index is new with probability $(n - M_t)/n$. When $M_t = n$, the number of distinct indices cannot increase. Conditioning on $\cF_t$ therefore gives
\[ \bbE[g_n(M_{t + 1}) - g_n(M_t) \mid \cF_t] = \mathbf{1}_{\{M_t < n\}}. \]
The event $\{\tau > t\}$ is determined by $\cF_t$. Since $g_n(0) = 0$ and every increment is nonnegative, the monotone convergence theorem allows us to exchange expectation and summation~\cite{durrett2019probability}. Conditioning each increment on $\cF_t$ gives
\begin{align*}
\bbE[g_n(M_\tau)] &= \sum_{t = 0}^{\infty} \bbE\left[\mathbf{1}_{\{\tau > t\}}\bigl(g_n(M_{t + 1}) - g_n(M_t)\bigr)\right]\\
&= \sum_{t = 0}^{\infty} \Pr (\tau > t,~ M_t < n) \leq \sum_{t = 0}^{\infty} \Pr (\tau > t) = \bbE[\tau].
\end{align*}
Since $D_\tau \leq M_\tau$ and $g_n$ is increasing and convex, Jensen's inequality gives
\[ \bbE[\tau] \geq \bbE[g_n(M_\tau)] \geq \bbE[g_n(D_\tau)] \geq g_n(\bbE[D_\tau]) \geq g_n(k \cdot 2^{-L_{\cS}}), \]
which completes the proof.
\end{IEEEproof}

The entropy bound does not use the positions of the columns of $G$. We also retain the lower bound imposed by the recovery time of each information file.
\begin{lemma}\label{lem:lower_bound_average_download_cost}
For every rank-$k$ matrix $G \in \bbF_q^{k \times n}$ and every single-server SRS DNA PIR scheme $\cS$,
\[ E_{\cS} \geq E_{\mathrm{avg}}[G] \geq E(q,n,k). \]
\end{lemma}
\begin{IEEEproof}
For each $i \in [k]$, zero-error recovery implies $\bbE[\tau \mid X = x_i] \geq \bbE[\tau_{\be_i}]$. Averaging over $i$ gives the first bound. Minimizing the average recovery time over rank-$k$ matrices gives the second.
\end{IEEEproof}

Lemma~\ref{lem:lower_bound_single_general} and Lemma~\ref{lem:lower_bound_average_download_cost} together yield a universal lower bound on the expected download cost of any single-server SRS DNA PIR scheme.

\begin{corollary}\label{coro:lower_bound_single_general}
For any rank-$k$ matrix $G \in \bbF_q^{k \times n}$ and any single-server SRS DNA PIR scheme $\cS$,
\[ E_{\cS} \geq \max \{n(H_n - H_{n - k \cdot 2^{-L_{\cS}}}),~ E_{\mathrm{avg}}[G]\} \geq \max \{n(H_n - H_{n - k \cdot 2^{-L_{\cS}}}),~ E(q,n,k)\}. \]
\end{corollary}

At zero leakage the first term equals $n(H_n - H_{n - k})$. By~\eqref{eq:all_costs}, a systematic MDS code attains the bound at this endpoint.

\section{SRS DNA PIR Schemes for Systematic MDS Codes}\label{sec:MDS_SRS}
Throughout this section and Section~\ref{sec:simplex_single_server}, we consider a single server, i.e., we fix $s = 1$. Recall that $G_{\mathrm{MDS}}$ is a systematic $[n,k]$ MDS generator matrix with $k \geq 2$. Any $k$ distinct columns span $\bbF_q^k$. A set of fewer than $k$ columns that omits $\be_i$ cannot span $\be_i$. Otherwise, adding $\be_i$ would give a dependent set of at most $k$ columns. Hence file $i$ becomes recoverable when its systematic column appears or the user collects $k$ distinct columns, whichever occurs first. We first evaluate the two rules from Construction~\ref{cons:full_least} and then allow the user to continue reading after recovery.

The full-recovery scheme $\cS_f$ stops at the $k$-th distinct index. By Theorem~\ref{thm:single_full}, it minimizes the cost under perfect privacy. After $r$ distinct columns have appeared, the mean wait for another is $n/(n - r)$. This gives the MDS formula in~\eqref{eq:all_costs}~\cite{daniella2023cover},
\[ E_{\cS_f} = \sum_{r = 0}^{k - 1} \frac {n}{n - r} = n(H_n - H_{n - k}). \]

Fix $X = x_i$. In the order of first appearances of distinct indices, the position of column $i$ is uniform on $[n]$. Thus the least-cost scheme $\cS_\ell$ still needs a new column after $r < k$ distinct columns with probability $(n - r)/n$. Given any such prefix, the expected wait is $n/(n - r)$. Each of the $k$ stages contributes one read in expectation, which proves the MDS identity in~\eqref{eq:ave_costs}~\cite{daniella2023cover}. The next lemma determines how much the stopping rule reveals about $X$.

\begin{lemma}\label{lem:mds_least_leakage}
For a systematic $[n,k]$ MDS code, the least-cost scheme $\cS_\ell$ in Construction~\ref{cons:full_least} has leakage
\[ L_{\cS_\ell} = \log k - \frac {n - k + 1}{n \binom {n - 1}{k - 1}} \sum_{i = 0}^{k - 1} \binom {k - 1}{i} \binom {n - k}{i} \log (i + 1). \]
\end{lemma}
\begin{IEEEproof}
Fix a terminal transcript $\br$ of positive probability. If it contains fewer than $k$ distinct columns, its final read must be the desired systematic column. Thus $H(X \mid R = \br) = 0$. Otherwise the user stops on the $k$-th distinct column. Suppose that $i$ of the first $k - 1$ distinct columns are nonsystematic. The scheme would have stopped earlier for each of the $k - 1 - i$ systematic indices in this prefix. For any of the remaining $i + 1$ desired indices, the same sampled sequence leads to termination on the $k$-th distinct column. The likelihoods are equal, so $H(X \mid R = \br) = \log (i + 1)$.

For any fixed desired index, the user reaches the $k$-th distinct column with probability $(n - k + 1)/n$. Given this event, the first $k - 1$ distinct columns form a uniform subset of the $n - 1$ columns other than the desired systematic column. The conditional probability of obtaining $i$ nonsystematic columns is
\[ \frac {\binom {n - k}{i} \binom {k - 1}{k - 1 - i}}{\binom {n - 1}{k - 1}} = \frac {\binom {k - 1}{i} \binom {n - k}{i}}{\binom {n - 1}{k - 1}}. \]

Since the posterior entropy is zero whenever $M(R) < k$, the privacy leakage of $\cS_\ell$ is
\begin{align*}
L_{\cS_\ell} &= H(X) - H(X \mid R)\\
&= \log k - \sum_{\br:~ \Pr (R = \br) > 0} \Pr (R = \br) H(X \mid R = \br)\\
&= \log k - \Pr (M(R) = k) \sum_{i = 0}^{k - 1} \frac {\binom {k - 1}{i}\binom {n - k}{i}}{\binom {n - 1}{k - 1}} \log (i + 1)\\
&= \log k - \frac {n - k + 1}{n \binom {n - 1}{k - 1}} \sum_{i = 0}^{k - 1} \binom {k - 1}{i}\binom {n - k}{i} \log (i + 1).
\end{align*}
\end{IEEEproof}

Lemma~\ref{lem:mds_least_leakage} gives the exact privacy leakage of the least-cost scheme $\cS_\ell$. Since $H(X) = \log k$, the normalized privacy leakage $L_{\cS_\ell}/\log k$ measures the fraction of the entropy of the desired file index revealed by the server's transcript. The following corollary shows that this fraction is asymptotically equivalent to the code rate and gives more precise estimates of the privacy leakage in three rate regimes.

\begin{corollary}\label{cor:mds_least_asymptotics}
Consider a sequence of systematic $[n,k]$ MDS codes over sufficiently large finite fields $\bbF_{q_{k,n}}$ with $k \to \infty$. Let $c = n - k$ denote the redundancy. The normalized privacy leakage of the least-cost scheme $\cS_\ell$ satisfies
\[ \frac {L_{\cS_\ell}}{\log k} \sim \frac {k}{n}. \]
More precisely, the privacy leakage satisfies the following asymptotic expansions.
\begin{enumerate}
\item \textbf{High-rate regime.} If $c = o(k)$, then
\[ L_{\cS_\ell} = \log k - \frac {(c + 1)\log (c + 1)}{n} + O\left(\frac {c(c + 1)}{n^2}\right). \]

\item \textbf{Constant-rate regime.} If $k/n \to \rho \in (0,1)$, then
\[ L_{\cS_\ell} = \frac {k}{n}\log n + \rho \log \rho - (1 - \rho)\log (1 - \rho) + o(1). \]

\item \textbf{Low-rate regime.} If $k = o(n)$, then
\[ L_{\cS_\ell} = \frac {k}{n}\bigl(\log k + \log e + o(1)\bigr). \]
\end{enumerate}
\end{corollary}
\begin{IEEEproof}
Let $Z$ denote the number of nonsystematic columns among the first $k - 1$ distinct columns, conditioned on the user reaching the $k$-th distinct column. As shown in the proof of Lemma~\ref{lem:mds_least_leakage}, $Z$ follows a hypergeometric distribution with probability mass function
\[ \Pr (Z = i) = \frac {\binom {k - 1}{i}\binom {c}{i}}{\binom {n - 1}{k - 1}},~ 0 \leq i \leq \min \{k - 1,c\}. \]
Hence the privacy leakage can be expressed as
\[ L_{\cS_\ell} = \log k - \frac {c + 1}{n}\bbE[\log (Z + 1)]. \]

We first estimate $\bbE[\log (Z + 1)]$ by applying Jensen's inequality to $Z + 1$ and its reciprocal. By the mean of the hypergeometric distribution~\cite{feller1968introduction},
\[ \bbE[Z + 1] = 1 + \frac {(k - 1)c}{n - 1} = \frac {k(c + 1) - 1}{n - 1}. \]
Using $\binom {k - 1}{i}/(i + 1) = \binom {k}{k - 1 - i}/k$, we obtain
\begin{align*}
\bbE\left[\frac {1}{Z + 1}\right] &= \frac {1}{\binom {n - 1}{k - 1}}\sum_{i = 0}^{\min \{k - 1,c\}} \frac {1}{i + 1}\binom {k - 1}{i}\binom {c}{i}\\
&= \frac {1}{k\binom {n - 1}{k - 1}}\sum_{i = 0}^{\min \{k - 1,c\}} \binom {k}{k - 1 - i}\binom {c}{i}\\
&= \frac {\binom {n}{k - 1}}{k\binom {n - 1}{k - 1}} = \frac {n}{k(c + 1)}.
\end{align*}
Since $\log$ is concave, Jensen's inequality gives
\begin{align*}
\log \left(\frac {k(c + 1)}{n}\right) &= -\log \bbE\left[\frac {1}{Z + 1}\right]\\
&\leq \bbE[\log (Z + 1)]\\
&\leq \log \bbE[Z + 1]\\
&= \log \left(\frac {k(c + 1) - 1}{n - 1}\right).
\end{align*}
Consequently,
\begin{align*}
0 &\leq \bbE[\log (Z + 1)] - \log \left(\frac {k(c + 1)}{n}\right)\\
&\leq \log \left(1 + \frac {c(k - 1)}{k(c + 1)(n - 1)}\right)\\
&\leq \frac {c\log e}{n(c + 1)},
\end{align*}
where the last inequality follows from $\log (1 + x) \leq x\log e$ for $x \geq 0$ and $(k - 1)/(n - 1) \leq k/n$. Substituting this estimate into the leakage formula yields the following asymptotic expansion uniformly over $2 \leq k \leq n$.
\begin{equation}\label{eq:mds_least_leakage_asymptotic} L_{\cS_\ell} = \frac {k - 1}{n}\log k + \frac {c + 1}{n}\log \left(\frac {n}{c + 1}\right) + O\left(\frac {c}{n^2}\right). \end{equation}

Since
\[ 0 \leq \frac {c + 1}{n}\log \left(\frac {n}{c + 1}\right) = \frac {c + 1}{n}\log \left(1 + \frac {k - 1}{c + 1}\right) \leq \frac {k - 1}{n}\log e, \]
it follows from~\eqref{eq:mds_least_leakage_asymptotic} that
\[ L_{\cS_\ell} = \frac {k - 1}{n}\log k + O\left(\frac {k}{n}\right). \]
Dividing by $(k/n)\log k$ gives
\[ \frac {L_{\cS_\ell}/\log k}{k/n} = 1 - \frac {1}{k} + O\left(\frac {1}{\log k}\right) \to 1, \]
which proves the asymptotic equivalence. We now derive the three expansions from~\eqref{eq:mds_least_leakage_asymptotic}.

\emph{1) High-rate regime.} Suppose that $c = o(k)$. Since $n \sim k$, we have $\log (n/k) = \log (1 + c/k) = O(c/n)$. Hence
\begin{align*}
L_{\cS_\ell} &= \log k - \frac {c + 1}{n}\log (c + 1) + \frac {c + 1}{n}\log \left(\frac {n}{k}\right) + O\left(\frac {c}{n^2}\right)\\
&= \log k - \frac {(c + 1)\log (c + 1)}{n} + O\left(\frac {c(c + 1)}{n^2}\right).
\end{align*}

\emph{2) Constant-rate regime.} Suppose that $k/n \to \rho \in (0,1)$. Since $(c + 1)/n \to 1 - \rho$, the continuity of $x \log x$ on $(0,1)$ gives
\begin{align*}
L_{\cS_\ell} &= \frac {k}{n}\log n + \frac {k}{n}\log \left(\frac {k}{n}\right) - \frac {c + 1}{n}\log \left(\frac {c + 1}{n}\right) + O\left(\frac {\log k}{n}\right)\\
&= \frac {k}{n}\log n + \rho \log \rho - (1 - \rho)\log (1 - \rho) + o(1).
\end{align*}

\emph{3) Low-rate regime.} Suppose that $k = o(n)$. Using $(c + 1)/n = 1 - (k - 1)/n$ and the expansion $-(1 - x)\log (1 - x) = x\log e + O(x^2)$ as $x \to 0$, we obtain
\begin{align*}
L_{\cS_\ell} &= \frac {k - 1}{n}\log k - \left(1 - \frac {k - 1}{n}\right)\log \left(1 - \frac {k - 1}{n}\right) + O(n^{-1})\\
&= \frac {k - 1}{n}\bigl(\log k + \log e\bigr) + O\left(\frac {k^2}{n^2} + \frac {1}{n}\right)\\
&= \frac {k}{n}\left(\log k + \log e + O\left(\frac {k}{n} + \frac {\log k}{k}\right)\right)\\
&= \frac {k}{n}\bigl(\log k + \log e + o(1)\bigr).
\end{align*}
\end{IEEEproof}

To reduce the privacy leakage of the least-cost scheme $\cS_\ell$, we allow the user to collect a random number of additional distinct column indices after the desired file first becomes recoverable. The resulting response sequence can be generated from that of $\cS_\ell$ using only independent private randomness and fresh samples. By Theorem~\ref{thm:data_processing_inequality}, these additional queries cannot increase the privacy leakage.
\begin{construction}[Randomized stopping]\label{constr:randomized}
For every $a \in [k]$, choose $p_{a,b} \geq 0$ for $0 \leq b \leq k - a$ with $\sum_{b = 0}^{k - a} p_{a,b} = 1$. The scheme $\cS_r$ queries the server until the desired file becomes recoverable. If $a$ distinct indices have appeared, select $b$ with probability $p_{a,b}$ using a fresh private coin. Stop when $b$ additional distinct indices have appeared. In particular, $p_{k,0} = 1$.
\end{construction}

Consider the first $m$ distinct indices in order of appearance, where $1 \leq m \leq k$. Let $\cJ \subseteq [m]$ be the set of positions occupied by systematic columns. To express the posterior probabilities, define
\[ W_{m,\cJ} = \sum_{a \in \cJ} p_{a,m - a} + (k - |\cJ|) \mathbf{1}_{\{m = k\}}. \]
For $a \in \cJ$, the corresponding file first becomes recoverable at position $a$. The probability of stopping at position $m$ for that file is $p_{a,m - a}$. Each of the $k - |\cJ|$ missing systematic indices contributes weight $1$ if $m = k$ and $0$ otherwise. Thus $W_{m,\cJ}$ is the sum of the likelihood weights of all possible desired indices. The next result uses these weights to evaluate both performance measures.

\begin{theorem}\label{thm:randomized_mds_cost_leakage}
For the scheme $\cS_r$ in Construction~\ref{constr:randomized},
\[ E_{\cS_r} = k + \sum_{a = 1}^{k - 1} \sum_{b = 0}^{k - a} p_{a,b}(H_{n - a} - H_{n - a - b}) \]
and
\[ L_{\cS_r} = \log k + \sum_{m = 1}^k \sum_{\cJ \subseteq [m]} \frac {(k)_{|\cJ|}(n - k)_{m - |\cJ|}}{k(n)_m}\left(\sum_{a \in \cJ} p_{a,m - a} \log p_{a,m - a} - W_{m,\cJ} \log W_{m,\cJ}\right). \]
\end{theorem}

Appendix~\ref{app:single_server_leakage} proves Theorem~\ref{thm:randomized_mds_cost_leakage}. Taking $p_{a,0} = 1$ for every $a$ gives $\cS_\ell$, while taking $p_{a,k - a} = 1$ for every $a$ gives $\cS_f$. Minimizing the displayed leakage over the probabilities at a prescribed cost gives an achievable upper bound on $L(G_{\mathrm{MDS}},E)$. Corollary~\ref{coro:lower_bound_single_general} gives a converse bound.

\begin{example}\label{ex:mds_two_files}
When $k = 2$, the only free parameter is $p_{1,1}$. Theorem~\ref{thm:randomized_mds_cost_leakage} gives
\[ E_{\cS_r} = 2 + \frac {p_{1,1}}{n - 1},~ L_{\cS_r} = \frac {2 - (1 + p_{1,1}) \log (1 + p_{1,1}) + p_{1,1} \log p_{1,1}}{n}. \]
For a prescribed cost $2 \leq E \leq 2 + 1/(n - 1)$, substitute $p_{1,1} = (E - 2)(n - 1)$ to obtain
\[ L_{\cS_r} = \frac {2 - \bigl(1 + (E - 2)(n - 1)\bigr) \log \bigl(1 + (E - 2)(n - 1)\bigr) + (E - 2)(n - 1) \log \bigl((E - 2)(n - 1)\bigr)}{n}. \]
For the uncoded case $n = 2$ and $2 \leq E \leq 3$, this becomes
\[ L_{\cS_r} = 1 - \frac {(E - 1) \log (E - 1) - (E - 2) \log (E - 2)}{2}. \]
\end{example}

\begin{figure}[t]
\centering
\includegraphics[width=0.5\textwidth]{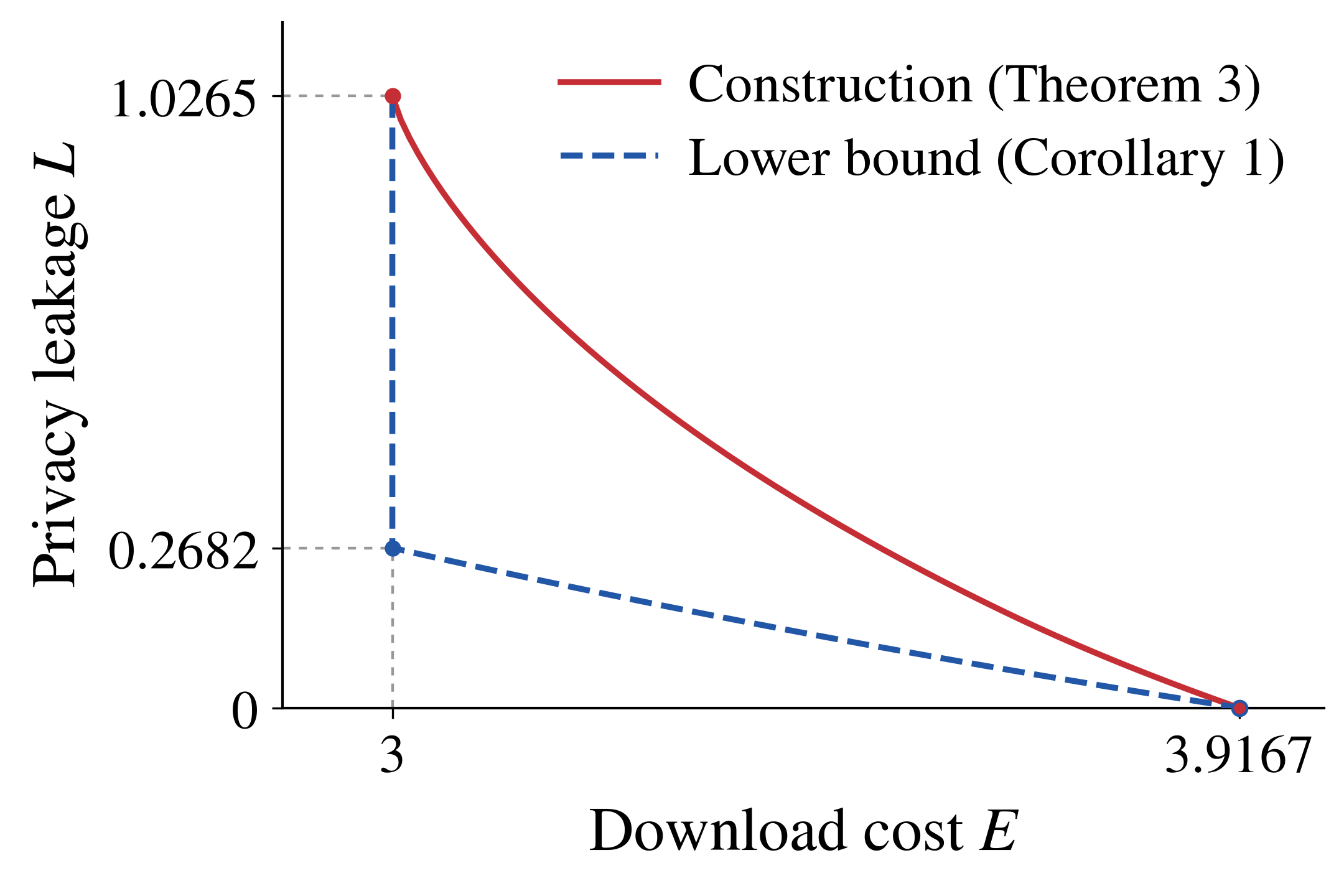}
\caption{Converse bound from Corollary~\ref{coro:lower_bound_single_general} and optimized achievable leakage from Theorem~\ref{thm:randomized_mds_cost_leakage} for a systematic $[5,3]$ MDS code.}\label{fig:mds_n5_k3}
\end{figure}

Figure~\ref{fig:mds_n5_k3} compares the two bounds for $n = 5$ and $k = 3$. To reproduce the achievable curve, let $u = p_{1,1}$, $v = p_{1,2}$, and $w = p_{2,1}$. For a prescribed $E \in [3,47/12]$, minimize the leakage in Theorem~\ref{thm:randomized_mds_cost_leakage} subject to
\[ u,v,w \geq 0,~ u + v \leq 1,~ w \leq 1,~ 3u + 7v + 4w = 12(E - 3). \]
The remaining probabilities are $p_{1,0} = 1 - u - v$, $p_{2,0} = 1 - w$, and $p_{3,0} = 1$. This is a convex optimization problem. Indeed, for a fixed $(m,\cJ)$ the term in parentheses in the leakage formula is the negative entropy of the normalized posterior weights multiplied by their sum. For two nonzero weight vectors with sums $W$ and $W'$, a mixture with coefficients $\lambda$ and $1 - \lambda$ has sum $\lambda W + (1 - \lambda)W'$. Its normalization mixes the two posterior distributions with weights proportional to $\lambda W$ and $(1 - \lambda)W'$. Concavity of entropy~\cite{cover2006elements} therefore gives convexity of this term, with the zero vector covered by continuity. To obtain the converse curve, solve $5(H_5 - H_{5 - a}) = E$ for $a$ and use $L = \log (3/a)$. The vertical segment at $E = 3$ represents the separate constraint $E \geq 3$.

\section{SRS DNA PIR Schemes for Simplex Codes}\label{sec:simplex_single_server}
Recall that $G_{\mathrm{sim}}$ is the generator matrix of a simplex code. Each column of $G_{\mathrm{sim}}$ represents a different projective point of $\bbF_q^k$. The uniform distribution on these points is invariant under every invertible linear map. We use this symmetry to compute the costs in~\eqref{eq:all_costs} and~\eqref{eq:ave_costs} and the leakage of the least-cost scheme.

In Construction~\ref{cons:full_least}, the full-recovery scheme stops when the sampled columns span $\bbF_q^k$. A subspace of dimension $r$ contains $(q^r - 1)/(q - 1)$ projective points. While the span has dimension $r < k$, each new draw increases the dimension with probability $(q^k - q^r)/(q^k - 1)$. Summing the mean waiting times yields~\cite{bertuzzo2025coverage}
\[ E_{\cS_f} = \sum_{r = 0}^{k - 1} \frac {q^k - 1}{q^k - q^r}. \]

For the least-cost scheme, consider the infinite sequence of draws and let $U_r$ be the span when its dimension first reaches $r$, with $U_0 = \{0\}$. Any two $r$-dimensional subspaces are related by an invertible linear map, as one sees by extending bases of the two spaces to bases of $\bbF_q^k$. Invariance of the sampling law makes $U_r$ uniform among these subspaces. Each nonzero vector has the same probability of lying in $U_r$, which contains $q^r - 1$ nonzero vectors. Thus, for each $i \in [k]$,
\[ \Pr (\be_i \notin U_r) = \frac {q^k - q^r}{q^k - 1}. \]
For any history up to rank $r < k$, the conditional mean wait for rank $r + 1$ is $(q^k - 1)/(q^k - q^r)$. The user incurs this wait exactly when $\be_i \notin U_r$. Multiplying by the displayed probability gives one read in expectation at each rank. Summing over $0 \leq r < k$ gives $\bbE[\tau_{\be_i}] = k$~\cite{gruica2024combinatorialarxiv}.

For a fixed terminal transcript of $\cS_\ell$, the possible desired indices are precisely those that first become recoverable at the last rank increase. For $1 \leq r \leq i \leq k$, let $B_{i,r}$ count the $i$-dimensional subspaces of $\bbF_q^k$ that contain $\be_1$ and exactly $r$ standard basis vectors in total. When the target first enters the span at rank $i$, let $h - 1$ count the standard basis vectors in the preceding span. Then $1 \leq h \leq r$, and $r - h + 1$ files become recoverable together. The next lemma averages over these counts.

\begin{lemma}\label{lem:simplex_least_leakage}
For $1 \leq r \leq i \leq k$,
\[ B_{i,r} = \binom {k - 1}{r - 1} \sum_{j = 0}^{k - r} (-1)^j \binom {k - r}{j} \qbin {k - r - j}{i - r - j}. \]
For $G_{\mathrm{sim}}$, the least-cost scheme $\cS_\ell$ has leakage
\[ L_{\cS_\ell} = \log k - \sum_{i = 1}^k \sum_{r = 1}^i \sum_{h = 1}^r \frac {q^{i - r}(q - 1)^{r - h + 1}B_{i,r} \binom {r - 1}{h - 1}}{(q^k - 1) \qbin {k - 1}{i - 1}} \log (r - h + 1). \]
\end{lemma}

Appendix~\ref{app:single_server_leakage} proves the formula. If the last increase in rank makes $r - h + 1$ files recoverable for the first time, the posterior is uniform over their indices. Its entropy is $\log (r - h + 1)$. Mixing $\cS_\ell$ and $\cS_f$ as in Lemma~\ref{lem:mixture_scheme} gives an upper bound on $L(G_{\mathrm{sim}},E)$ for $k \leq E \leq E_{\mathrm{all}}[G_{\mathrm{sim}}]$.

For example, when $q = k = 2$, the three directions are $\be_1,\be_2,\be_1 + \be_2$. The least-cost scheme has cost $2$. Only a first draw of $\be_1 + \be_2$ leaves both targets possible at termination. This event has probability $1/3$, so $L_{\cS_\ell} = 2/3$. Full recovery costs $5/2$. Selecting the least-cost scheme with probability $5 - 2E$ and the full-recovery scheme otherwise gives
\[ L(G_{\mathrm{sim}},E) \leq \frac {2}{3}(5 - 2E),~ 2 \leq E \leq \frac {5}{2}. \]
The next section optimizes over all stopping rules and all sampling distributions when there are two information files.

\section{Optimal Single-Server Tradeoff for Two Files}\label{sec:two_files}

We now consider the single-server setting with two information files, i.e., $k = 2$ and $s = 1$. Since any two noncollinear columns span $\bbF_q^2$, the recoverability of an information file depends only on the projective points represented by the sampled nonzero columns. This observation motivates us to formulate the problem in terms of a sampling distribution over projective points.

By dividing each nonzero column by its last nonzero coordinate, we obtain a unique representative of each projective point in
\[ \cY = \{\be_1\} \cup \{a\be_1 + \be_2:~ a \in \bbF_q\}. \]
If $\bg_j$ is a nonzero multiple of $y \in \cY$, the user can recover the normalized linear form $\bx y$.

In the projective model, each query independently samples a point $y \in \cY$ according to a probability distribution $\bp = (p_y)_{y \in \cY}$ and returns $(y,\bx y)$. Since the database is fixed, we represent each response by $y$ alone. We require the support of $\bp$ to span $\bbF_q^2$, or equivalently, that at least two distinct points in $\cY$ have positive probability. In particular, $p_y < 1$ for every $y \in \cY$. For simplicity, we write $p_i = p_{\be_i}$ for $i \in \{1,2\}$.

Let $L(\bp,E)$ denote the infimum privacy leakage at expected download cost $E$ in the projective model. Unlike the projective model, the original sampling model distinguishes columns with the same projective representative and allows zero columns. The following lemma establishes the relation between the optimal privacy leakages in the two models.

\begin{lemma}\label{lem:projective_reduction}
Let $G \in \bbF_q^{2 \times n}$ be a generator matrix of rank two with a fraction $z$ of zero columns. For each $y \in \cY$, let $m_y$ denote the number of nonzero columns of $G$ with representative $y$. Define the sampling distribution $\bp$ by
\[ p_y = \frac {m_y}{n(1 - z)},~ y \in \cY. \]
Then, for every $E \geq 0$,
\[ L(G,E) = L(\bp,(1 - z)E). \]
\end{lemma}
\begin{IEEEproof}
Since $G$ has rank two, we have $z < 1$, and the support of $\bp$ spans $\bbF_q^2$. We prove the equality by simulating a scheme in each model using the other.

First, consider a scheme for $G$ with expected download cost $E$. To simulate each response in the projective model, the user privately selects a uniformly random zero-column index with probability $z$ and assigns it the value zero. Otherwise, the user queries the server and, upon receiving $(y,\bx y)$, selects one of the $m_y$ corresponding column indices uniformly at random and rescales the returned value accordingly. These choices are made independently at each step, so each simulated index is uniform on $[n]$.

Let $\tau$ be the stopping time of the original scheme. Since the decision to make the $t$-th simulated query precedes its outcome, the expected number of actual queries is
\[ \sum_{t = 1}^{\infty} (1 - z)\Pr (\tau \geq t) = (1 - z)E. \]
The projective transcript is obtained from the simulated transcript by deleting the zero-column responses and normalizing the remaining ones. By Theorem~\ref{thm:data_processing_inequality}, this operation cannot increase privacy leakage. Hence,
\[ L(\bp,(1 - z)E) \leq L(G,E). \]

Conversely, consider a projective scheme with expected download cost $(1 - z)E$. The user can execute this scheme on $G$ by discarding zero-column responses and normalizing each nonzero response. The waiting times between successive nonzero responses are independent geometric random variables with mean $1/(1 - z)$ and are independent of the normalized responses. Thus, the expected download cost is $E$.

Given the projective transcript, the discarded responses and the original column indices within each projective class are independent of $X$, since the scheme uses only the normalized responses, $X$, and the private seed $\Phi$ to make its decisions. The privacy leakage therefore remains unchanged, which gives
\[ L(G,E) \leq L(\bp,(1 - z)E). \]
Combining the two inequalities proves the result.
\end{IEEEproof}

By Lemma~\ref{lem:projective_reduction}, if $G$ has no zero columns, then $L(G,E) = L(\bp,E)$. Moreover, when the code length is unrestricted, we may omit zero columns, since independent additional queries can restore the prescribed download cost without increasing privacy leakage. We therefore focus on the projective model and first characterize the optimal tradeoff for a fixed sampling distribution $\bp$ before optimizing over all distributions with spanning support.

\subsection{Optimal Strategies for a Fixed Distribution}\label{subsec:two_files_fixed_distribution}
Let $E_f(\bp)$ be the expected number of draws until two distinct projective points have appeared, and let $E_\ell(\bp)$ be the expected cost of the least-cost scheme. After the first point $y$, the mean wait for a different point is $1/(1 - p_y)$. The least-cost scheme saves this wait when $X = x_i$ and the first point is $\be_i$. Thus
\[ E_f(\bp) = 1 + \sum_{y \in \cY} \frac {p_y}{1 - p_y},~ E_\ell(\bp) = E_f(\bp) - \frac {1}{2}\left(\frac {p_1}{1 - p_1} + \frac {p_2}{1 - p_2}\right). \]
For fixed $\bp$, write $E_f = E_f(\bp)$ and $E_\ell = E_\ell(\bp)$. We use the function
\[ f(r) = (1 + r)h_2\left(\frac {1}{1 + r}\right) = (1 + r) \log (1 + r) - r \log r,~ r \geq 0, \]
where we use the continuous extension $f(0) = 0$. The next lemma reduces the optimization over arbitrary stopping strategies to an optimization over two continuation probabilities.

\begin{lemma}\label{lem:lower_bound_coding_n_2}
Fix a distribution $\bp$ with spanning support. No zero-error scheme has cost below $E_\ell$. For $E_\ell \leq E \leq E_f$,
\[ L(\bp,E) = \min_{\substack{0 \leq r_1,r_2 \leq 1\\ \frac {p_1r_1}{1 - p_1} + \frac {p_2r_2}{1 - p_2} = 2(E - E_\ell)}} \left\{p_1 + p_2 - \frac {1}{2}\bigl(p_1f(r_1) + p_2f(r_2)\bigr)\right\}. \]
For any minimizing pair $(r_1,r_2)$, use the following scheme. If $X = x_i$ and the first point is $\be_i$, stop with probability $1 - r_i$. If the user continues, or if the first point is different from $\be_i$, read until two distinct points have appeared. For $E \geq E_f$, we have $L(\bp,E) = 0$.
\end{lemma}

\begin{IEEEproof}
The least-cost scheme stops at the earliest possible time on every sample path, so $E \geq E_\ell$. We first restrict attention to schemes that stop no later than the first appearance of two distinct points. Let $Y_1,Y_2,\ldots$ be an infinite sequence of independent samples from $\bp$, independent of $X$ and the user's random seed. For $p_i > 0$ and $t \geq 1$, let
\[ c_{t,i} = \Pr (\tau > t \mid X = x_i,~ Y_1 = \cdots = Y_t = \be_i). \]
Set $c_{t,i} = 0$ when $p_i = 0$. If all $t$ draws are the same point and this point differs from $\be_i$, the user cannot yet recover file $i$. If two different points have appeared, the restricted scheme has stopped. Consequently,
\[ \Pr (\tau > t \mid X = x_i) = \sum_{y \in \cY \setminus \{\be_i\}} p_y^t + p_i^t c_{t,i},~ t \geq 1. \]
Summing the tail probabilities and averaging over the two targets yields
\begin{align*}
E_{\cS} &= \bbE[\tau]\\
&= \frac {1}{2} \sum_{i = 1}^{2} \sum_{t = 0}^{\infty} \Pr (\tau > t \mid X = x_i)\\
&= 1 + \frac {1}{2} \sum_{i = 1}^{2} \sum_{t = 1}^{\infty} \left(\sum_{y \in \cY \setminus \{\be_i\}} p_y^t + p_i^t c_{t,i}\right)\\
&= 1 + \frac {1}{2} \sum_{i = 1}^{2} \sum_{y \in \cY \setminus \{\be_i\}} \frac {p_y}{1 - p_y} + \frac {1}{2} \sum_{i = 1}^{2} \sum_{t = 1}^{\infty} p_i^t c_{t,i}\\
&= 1 + \sum_{y \in \cY} \frac {p_y}{1 - p_y} - \frac {1}{2} \sum_{i = 1}^{2} \frac {p_i}{1 - p_i} + \frac {1}{2} \sum_{i = 1}^{2} \sum_{t = 1}^{\infty} p_i^t c_{t,i}\\
&= E_\ell + \frac {1}{2} \sum_{i = 1}^{2} \sum_{t = 1}^{\infty} p_i^t c_{t,i}.
\end{align*}

A terminal transcript containing just one distinct point reveals the target. If the first point lies outside $\{\be_1,\be_2\}$, the user must wait for a different point under either target. These transcripts have the same likelihood under both targets and contribute $1 - p_1 - p_2$ bits to $H(X \mid R)$. Now consider a positive-probability transcript consisting of $t$ copies of $\be_i$ followed by $y \neq \be_i$. Its likelihood is $p_i^t p_y c_{t,i}$ for $X = x_i$ and $p_i^t p_y$ for $X = x_{3 - i}$. Thus its posterior probabilities are $c_{t,i}/(1 + c_{t,i})$ and $1/(1 + c_{t,i})$. Multiplying the posterior entropy by the transcript probability and summing over $y \neq \be_i$ gives the contribution $p_i^t(1 - p_i)f(c_{t,i})/2$. Hence
\begin{align*}
L_{\cS} &= H(X) - H(X \mid R)\\
&= 1 - (1 - p_1 - p_2) - \frac {1}{2} \sum_{i = 1}^{2} \sum_{t = 1}^{\infty} \sum_{y \in \cY \setminus \{\be_i\}} p_i^t p_y (1 + c_{t,i}) h_2\left(\frac {1}{1 + c_{t,i}}\right)\\
&= p_1 + p_2 - \frac {1}{2} \sum_{i = 1}^{2} \sum_{t = 1}^{\infty} p_i^t(1 - p_i)(1 + c_{t,i}) h_2\left(\frac {1}{1 + c_{t,i}}\right)\\
&= p_1 + p_2 - \frac {1}{2} \sum_{i = 1}^{2} \sum_{t = 1}^{\infty} p_i^t(1 - p_i)f(c_{t,i}).
\end{align*}

For $r > 0$, the derivatives are $f'(r) = \log ((1 + r)/r) > 0$ and $f''(r) = -1/(r(1 + r) \ln 2) < 0$. For $p_i > 0$, set
\[ r_i = \sum_{t = 1}^{\infty} (1 - p_i)p_i^{t - 1} c_{t,i}. \]
For each $i$ with $p_i > 0$, the coefficients $(1 - p_i)p_i^{t - 1}$ form a probability distribution over the positive integers. Thus, $r_i$ is a weighted average of the continuation probabilities $c_{t,i}$ and satisfies $0 \leq r_i \leq 1$. For $p_i = 0$, set $r_i = 0$.

Using the definition of $r_i$, we can express the expected download cost as
\begin{align*}
2(E_{\cS} - E_\ell) &= \sum_{i = 1}^{2} \sum_{t = 1}^{\infty} p_i^t c_{t,i}\\
&= \sum_{\substack{i \in \{1,2\}\\ p_i > 0}} \frac {p_i}{1 - p_i} \sum_{t = 1}^{\infty} (1 - p_i)p_i^{t - 1}c_{t,i}\\
&= \sum_{i = 1}^{2} \frac {p_i r_i}{1 - p_i}.
\end{align*}

The same probability weights appear in the expression for the privacy leakage. Since $f$ is strictly concave on $[0,1]$, Jensen's inequality gives, for each $i$ with $p_i > 0$,
\[ \sum_{t = 1}^{\infty} (1 - p_i)p_i^{t - 1}f(c_{t,i}) \leq f\left(\sum_{t = 1}^{\infty} (1 - p_i)p_i^{t - 1}c_{t,i}\right) = f(r_i). \]
Applying this inequality to the leakage formula yields
\begin{align*}
L_{\cS} &= p_1 + p_2 - \frac {1}{2} \sum_{i = 1}^{2} \sum_{t = 1}^{\infty} p_i^t(1 - p_i)f(c_{t,i})\\
&= p_1 + p_2 - \frac {1}{2} \sum_{\substack{i \in \{1,2\}\\ p_i > 0}} p_i \sum_{t = 1}^{\infty} (1 - p_i)p_i^{t - 1}f(c_{t,i})\\
&\geq p_1 + p_2 - \frac {1}{2} \sum_{i = 1}^{2} p_i f(r_i).
\end{align*}

We now show that the scheme described in the lemma attains the preceding lower bound. Since $f$ is strictly concave and all the weights $(1 - p_i)p_i^{t - 1}$ are positive for $p_i > 0$, equality in Jensen's inequality holds if and only if $c_{t,i} = r_i$ for every $t \geq 1$.

Fix $i \in \{1,2\}$ with $p_i > 0$ and suppose that $X = x_i$. Upon receiving $\be_i$ on the first query, the user decides to continue with probability $r_i$ using an independent private coin. If the user continues, the scheme stops only when a different projective point appears. Thus, conditioned on the first $t$ virtual samples all being $\be_i$, the user continues past time $t$ if and only if the initial coin toss favors continuation. Consequently,
\[ c_{t,i} = \Pr (\tau > t \mid X = x_i,~ Y_1 = \cdots = Y_t = \be_i) = r_i,~ t \geq 1. \]
The scheme therefore attains equality in the leakage bound, with
\[ E_{\cS} = E_\ell + \frac {1}{2} \sum_{i = 1}^{2} \frac {p_i r_i}{1 - p_i},~ L_{\cS} = p_1 + p_2 - \frac {1}{2} \sum_{i = 1}^{2} p_i f(r_i). \]

Taking $r_1 = r_2 = r$ gives $E_{\cS} = E_\ell + r(E_f - E_\ell)$. Varying $r$ over $[0,1]$ therefore achieves every download cost in $[E_\ell,E_f]$. For each such cost, the feasible set of continuation probabilities is a nonempty closed subset of $[0,1]^2$. Since the leakage is continuous in $(r_1,r_2)$, its minimum is attained.

Moreover, this minimum is nonincreasing in $E$. Indeed, starting from a minimizing pair $(r_1,r_2)$ at any cost $E < E_f$, we can achieve every cost between $E$ and $E_f$ by continuously increasing the continuation probabilities toward one. Since $f$ is increasing, this operation cannot increase the leakage. If $p_1 = p_2 = 0$, then $E_\ell = E_f$, and the interval reduces to a single point.

It remains to show that allowing the user to continue querying after both files become recoverable cannot improve the optimal tradeoff. Consider an arbitrary scheme $\cS$ with expected download cost $E \in [E_\ell,E_f]$. Truncate its response sequence at the first appearance of two distinct projective points if the scheme has not already stopped. Since any two distinct projective points span $\bbF_q^2$, the truncated scheme preserves zero-error recovery. Moreover, its response sequence is a deterministic function of the original response sequence. By Theorem~\ref{thm:data_processing_inequality}, the download cost $E'$ and privacy leakage $L'$ of the truncated scheme satisfy
\[ E_\ell \leq E' \leq E,~ L' \leq L_{\cS}. \]
The leakage $L'$ is bounded below by the minimum established above at cost $E'$. By monotonicity, this minimum is at least the corresponding minimum at cost $E$. Hence, the same lower bound holds for every unrestricted scheme, and the scheme described in the lemma attains it.

Finally, taking $r_1 = r_2 = 1$ gives $E_{\cS} = E_f$ and $L_{\cS} = 0$, since $f(1) = 2$. Independent additional queries after full recovery achieve every cost $E > E_f$ while preserving perfect privacy.
\end{IEEEproof}

Lemma~\ref{lem:lower_bound_coding_n_2} reduces the optimization over all stopping strategies to an optimization over two continuation probabilities. Since the prescribed download cost imposes a linear constraint on these probabilities, we can further reduce the problem to a convex optimization problem in one variable. The following corollary provides a procedure for computing the optimal continuation probabilities.

\begin{corollary}\label{cor:two_file_optimal_continuation}
Suppose that $p_1,p_2 > 0$ and $E_\ell \leq E \leq E_f$. Let
\[ C = 2(E - E_\ell),~ w_i = \frac {p_i}{1 - p_i},~ i \in \{1,2\}, \]
and define
\[ A_{\min} = \max \{0,C - w_2\},~ A_{\max} = \min \{C,w_1\}. \]
Then
\[ L(\bp,E) = \min_{A_{\min} \leq A \leq A_{\max}} F(A), \]
where
\[ F(A) = p_1 + p_2 - \frac {1}{2}\left[p_1f\left(\frac {A}{w_1}\right) + p_2f\left(\frac {C - A}{w_2}\right)\right]. \]
The minimizer $A^*$ is unique, and the optimal continuation probabilities are
\[ r_1^* = \frac {A^*}{w_1},~ r_2^* = \frac {C - A^*}{w_2}. \]
For $E_\ell < E < E_f$, let $A_0$ be the unique solution in $(0,C)$ to
\[ (1 - p_1)\log \left(1 + \frac {w_1}{A}\right) = (1 - p_2)\log \left(1 + \frac {w_2}{C - A}\right). \]
Then
\[
A^* =
\begin{cases}
A_{\min}, & A_0 < A_{\min},\\
A_0, & A_{\min} \leq A_0 \leq A_{\max},\\
A_{\max}, & A_0 > A_{\max}.
\end{cases}
\]
At the two endpoints $E = E_\ell$ and $E = E_f$, the optimal continuation probabilities are $(0,0)$ and $(1,1)$, respectively.
\end{corollary}

\begin{IEEEproof}
By Lemma~\ref{lem:lower_bound_coding_n_2}, the continuation probabilities satisfy
\[ w_1r_1 + w_2r_2 = C,~ 0 \leq r_1,r_2 \leq 1. \]
Setting $A = w_1r_1$ gives
\[ r_1 = \frac {A}{w_1},~ r_2 = \frac {C - A}{w_2}. \]
The constraints on $r_1$ and $r_2$ are therefore equivalent to
\[ 0 \leq A \leq w_1,~ 0 \leq C - A \leq w_2, \]
which yields $A_{\min} \leq A \leq A_{\max}$. Substituting the expressions for $r_1$ and $r_2$ into the leakage formula in Lemma~\ref{lem:lower_bound_coding_n_2} gives the objective function $F(A)$.

If $E = E_\ell$, then $C = 0$, so the cost constraint forces $r_1 = r_2 = 0$. Similarly, if $E = E_f$, then $C = w_1 + w_2$, which forces $r_1 = r_2 = 1$.

Now suppose that $E_\ell < E < E_f$. Since $f$ is defined and strictly concave on $[0,\infty)$, the function $F$ is strictly convex on $[0,C]$. For $0 < A < C$, differentiating $F$ gives
\begin{align*}
F'(A) &= \frac {1}{2}\left[\frac {p_2}{w_2}f'\left(\frac {C - A}{w_2}\right) - \frac {p_1}{w_1}f'\left(\frac {A}{w_1}\right)\right]\\
&= \frac {1}{2}\left[(1 - p_2)\log \left(1 + \frac {w_2}{C - A}\right) - (1 - p_1)\log \left(1 + \frac {w_1}{A}\right)\right].
\end{align*}
The derivative $F'(A)$ is continuous and strictly increasing on $(0,C)$, with
\[ \lim_{A \to 0^+} F'(A) = -\infty,~ \lim_{A \to C^-} F'(A) = +\infty. \]
Hence, there exists a unique $A_0 \in (0,C)$ satisfying $F'(A_0) = 0$, or equivalently,
\[ (1 - p_1)\log \left(1 + \frac {w_1}{A_0}\right) = (1 - p_2)\log \left(1 + \frac {w_2}{C - A_0}\right). \]

Since $F$ is strictly decreasing on $[0,A_0]$ and strictly increasing on $[A_0,C]$, its minimum over the feasible interval is attained at $A_0$ whenever $A_0 \in [A_{\min},A_{\max}]$. If $A_0 < A_{\min}$, then $F$ is strictly increasing throughout the feasible interval, so $A^* = A_{\min}$. Similarly, if $A_0 > A_{\max}$, then $A^* = A_{\max}$. Substituting $A^*$ into the expressions for $r_1$ and $r_2$ gives the unique optimal continuation probabilities.
\end{IEEEproof}

\subsection{Optimizing the Sampling Distribution}\label{subsec:two_files_sampling_distribution}
For fixed $p_1,p_2$, the other sampling probabilities affect the optimization in Lemma~\ref{lem:lower_bound_coding_n_2} only through $E_\ell(\bp)$. We first show that these other probabilities can be chosen equal. We will then prove that the two target directions can also be given equal probabilities.

For the symmetric family, set $p_1 = p_2 = p$ and give each of the other $q - 1$ points probability $(1 - 2p)/(q - 1)$. We require $0 \leq p \leq 1/2$ and $q - 2 + 2p > 0$ to exclude the rank-one case $q = 2$, $p = 0$. The costs are
\[ E_\ell(p) = 1 + \frac {p}{1 - p} + \frac {(q - 1)(1 - 2p)}{q - 2 + 2p},~ E_f(p) = E_\ell(p) + \frac {p}{1 - p}. \]

\begin{corollary}\label{cor:two_file_equalization}
Fix the target probabilities $p_1,p_2$ and a feasible expected cost $E$. Among all distributions matching those target probabilities, the smallest leakage is attained when
\[ p_y = \frac {1 - p_1 - p_2}{q - 1},~ y \in \cY \setminus \{\be_1,\be_2\}. \]
In particular, if $p_1 = p_2 = p > 0$, every scheme of expected cost $E$ satisfies $E \geq E_\ell(p)$ and
\[ L_{\cS} \geq 2p - p f\left(\min \left\{1,\frac {(1 - p)(E - E_\ell(p))}{p}\right\}\right). \]
For the symmetric distribution, this bound is attained for every $E \geq E_\ell(p)$.
\end{corollary}

\begin{IEEEproof}
Since the function $x \mapsto x/(1 - x)$ is strictly convex on $[0,1)$, Jensen's inequality yields
\[ \sum_{y \in \cY \setminus \{\be_1,\be_2\}} \frac {p_y}{1 - p_y} \geq \frac {(q - 1)(1 - p_1 - p_2)}{q - 2 + p_1 + p_2}, \]
with equality exactly when all remaining probabilities agree. Equalizing them cannot increase $E_\ell(\bp)$ and leaves the leakage in Lemma~\ref{lem:lower_bound_coding_n_2} unchanged for fixed $r_1,r_2$. Thus the user can run the same first-read rule and add independent reads to reach cost $E$ without increasing leakage.

For the symmetric distribution with $p > 0$ and $E_\ell(p) \leq E \leq E_f(p)$, the constraint fixes $r_1 + r_2$. Strict concavity of $f$ makes $r_1 = r_2$ optimal. Their common value is $(1 - p)(E - E_\ell(p))/p$. For $E \geq E_f(p)$, full recovery followed by independent reads gives zero leakage.
\end{IEEEproof}

For a systematic $[n,2]$ MDS matrix, $p_1 = p_2 = 1/n$ and the $n - 2$ other sampled directions each have probability $1/n$. For $2 \leq E \leq 2 + 1/(n - 1)$, Lemma~\ref{lem:lower_bound_coding_n_2} with $r_1 = r_2 = (n - 1)(E - 2)$ recovers Example~\ref{ex:mds_two_files}. Here the constraint fixes $r_1 + r_2$, so concavity of $f$ makes this choice optimal for the fixed matrix.

We first determine the two endpoints of the optimal tradeoff. Define
\[ E_*(q) = 2\sqrt{2} - 1 + \frac {3 - 2\sqrt{2}}{q},~ p^* = \frac {\sqrt{2}(q - 1) - (q - 2)}{2 + \sqrt{2}(q - 1)}. \]
The next proposition determines the minimum download cost both with and without a perfect privacy constraint. The first value agrees with the optimum for the maximum expected recovery time in~\cite[Theorem~1]{boruchovsky2025making}. At the optimizing symmetric distribution, both information files have the same expected recovery time.

\begin{proposition}\label{prop:two_file_endpoints}
Among all sampling distributions on $\cY$ with spanning support, the minimum cost is $E_*(q)$. The least-cost scheme attains it at the symmetric distribution with $p = p^*$. The minimum perfectly private cost is $2 + 1/q$. The full-recovery scheme attains it under the uniform distribution on $\cY$.
\end{proposition}

\begin{IEEEproof}
For an arbitrary distribution, let $p = (p_1 + p_2)/2$. Applying convexity separately to the two target probabilities and the other $q - 1$ probabilities establishes $E_{\cS} \geq E_\ell(\bp) \geq E_\ell(p)$. On the interior of the feasible interval,
\[ E_\ell'(p) = \frac {1}{(1 - p)^2} - \frac {2(q - 1)^2}{(q - 2 + 2p)^2},~ E_\ell''(p) = \frac {2}{(1 - p)^3} + \frac {8(q - 1)^2}{(q - 2 + 2p)^3} > 0. \]
The unique stationary point $p^*$ lies in $(0,1/2)$. Strict convexity shows that it is the unique minimizer, including the feasible endpoints. Equality in the two convexity bounds requires $p_1 = p_2$ and equal probabilities on the other $q - 1$ points. Substitution gives $E_\ell(p^*) = E_*(q)$. Taking $r_1 = r_2 = 0$ attains this cost. By symmetry, the maximum of the two expected recovery times equals their average here. Since the maximum always bounds the average from above, the same distribution minimizes both criteria.

For a fixed distribution, the minimum perfectly private cost is $E_f(\bp)$. Indeed, $f(r) \leq f(1) = 2$ on $[0,1]$, with equality only at $r = 1$. Lemma~\ref{lem:lower_bound_coding_n_2} therefore requires $r_i = 1$ for every $i$ with $p_i > 0$ at zero leakage. If $p_i = 0$, the first draw cannot recover file $i$. Strict convexity of $x/(1 - x)$ now gives
\[ E_f(\bp) = 1 + \sum_{y \in \cY} \frac {p_y}{1 - p_y} \geq 1 + (q + 1) \frac {1/(q + 1)}{1 - 1/(q + 1)} = 2 + \frac {1}{q}, \]
with equality only at the uniform distribution.
\end{IEEEproof}

Let $\overline{L}(q,E) = \inf_{\bp} L(\bp,E)$, where the infimum ranges over all real sampling distributions on $\cY$ with spanning support. We now show that symmetric distributions attain the entire boundary between the endpoints of Proposition~\ref{prop:two_file_endpoints}.

\begin{theorem}\label{thm:two_file_optimal_tradeoff}
For every $E_*(q) \leq E \leq 2 + 1/q$,
\[ \overline{L}(q,E) = \min_{\substack{0 < p \leq 1/2\\ E_\ell(p) \leq E \leq E_f(p)}} \left\{2p - p f\left(\frac {(1 - p)(E - E_\ell(p))}{p}\right)\right\}. \]
The minimum is attained by a symmetric sampling distribution and the strategy described in Lemma~\ref{lem:lower_bound_coding_n_2} with equal continuation probabilities. For $E \geq 2 + 1/q$, one has $\overline{L}(q,E) = 0$.
\end{theorem}

Appendix~\ref{app:two_file_symmetry} minimizes $L + \lambda E$ for each $\lambda > 0$. The minimizing distribution is symmetric, and its cost varies continuously with $\lambda$. This gives every cost strictly between the endpoints.

Theorem~\ref{thm:two_file_optimal_tradeoff} characterizes the optimal cost--leakage tradeoff over all sampling distributions with spanning support. Since finite generator matrices induce rational sampling probabilities, a natural question is whether this restriction affects the optimal tradeoff. The following corollary shows that the two optimal leakage boundaries coincide except at the minimum-cost endpoint.

\begin{corollary}\label{cor:two_file_finite_length}
For every prime power $q$, we have $E(q,2) = E_*(q)$, although no finite generator matrix attains this minimum cost. Moreover,
\[
L(q,2,1,E) =
\begin{cases}
+\infty, & E = E_*(q),\\
\overline{L}(q,E), & E > E_*(q).
\end{cases}
\]
The pair $(E_*(q),2p^*)$ belongs to the closure of the single-server achievable region over finite generator matrices.
\end{corollary}

\begin{IEEEproof}
By Lemma~\ref{lem:projective_reduction}, every scheme for a finite generator matrix can be simulated in the projective model under a rational sampling distribution without increasing either the download cost or the privacy leakage. Independent additional queries can restore the prescribed download cost while preserving the leakage bound. Conversely, any sampling distribution $\bp$ with rational probabilities and spanning support can be realized by a finite generator matrix. Indeed, choosing $n$ to be a common denominator of the probabilities $p_y$ and including $np_y$ copies of each $y \in \cY$ gives the desired matrix. Consequently, restricting the optimization to finite generator matrices is equivalent to restricting the sampling probabilities to rational numbers. In particular,
\[ E(q,2) \geq E_*(q),~ L(q,2,1,E) \geq \overline{L}(q,E). \]

We first consider the minimum-cost endpoint. By the equality conditions in the proof of Proposition~\ref{prop:two_file_endpoints}, the unique sampling distribution attaining $E_*(q)$ is the symmetric distribution with $p = p^*$. The stationary-point equation
\[ \frac {q - 2 + 2p^*}{1 - p^*} = \sqrt{2}(q - 1) \]
implies that $p^*$ is irrational. Hence, no finite generator matrix attains $E_*(q)$, and $L(q,2,1,E_*(q)) = +\infty$ under our convention. On the other hand, for rational $p'$ approaching $p^*$, the least-cost schemes for the corresponding finite generator matrices satisfy
\[ (E_{\cS_\ell},L_{\cS_\ell}) = (E_\ell(p'),2p') \to (E_*(q),2p^*). \]
This proves that $E(q,2) = E_*(q)$ and that $(E_*(q),2p^*)$ belongs to the closure of the achievable region.

Now fix $E_*(q) < E < 2 + 1/q$. To establish the reverse inequality $L(q,2,1,E) \leq \overline{L}(q,E)$, we approximate the optimal sampling probabilities by rational numbers and adjust the continuation probabilities to maintain the prescribed download cost.

Let $p$ attain the minimum in Theorem~\ref{thm:two_file_optimal_tradeoff}. Then $E_\ell(p) \leq E$ and $E_\ell(p^*) = E_*(q) < E$. If $p \neq p^*$, the convexity of $E_\ell$ implies that $E_\ell(p') < E$ for every $p'$ strictly between $p$ and $p^*$. If $p = p^*$, the same inequality holds for all $p'$ sufficiently close to $p$ by continuity. In either case, we can choose a rational number $p' \in (0,1/2]$ arbitrarily close to $p$ with $E_\ell(p') < E$. By Proposition~\ref{prop:two_file_endpoints}, we therefore have
\[ E_\ell(p') < E < 2 + 1/q \leq E_f(p'). \]
For the finite generator matrix realizing the symmetric distribution with parameter $p'$, choose
\[ r_1 = r_2 = \frac {(1 - p')(E - E_\ell(p'))}{p'}. \]
The preceding inequalities ensure that both continuation probabilities lie in $(0,1)$. By Lemma~\ref{lem:lower_bound_coding_n_2}, the resulting scheme satisfies
\begin{align*}
E_{\cS} &= E_\ell(p') + \frac {p'r_1}{1 - p'} = E,\\
L_{\cS} &= 2p' - p'f\left(\frac {(1 - p')(E - E_\ell(p'))}{p'}\right).
\end{align*}
By continuity of $E_\ell$ and $f$, as $p' \to p$, we obtain
\[ L_{\cS} \to 2p - pf\left(\frac {(1 - p)(E - E_\ell(p))}{p}\right) = \overline{L}(q,E). \]
Thus, finite generator matrices can achieve privacy leakage arbitrarily close to $\overline{L}(q,E)$ at cost exactly $E$, proving the desired equality.

Finally, the uniform sampling distribution on $\cY$ is realized by a simplex generator matrix. By Proposition~\ref{prop:two_file_endpoints}, the full-recovery scheme achieves perfect privacy at cost $2 + 1/q$. Independent additional queries preserve perfect privacy and yield
\[ L(q,2,1,E) = \overline{L}(q,E) = 0,~ E \geq 2 + \frac {1}{q}. \]
\end{IEEEproof}

\begin{figure}[t]
\centering
\includegraphics[width=0.5\textwidth]{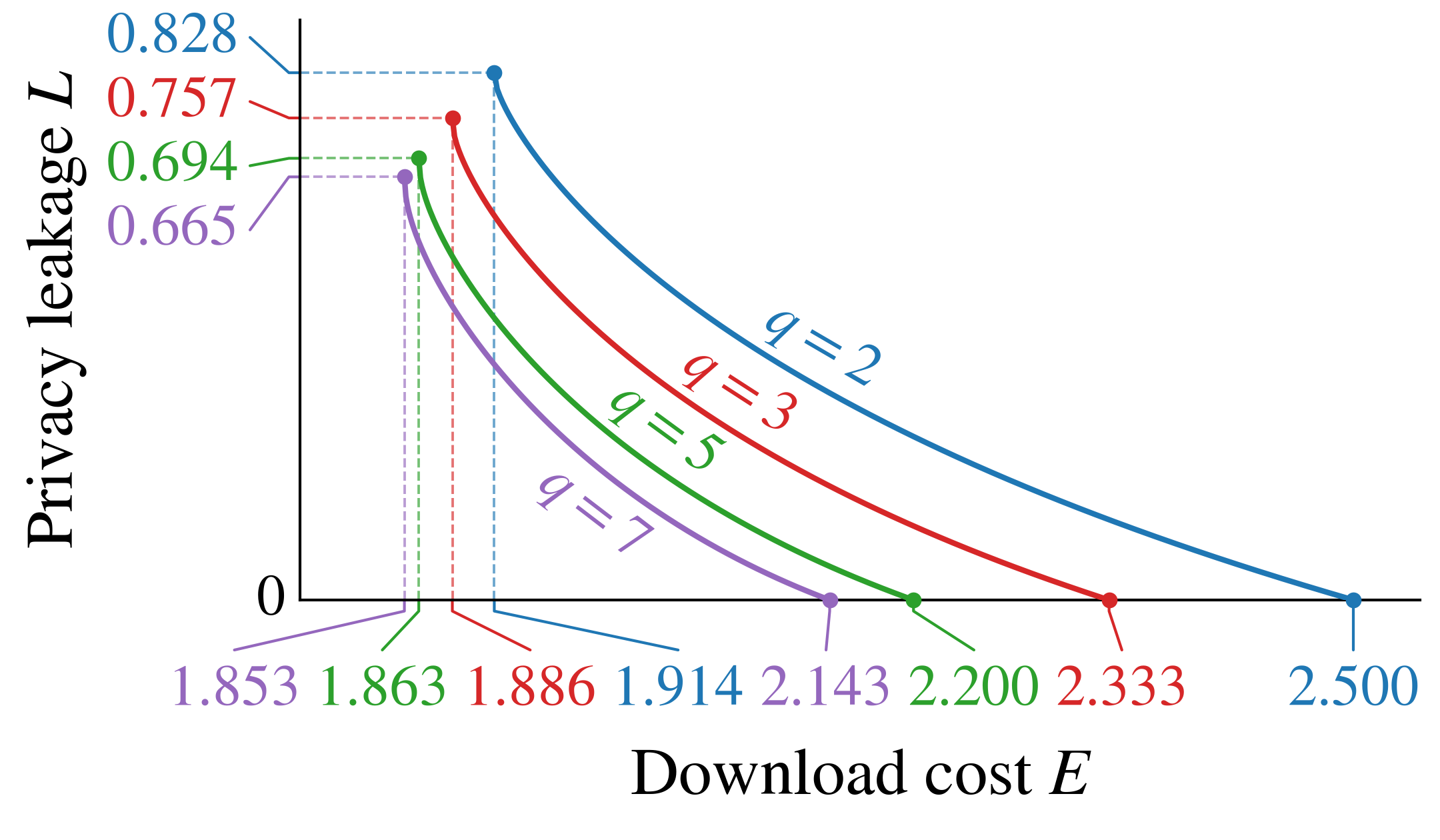}
\caption{Optimal single-server cost--leakage tradeoff for $k = 2$ and $q \in \{2,3,5,7\}$. By Corollary~\ref{cor:two_file_finite_length}, finite generator matrices can approach every point on each curve, but none attains the left endpoint.}\label{fig:q2_3_5_7}
\end{figure}

Figure~\ref{fig:q2_3_5_7} illustrates the optimal cost--leakage tradeoff for two information files over four different field sizes. For each $q$, the curve extends from the minimum-cost endpoint $(E_*(q),2p^*)$ to the perfect-privacy endpoint $(2 + 1/q,0)$. For each intermediate cost $E$, we compute $\overline{L}(q,E)$ by minimizing the one-variable expression in Theorem~\ref{thm:two_file_optimal_tradeoff}. Since $E_f(p) \geq 2 + 1/q$ for every admissible $p$, the feasible interval consists of all $p \in (0,1/2]$ satisfying $E_\ell(p) \leq E$.

\section{DNA PIR Schemes for Multiple Servers}\label{sec:multiple_servers}

By Theorem~\ref{thm:single_full}, achieving perfect privacy with a single server requires the user to collect enough responses to recover all $k$ information files. With multiple non-colluding servers storing identical copies of the encoded database, the user can combine responses from different servers, while each server observes only its own response sequence and its length. This allows the user to recover the desired file privately without necessarily recovering the entire database.

Motivated by this observation, we address the second part of the problem posed in Section~\ref{sec:preliminaries}. Our goal is to determine the asymptotically optimal download cost under perfect privacy as the number of servers grows and to investigate how many servers are needed to approach this cost.

We first construct a perfectly private scheme for generator matrices whose information files have identical recovery-time distributions. We then extend the construction to arbitrary generator matrices and establish a matching asymptotic lower bound on the download cost. Finally, we investigate how many servers suffice to achieve perfect privacy at cost $k + o(1)$ for systematic MDS codes and simplex codes.

\subsection{Equal Recovery-Time Distributions and General Matrices}\label{subsec:recovery_balanced_multiple_servers}

In our first construction, each of the first $s - 1$ servers receives either no queries or a fixed batch of queries. To keep the activation probability of each server independent of $X$, we use a condition on the entire distribution of the time to recover a file.

\begin{definition}\label{def:recovery_balanced_generator_matrices}
A generator matrix $G$ of rank $k$ is \emph{information-file-recovery-balanced} if the recovery times $\tau_{\be_1},\ldots,\tau_{\be_k}$ have the same distribution. Equivalently, for every integer $t \geq 0$, the probability $\Pr (\tau_{\be_i} > t)$ is the same for every $i \in [k]$.
\end{definition}

If $G$ satisfies Definition~\ref{def:recovery_balanced_generator_matrices}, then $\bbE[\tau_{\be_i}] = E_{\mathrm{avg}}[G]$ for every $i \in [k]$. The following example illustrates this distributional condition and shows that equal expected recovery times alone do not suffice to guarantee it.

\begin{example}\label{ex:equal_means}
Consider the binary generator matrix $G = [\be_1,\be_2,\be_1 + \be_2]$ from Example~\ref{exm:random_query}. For any $t \geq 1$, file $x_1$ remains unrecoverable after $t$ reads if and only if all $t$ sampled columns are equal to $\be_2$ or all are equal to $\be_1 + \be_2$. By symmetry, we have
\[ \Pr (\tau_{\be_1} > t) = \Pr (\tau_{\be_2} > t) = 2\left(\frac {1}{3}\right)^t,~ t \geq 1. \]
Thus, $G$ satisfies Definition~\ref{def:recovery_balanced_generator_matrices}, and both information files have expected recovery time
\[ \bbE[\tau_{\be_1}] = \bbE[\tau_{\be_2}] = 1 + 2\sum_{t = 1}^{\infty} \left(\frac {1}{3}\right)^t = 2. \]

Now consider three information files over $\bbF_2$ and the generator matrix
\[ G' = [\be_1,\be_1,\be_2,\be_2,\be_1 + \be_2,\be_1 + \be_2,\be_3,\be_3,\be_3]. \]
Since sampling $\be_3$ does not contribute to the recovery of $x_1$ or $x_2$, file $x_1$ remains unrecoverable after $t$ reads if and only if all sampled columns belong to $\{\be_2,\be_3\}$ or all belong to $\{\be_1 + \be_2,\be_3\}$. These two events overlap exactly when all sampled columns are equal to $\be_3$. Hence, by inclusion--exclusion and symmetry,
\[ \Pr (\tau_{\be_1} > t) = \Pr (\tau_{\be_2} > t) = 2\left(\frac {5}{9}\right)^t - \left(\frac {1}{3}\right)^t,~ t \geq 1. \]
On the other hand, recovering $x_3$ requires sampling $\be_3$ at least once, so
\[ \Pr (\tau_{\be_3} > t) = \left(\frac {2}{3}\right)^t,~ t \geq 1. \]
Summing the tail probabilities gives
\begin{align*}
\bbE[\tau_{\be_1}] = \bbE[\tau_{\be_2}] &= 1 + \sum_{t = 1}^{\infty} \left[2\left(\frac {5}{9}\right)^t - \left(\frac {1}{3}\right)^t\right] = 3,\\
\bbE[\tau_{\be_3}] &= 1 + \sum_{t = 1}^{\infty} \left(\frac {2}{3}\right)^t = 3.
\end{align*}
Although all three information files have the same expected recovery time, their recovery-time distributions differ. For instance,
\[ \Pr (\tau_{\be_1} = 1) = \frac {2}{9},~ \Pr (\tau_{\be_3} = 1) = \frac {1}{3}. \]
Thus, $G'$ does not satisfy Definition~\ref{def:recovery_balanced_generator_matrices}.
\end{example}

We now use equality of the tail probabilities at batch boundaries to decide whether to query another server.

\begin{construction}\label{cons:perfect_private_multiple_servers_recovery_balanced}
Fix integers $s \geq 2$ and $d \geq 1$, and suppose $G$ satisfies Definition~\ref{def:recovery_balanced_generator_matrices}. Given $X = x_i$, the user proceeds in two stages.
\begin{enumerate}
\item Visit preliminary servers $1,\ldots,s - 1$ in order. If the responses already determine $x_i$, leave the remaining preliminary servers unqueried. Otherwise, query the current server $d$ times. Complete the batch even if $x_i$ becomes recoverable during the batch.
\item If the responses still do not determine $x_i$, query server $s$ until its own sampled columns span $\bbF_q^k$. Otherwise, leave server $s$ unqueried.
\end{enumerate}
\end{construction}

Each active preliminary server returns a fixed number of samples. The final server, if active, uses a full-recovery rule independent of the desired index. We now check the activation probabilities and compute the total cost.

\begin{theorem}\label{thm:perfect_private_multiple_servers_recovery_balanced}
If $G$ satisfies Definition~\ref{def:recovery_balanced_generator_matrices}, then Construction~\ref{cons:perfect_private_multiple_servers_recovery_balanced} is perfectly private and has cost
\begin{align*}
E_{\cS} &= d\bbE\left[\min \left\{\left\lceil\frac {\tau_{\be_1}}{d}\right\rceil,s - 1\right\}\right] + \Pr \bigl(\tau_{\be_1} > (s - 1)d\bigr)E_{\mathrm{all}}[G]\\
&\leq \bbE[\tau_{\be_1}] + d - 1 + \Pr \bigl(\tau_{\be_1} > (s - 1)d\bigr)E_{\mathrm{all}}[G].
\end{align*}
\end{theorem}

\begin{IEEEproof}
The preliminary stage uses at most $(s - 1)d$ reads. If the desired file is still missing, the final server permits full recovery in finite expected time because $G$ has rank $k$. The scheme therefore terminates almost surely and recovers the desired file without error.

Given $X = x_i$, server $w \in [s - 1]$ is active with probability $\Pr (\tau_{\be_i} > (w - 1)d)$. This probability is the same for every $i$ by Definition~\ref{def:recovery_balanced_generator_matrices}. Activation precedes any observation from that server. If active, the server returns $d$ independent uniform samples. Otherwise its transcript is empty. Thus the law of $R^w$ does not depend on $i$.

Server $s$ is active with probability $\Pr (\tau_{\be_i} > (s - 1)d)$, also independent of $i$. Upon activation it takes fresh samples until its own span has rank $k$. This rule does not depend on $i$, so $I(X;R^w) = 0$ for all $w \in [s]$.

On the infinite sample sequence, the number of active preliminary servers is $\min \{\lceil\tau_{\be_i}/d\rceil,s - 1\}$. The final server is active exactly when $\tau_{\be_i} > (s - 1)d$ and then costs $E_{\mathrm{all}}[G]$ reads on average. Since the distribution of $\tau_{\be_i}$ is the same for all $i$, taking expectations gives the cost identity. The pointwise inequality
\[ d \min \left\{\left\lceil\frac {\tau_{\be_i}}{d}\right\rceil,s - 1\right\} \leq \tau_{\be_i} + d - 1 \]
provides the upper bound.
\end{IEEEproof}

With one read per preliminary server, the only source of extra cost is the final full-recovery stage.

\begin{corollary}\label{cor:recovery_balanced_multiple_servers}
For a fixed $G$ satisfying Definition~\ref{def:recovery_balanced_generator_matrices}, Construction~\ref{cons:perfect_private_multiple_servers_recovery_balanced} with $d = 1$ satisfies
\[ E_{\mathrm{avg}}[G] \leq E_{\cS} \leq E_{\mathrm{avg}}[G] + \Pr (\tau_{\be_1} > s - 1)E_{\mathrm{all}}[G]. \]
In particular, $E_{\cS} = E_{\mathrm{avg}}[G] + o(1)$ as $s \to \infty$.
\end{corollary}

\begin{IEEEproof}
The lower bound is the minimum cost without privacy. The upper bound follows from Theorem~\ref{thm:perfect_private_multiple_servers_recovery_balanced}. Since $G$ is fixed and has full row rank, $E_{\mathrm{all}}[G]$ is finite and $\Pr (\tau_{\be_1} > s - 1) \to 0$.
\end{IEEEproof}

For a general matrix, both the number of preliminary batches and the probability of querying the final server can depend on the desired index. Appendix~\ref{app:perfect_private_multiple_servers_general} uses extra queries to equalize the expected number of preliminary batches and the probability of activating the final server across desired indices. The user assigns roles to the servers by a private random permutation. The next theorem gives the limiting cost and a matching lower bound.

\begin{theorem}\label{thm:general_many_servers_optimal_cost}
For every fixed rank-$k$ generator matrix $G$, there are perfectly private schemes with $s$ servers such that
\[ E_{\cS} = E_{\max}[G] + o(1) = \max_{i \in [k]} \bbE[\tau_{\be_i}] + o(1)~\text{as }s \to \infty. \]
Every perfectly private scheme for $G$ has cost at least $E_{\max}[G]$, regardless of the number of servers.
\end{theorem}

The proof is given in Appendix~\ref{app:perfect_private_multiple_servers_general}. Since the maximum of finitely many numbers equals their average if and only if all are equal, the limiting cost coincides with $E_{\mathrm{avg}}[G]$ precisely when all $k$ information files have the same expected recovery time. In particular, for the matrix $G'$ in Example~\ref{ex:equal_means}, the limiting cost is $E_{\max}[G'] = E_{\mathrm{avg}}[G'] = 3$, even though the recovery times of the three information files are not identically distributed.

\subsection{Analysis of Systematic MDS Codes}\label{subsec:systematic_mds_single_read_multiple_servers}

Recall that $G_{\mathrm{MDS}}$ is a systematic $[n,k]$ MDS generator matrix with $2 \leq k \leq n$. As in Section~\ref{sec:MDS_SRS}, file $i$ remains unrecoverable after $t$ reads exactly when column $i$ has not appeared and fewer than $k$ distinct indices have appeared. Interchanging two systematic indices preserves the sampling law and exchanges their recovery events. Thus $G_{\mathrm{MDS}}$ satisfies Definition~\ref{def:recovery_balanced_generator_matrices}. We bound its common recovery-time tail to obtain sufficient server counts for Construction~\ref{cons:perfect_private_multiple_servers_recovery_balanced}.

For the first two rows of Table~\ref{tab:coding_gain}, we can compute the tail probabilities exactly. Let $u_{t,r}$ be the probability that the first $t$ reads omit column $1$ and contain exactly $r$ distinct indices, where $0 \leq r < k$. Set $u_{0,0} = 1$, $u_{0,r} = 0$ for $1 \leq r < k$, and $u_{t,-1} = 0$. For $0 \leq r < k$, a repeat preserves $r$. To move from $r - 1$ to $r$, the next index must avoid column $1$ and all $r - 1$ observed indices. Hence
\[ u_{t + 1,r} = \frac {r}{n}u_{t,r} + \frac {n - r}{n}u_{t,r - 1},~ P_t = \Pr (\tau_{\be_1} > t) = \sum_{r = 0}^{k - 1} u_{t,r}. \]
The uncoded case uses $G = I_k$ and $n = k$, so $P_t = (1 - 1/k)^t$. For each $s \geq 2$, summing the activation probabilities of the preliminary servers in Theorem~\ref{thm:perfect_private_multiple_servers_recovery_balanced} gives
\[ E_{\cS} = d \sum_{j = 0}^{s - 2} P_{jd} + P_{(s - 1)d}E_{\mathrm{all}}[G_{\mathrm{MDS}}] \leq k + d - 1 + P_{(s - 1)d}E_{\mathrm{all}}[G_{\mathrm{MDS}}]. \]
Starting at $s = 2$ and increasing $s$ until the indicated expression is at most $51$ gives the counts in Table~\ref{tab:coding_gain}. The bound column uses the right-hand side with $d = 1$. The two exact columns use the equality with $d = 1$ and $d = 2$, respectively.

For general $n,k$, the following bound avoids the recursion. It counts sets of indices that have not yet appeared when the target remains unrecoverable.
\begin{lemma}\label{lem:systematic_mds_recovery_tail}
Let $G_{\mathrm{MDS}}$ be a systematic $[n,k]$ MDS generator matrix with $2 \leq k \leq n$. For all integers $t \geq 0$ and $0 \leq r \leq n - k$,
\[ P_t \leq \frac {\binom {n - 1}{r}}{\binom {n - k}{r}}\left(1 - \frac {r + 1}{n}\right)^t. \]
\end{lemma}

\begin{IEEEproof}
Let $S$ be the set of indices seen in the first $t$ reads. On $\{\tau_{\be_1} > t\}$, we have $1 \notin S$ and $|S| \leq k - 1$. At least $n - k$ indices in $[n] \setminus \{1\}$ are then absent. Thus at least $\binom {n - k}{r}$ sets $U \subseteq [n] \setminus \{1\}$ of size $r$ satisfy $S \cap (U \cup \{1\}) = \varnothing$. For fixed $U$, each draw avoids its $r$ indices and index $1$ with probability $1 - (r + 1)/n$. Taking the expectation of the number of such sets gives
\[ \binom {n - k}{r} P_t = \binom {n - k}{r} \Pr (\tau_{\be_1} > t) \leq \sum_{\substack{U \subseteq [n] \setminus \{1\}\\ |U| = r}} \Pr \bigl(S \cap (U \cup \{1\}) = \varnothing\bigr) = \binom {n - 1}{r}\left(1 - \frac {r + 1}{n}\right)^t. \]
Dividing by $\binom {n - k}{r} > 0$ proves the bound.
\end{IEEEproof}

We now use Lemma~\ref{lem:systematic_mds_recovery_tail} to bound the download cost of Construction~\ref{cons:perfect_private_multiple_servers_recovery_balanced} and determine a sufficient number of servers for a prescribed download cost. Each active preliminary server supplies $d$ reads, so completing the last batch requires at most $d - 1$ additional reads after the desired file becomes recoverable.

Throughout the remainder of this subsection, let $c = n - k$ denote the redundancy. By~\eqref{eq:all_costs}, the expected number of reads required to recover all information files is $E_{\mathrm{all}}[G_{\mathrm{MDS}}] = n(H_n - H_c)$.

\begin{theorem}\label{thm:systematic_mds_single_read_server_bound}
Let $G_{\mathrm{MDS}}$ be a systematic $[n,k]$ MDS generator matrix with $2 \leq k \leq n$. For Construction~\ref{cons:perfect_private_multiple_servers_recovery_balanced} with $s \geq 2$ servers and batch size $d \geq 1$, we have
\[ \bigl(n(H_n - H_c) - k\bigr)P_{(s - 1)d} \leq E_{\cS} - k \leq d - 1 + n(H_n - H_c)P_{(s - 1)d}. \]
In particular, for every $0 < \varepsilon < 1$, the condition
\[ s \geq 1 + \left\lceil\min_{r \in \{0,\ldots,c\}} \frac {\ln \binom {n - 1}{r} - \ln \binom {c}{r} + \ln \bigl(n(H_n - H_c)/\varepsilon\bigr)}{d\bigl(\ln n - \ln (n - r - 1)\bigr)}\right\rceil \]
is sufficient to guarantee
\[ k \leq E_{\cS} \leq k + d - 1 + \varepsilon. \]
\end{theorem}

\begin{IEEEproof}
Let $t = (s - 1)d$ be the maximum number of preliminary reads. By Theorem~\ref{thm:perfect_private_multiple_servers_recovery_balanced},~\eqref{eq:all_costs}, and~\eqref{eq:ave_costs},
\begin{align*}
E_{\cS} &= d \sum_{j = 0}^{s - 2} P_{jd} + n(H_n - H_c)P_t\\
&\leq k + d - 1 + n(H_n - H_c)P_t.
\end{align*}
Since $P_j$ is nonincreasing in $j$, we also have
\[ d \sum_{j = 0}^{s - 2} P_{jd} \geq \sum_{j = 0}^{t - 1} P_j. \]
Using $\sum_{j = 0}^{\infty} P_j = \bbE[\tau_{\be_1}] = k$, we obtain
\begin{align*}
E_{\cS} - k &\geq \sum_{j = 0}^{t - 1} P_j + n(H_n - H_c)P_t - \sum_{j = 0}^{\infty} P_j\\
&= n(H_n - H_c)P_t - \sum_{j = 0}^{\infty} P_{t + j}.
\end{align*}
If file $x_1$ remains unrecoverable after $t + j$ reads, then neither the first $t$ reads nor the last $j$ reads suffice to recover it. Since these two groups of reads are independent, $P_{t + j} \leq P_t P_j$. Consequently,
\begin{align*}
E_{\cS} - k &\geq n(H_n - H_c)P_t - P_t \sum_{j = 0}^{\infty} P_j\\
&= \bigl(n(H_n - H_c) - k\bigr)P_t.
\end{align*}

By Lemma~\ref{lem:systematic_mds_recovery_tail}, for every integer $0 \leq r \leq c$,
\[ n(H_n - H_c)P_t \leq n(H_n - H_c)\frac {\binom {n - 1}{r}}{\binom {c}{r}}\left(1 - \frac {r + 1}{n}\right)^{(s - 1)d}. \]
Since $r \leq c$ and $k \geq 2$, we have $0 < 1 - (r + 1)/n < 1$. Taking logarithms, the right-hand side is at most $\varepsilon$ if and only if
\[ (s - 1)d\bigl(\ln n - \ln (n - r - 1)\bigr) \geq \ln \binom {n - 1}{r} - \ln \binom {c}{r} + \ln \left(\frac {n(H_n - H_c)}{\varepsilon}\right). \]
Minimizing the resulting sufficient bound on $s - 1$ over $r$ and rounding up gives the stated condition.
\end{IEEEproof}

The sufficient condition in Theorem~\ref{thm:systematic_mds_single_read_server_bound} involves a minimization over $r$. When the redundancy is sufficiently large, an explicit choice of $r$ gives the following simpler bound.

\begin{corollary}\label{cor:systematic_mds_explicit_server_count}
Let $G$ be a systematic $[n,k]$ MDS generator matrix with $2 \leq k < n$. Consider Construction~\ref{cons:perfect_private_multiple_servers_recovery_balanced} with batch size $d \geq 1$. Suppose $0 < \varepsilon < 1$ and
\[ \ln \left(\frac {n(H_n - H_c)}{\varepsilon}\right) \leq \frac {c}{4}. \]
If
\[ s \geq 1 + \left\lceil\frac {n}{d}\left(\ln \left(\frac {n}{c}\right) + 2\sqrt{\frac {\ln \bigl(n(H_n - H_c)/\varepsilon\bigr)}{c}}\right)\right\rceil, \]
then
\[ k \leq E_{\cS} \leq k + d - 1 + \varepsilon. \]
\end{corollary}

\begin{IEEEproof}
Choose
\[ r = \left\lfloor\sqrt{c\ln \left(\frac {n(H_n - H_c)}{\varepsilon}\right)}\right\rfloor. \]
The assumption on $c$ gives $0 \leq r \leq c/2$. Using $-\ln (1 - x) \leq 2x$ for $0 \leq x \leq 1/2$, we obtain
\begin{align*}
\ln \left(\frac {\binom {n - 1}{r}}{\binom {c}{r}}\right) &= \sum_{j = 0}^{r - 1} \ln \left(\frac {n - 1 - j}{c - j}\right)\\
&\leq r \ln \left(\frac {n}{c}\right) - \sum_{j = 0}^{r - 1} \ln \left(1 - \frac {j}{c}\right)\\
&\leq r \ln \left(\frac {n}{c}\right) + \frac {2}{c}\sum_{j = 0}^{r - 1} j\\
&\leq r \ln \left(\frac {n}{c}\right) + \frac {r^2}{c}.
\end{align*}
By Lemma~\ref{lem:systematic_mds_recovery_tail}, the inequality $\ln (1 - x) \leq -x$ for $0 \leq x < 1$, and the assumed bound on $s$,
\begin{align*}
\ln P_{(s - 1)d} &\leq \ln \left(\frac {\binom {n - 1}{r}}{\binom {c}{r}}\right) + (s - 1)d \ln \left(1 - \frac {r + 1}{n}\right)\\
&\leq r \ln \left(\frac {n}{c}\right) + \frac {r^2}{c} - \frac {(r + 1)(s - 1)d}{n}\\
&\leq -\ln \left(\frac {n}{c}\right) + \frac {r^2}{c} - 2(r + 1)\sqrt{\frac {\ln \bigl(n(H_n - H_c)/\varepsilon\bigr)}{c}}\\
&\leq -\ln \left(\frac {n(H_n - H_c)}{\varepsilon}\right).
\end{align*}
The last inequality follows from
\[ r \leq \sqrt{c\ln \left(\frac {n(H_n - H_c)}{\varepsilon}\right)} < r + 1. \]
Thus $n(H_n - H_c)P_{(s - 1)d} \leq \varepsilon$, and the result follows from Theorem~\ref{thm:systematic_mds_single_read_server_bound}.
\end{IEEEproof}

The preceding results give sufficient conditions on the number of servers for a prescribed download cost. We now determine the asymptotic minimum number of servers required by Construction~\ref{cons:perfect_private_multiple_servers_recovery_balanced} for each fixed batch size $d \geq 1$.

Let $s_{\min}(d)$ denote the smallest integer $s \geq 2$ for which Construction~\ref{cons:perfect_private_multiple_servers_recovery_balanced} satisfies
\[ k \leq E_{\cS} \leq k + d - 1 + \frac {1}{n}. \]
The existence of such an $s$ follows from Theorem~\ref{thm:systematic_mds_single_read_server_bound}.

\begin{theorem}\label{thm:systematic_mds_asymptotic_server_count}
Consider a sequence of systematic $[n,k]$ MDS codes with $k \to \infty$. For every fixed integer $d \geq 1$, we have
\[
s_{\min}(d) \sim
\begin{cases}
\displaystyle \left(1 + \frac {\mathbf{1}_{\{d = 1\}}}{c + 1}\right)\frac {n}{d}\ln \left(\frac {n}{c + 1}\right), & c = o(k),\\[8pt]
\displaystyle \frac {-\ln (1 - \rho)}{\rho}\frac {k}{d}, & k/n \to \rho \in (0,1),\\[8pt]
\displaystyle \frac {k}{d}, & k = o(n).
\end{cases}
\]
\end{theorem}

The proof is given in Appendix~\ref{app:systematic_mds_asymptotic_server_count}. Theorem~\ref{thm:systematic_mds_asymptotic_server_count} shows that the number of servers grows superlinearly in $k$ when the code rate approaches $1$. In particular, for fixed redundancy $c \geq 0$,
\[
s_{\min}(d) \sim
\begin{cases}
\displaystyle \frac {c + 2}{c + 1}k \ln k, & d = 1,\\[6pt]
\displaystyle \frac {k \ln k}{d}, & d \geq 2.
\end{cases}
\]
The difference between the two cases arises from the additional reads needed to complete the last batch. For $d \geq 2$, the expected number of such reads falls short of $d - 1$ by an amount bounded away from zero. The prescribed download cost therefore allows a larger expected contribution from the final server than it does for $d = 1$.

When the code rate converges to a constant $\rho \in (0,1)$, the number of servers grows linearly in $k$. The coefficient $-\ln (1 - \rho)/\rho$ decreases to $1$ as $\rho \to 0$, in agreement with the low-rate result $s_{\min}(d) \sim k/d$.

Of particular interest is the case $d = 1$, in which the download cost approaches the minimum cost $k$ without privacy. The three asymptotic expressions in Theorem~\ref{thm:systematic_mds_asymptotic_server_count} then reduce to a single formula that holds for every sequence of code rates.

\begin{corollary}\label{cor:systematic_mds_asymptotic_server_count}
For every sequence of systematic $[n,k]$ MDS codes with $k \to \infty$, the minimum number of servers required by Construction~\ref{cons:perfect_private_multiple_servers_recovery_balanced} with $d = 1$ to achieve
\[ k \leq E_{\cS} \leq k + \frac {1}{n} \]
satisfies
\[ s_{\min}(1) \sim \frac {c + 2}{c + 1}n \ln \left(\frac {n}{c + 1}\right). \]
\end{corollary}

\begin{IEEEproof}
If $c = o(k)$, the result follows directly from Theorem~\ref{thm:systematic_mds_asymptotic_server_count} with $d = 1$.

If $k/n \to \rho \in (0,1)$ or $k = o(n)$, then $c \to \infty$ and $(c + 2)/(c + 1) \to 1$. Moreover,
\[
n \ln \left(\frac {n}{c + 1}\right) = -n \ln \left(1 - \frac {k - 1}{n}\right) \sim
\begin{cases}
\displaystyle \frac {-\ln (1 - \rho)}{\rho}k, & k/n \to \rho \in (0,1),\\[6pt]
k, & k = o(n),
\end{cases}
\]
where the second case uses $-\ln (1 - x) \sim x$ as $x \to 0$. Both expressions agree with Theorem~\ref{thm:systematic_mds_asymptotic_server_count}.

Finally, suppose the stated asymptotic equivalence fails. Then there exists a subsequence along which the ratio of the two sides remains bounded away from $1$. Since the code rates lie in $[0,1]$, this subsequence contains a further subsequence along which the code rate converges. Each possible limit is covered by one of the three cases above, giving a contradiction.
\end{IEEEproof}

In the uncoded case, Corollary~\ref{cor:systematic_mds_asymptotic_server_count} gives $s_{\min}(1) \sim 2k \ln k$. Adding a single parity symbol reduces the required number of servers to $(3/2 + o(1))k \ln k$. More generally, for fixed redundancy $c$, the coefficient $(c + 2)/(c + 1)$ decreases to $1$ as $c$ increases. If $c \to \infty$ and $c = o(k)$, then $s_{\min}(1) \sim k \ln (k/c)$.

\subsection{Two Servers with Simplex Codes}\label{subsec:two_servers_simplex}

For systematic MDS codes, Corollary~\ref{cor:systematic_mds_asymptotic_server_count} shows that Construction~\ref{cons:perfect_private_multiple_servers_recovery_balanced} with $d = 1$ requires at least $(1 - o(1))k$ servers to achieve a download cost of at most $k + 1/n$, regardless of the code rate. This raises the question of whether one can approach the minimum download cost $k$ under perfect privacy with a constant number of servers. By exploiting the symmetry of simplex codes, we construct a perfectly private two-server scheme that achieves a download cost of $k + o(1)$ over any fixed finite field.

Before presenting the scheme formally, we briefly explain the main idea. The user combines the responses from both servers and exploits the fact that server $2$ does not observe the responses from server $1$.

Let $k \geq 2$ and write $N_r = (q^r - 1)/(q - 1)$ for the number of projective points in an $r$-dimensional subspace of $\bbF_q^k$, where $0 \leq r \leq k$. Both servers store the same simplex codeword of length $N_k$. Suppose that the user wishes to recover $X = x_i$. For a fixed integer $1 \leq m \leq k - 1$, the user queries server $1$ until the sampled columns span an $m$-dimensional subspace $W$. By Section~\ref{sec:simplex_single_server}, $W$ is uniformly distributed over all such subspaces. Since the target rank is independent of $X$, privacy is guaranteed at server $1$.

If $\be_i \in W$, the user stops. Otherwise, the user queries server $2$ and can recover $x_i$ once $\be_i \in W + V$, where $V$ is the span of the columns sampled from server $2$. However, if the user always stopped upon recovery, each additional query would reveal to server $2$ that $\be_i \notin V$. To prevent this leakage, the user may continue querying even when $\be_i \in V$.

To determine the stopping probabilities, we first consider the probability of recovery when $\be_i \notin V$. More generally, for a fixed $r$-dimensional subspace $V \leq \bbF_q^k$ with $0 \leq r < k$ and a vector $\bu \notin V$, define
\[ \alpha_{m,r} = \Pr (\bu \in W + V), \]
where the probability is taken over the uniform choice of $W$.

For fixed $q$ and $k$, this probability depends only on $m$ and $r$. Indeed, by extending a basis of $V$ first by $\bu$ and then to a basis of $\bbF_q^k$, we see that any two such pairs $(V,\bu)$ are related by an invertible linear map. Such maps preserve the uniform distribution of $W$. We also set $\alpha_{m,k} = 1$.

The following lemma gives an explicit expression for $\alpha_{m,r}$, establishes the monotonicity needed to define the stopping probabilities, and provides a sum identity used to bound the download cost.

\begin{lemma}\label{lem:two_servers_simplex_incidence}
For every integer $1 \leq m \leq k - 1$, the incidence probabilities satisfy
\[ 0 < \frac {N_m}{N_k} = \alpha_{m,0} \leq \cdots \leq \alpha_{m,k - 1} < \alpha_{m,k} = 1,~ \sum_{r = 0}^{k - 1} \alpha_{m,r} = m. \]
Moreover, for $0 \leq r < k$,
\[ \alpha_{m,r} = \sum_{j = \max \{0,m + r - k\}}^{\min \{m,r\}} \frac {q^{(m - j)(r - j)}\qbin {r}{j}\qbin {k - r}{m - j}}{\qbin {k}{m}} \frac {q^{m - j} - 1}{q^{k - r} - 1}. \]
\end{lemma}

\begin{IEEEproof}
When $r = 0$, we have $V = \{0\}$. As shown in Section~\ref{sec:simplex_single_server}, the probability that a uniformly chosen $m$-dimensional subspace $W$ contains a fixed nonzero vector $\bu$ is
\[ \alpha_{m,0} = \Pr (\bu \in W) = \frac {q^m - 1}{q^k - 1} = \frac {N_m}{N_k} > 0. \]
For $1 \leq r < k$, fix an $r$-dimensional subspace $V$ and a vector $\bu \notin V$. Choose an $(r - 1)$-dimensional subspace $V' < V$. Since $W + V' \leq W + V$,
\[ \alpha_{m,r - 1} = \Pr (\bu \in W + V') \leq \Pr (\bu \in W + V) = \alpha_{m,r}. \]
When $r = k - 1$, the event $W \leq V$ has positive probability because $m \leq k - 1$. On this event, $W + V = V$ and hence $\bu \notin W + V$. It follows that $\alpha_{m,k - 1} < 1 = \alpha_{m,k}$.

To prove the sum identity, fix a chain of subspaces
\[ \{0\} = V_0 < V_1 < \cdots < V_k = \bbF_q^k,~ \dim V_r = r, \]
and choose $\bu_r \in V_{r + 1} \setminus V_r$ for each $0 \leq r < k$. Since $V_{r + 1} = V_r + \operatorname{span} (\bu_r)$, the dimension increases by one from $W + V_r$ to $W + V_{r + 1}$ exactly when $\bu_r \notin W + V_r$. Hence
\[ \dim (W + V_{r + 1}) - \dim (W + V_r) = 1 - \mathbf{1}_{\{\bu_r \in W + V_r\}}. \]
Summing over $r$ and taking expectations gives
\begin{align*}
k - m &= \bbE[\dim (W + V_k) - \dim (W + V_0)]\\
&= \sum_{r = 0}^{k - 1} (1 - \alpha_{m,r}) = k - \sum_{r = 0}^{k - 1} \alpha_{m,r},
\end{align*}
which proves the identity.

To derive the explicit formula for $\alpha_{m,r}$, fix $0 \leq r < k$ and condition on $\dim (W \cap V) = j$. Since $\dim (W + V) = m + r - j \leq k$, the possible values of $j$ satisfy
\[ \max \{0,m + r - k\} \leq j \leq \min \{m,r\}. \]
Choose a subspace $B$ such that $\bbF_q^k = V \oplus B$. Let $C = W \cap V$ and let $A$ be the image of $W$ under the projection onto $B$ along $V$. The kernel of this projection restricted to $W$ is $C$, so $\dim A = m - j$. There are $\qbin {r}{j}$ choices for $C$ and $\qbin {k - r}{m - j}$ choices for $A$.

Fix $C$ and $A$. For each $\ba \in A$, choose $\bv \in V$ such that $\ba + \bv \in W$. Any two such choices differ by an element of $C$, so the coset $\bv + C$ is uniquely determined by $\ba$. Since $W$ is a subspace, the map $\ba \mapsto \bv + C$ is linear. Conversely, each linear map $T:A \to V/C$ determines the subspace
\[ W = \{\ba + \bv:~ \ba \in A,~ \bv \in V,~ \bv + C = T(\ba)\}. \]
This subspace intersects $V$ in $C$ and projects onto $A$, so its dimension is $j + (m - j) = m$. This correspondence is bijective. Each of the $m - j$ basis vectors of $A$ has $q^{r - j}$ possible images in $V/C$, so each pair $(C,A)$ gives $q^{(m - j)(r - j)}$ choices for $W$. Dividing the total count by $\qbin {k}{m}$ gives
\[ \Pr \bigl(\dim (W \cap V) = j\bigr) = \frac {q^{(m - j)(r - j)}\qbin {r}{j}\qbin {k - r}{m - j}}{\qbin {k}{m}}. \]

For fixed $j$, every $(m - j)$-dimensional subspace of $B$ occurs equally often as the image $A$. The projection of $\bu$ onto $B$ is nonzero because $\bu \notin V$, and $\bu \in W + V$ exactly when $A$ contains this projection. By the same symmetry argument used for $\alpha_{m,0}$,
\[ \Pr \bigl(\bu \in W + V \mid \dim (W \cap V) = j\bigr) = \frac {q^{m - j} - 1}{q^{k - r} - 1}. \]
The law of total probability now gives the stated formula for $\alpha_{m,r}$.
\end{IEEEproof}

Fix a sequence of $t$ potential draws from server $2$ and let $r$ be their rank. For every desired file, we want the probability that the user makes more than $t$ queries to server $2$ to be $1 - \alpha_{m,r}$. If the $t$-th draw increases the rank from $r - 1$ to $r$, the stopping probability $\theta_{m,r}$ should therefore satisfy
\[ (1 - \alpha_{m,r - 1})(1 - \theta_{m,r}) = 1 - \alpha_{m,r}. \]
Accordingly, for $1 \leq r \leq k$, define
\[ \theta_{m,r} = \frac {\alpha_{m,r} - \alpha_{m,r - 1}}{1 - \alpha_{m,r - 1}}. \]
Lemma~\ref{lem:two_servers_simplex_incidence} ensures that $\theta_{m,r}$ is well defined, $0 \leq \theta_{m,r} \leq 1$, and $\theta_{m,k} = 1$.

\begin{construction}[Two-server simplex scheme]\label{constr:two_servers_simplex_m}
Fix an integer $1 \leq m \leq k - 1$. For $X = x_i$, the scheme $\cS_m$ consists of the following two stages.
\begin{enumerate}
\item Query server $1$ until the sampled columns span an $m$-dimensional subspace $W$. If $\be_i \in W$, recover $x_i$ and stop. Otherwise, proceed to server $2$.
\item Initialize $V = \{0\}$. After each query to server $2$, update $V$ to be the span of all columns sampled from that server. Continue querying if the rank remains unchanged. If the rank increases to $r$, proceed as follows.
\begin{itemize}
\item If $\be_i \notin V$, stop exactly when $\be_i \in W + V$.
\item If $\be_i \in V$, use a fresh independent private coin to stop with probability $\theta_{m,r}$ and continue with probability $1 - \theta_{m,r}$.
\end{itemize}
\end{enumerate}
\end{construction}

We now verify the prescribed continuation probabilities and use them to establish privacy at server $2$ and compute the expected download cost.

\begin{theorem}\label{thm:two_servers_simplex_privacy_cost}
For every integer $1 \leq m \leq k - 1$, the scheme $\cS_m$ in Construction~\ref{constr:two_servers_simplex_m} achieves perfect privacy with
\[ E_{\cS_m} = \sum_{r = 0}^{m - 1} \frac {N_k}{N_k - N_r} + \sum_{r = 0}^{k - 1} (1 - \alpha_{m,r})\frac {N_k}{N_k - N_r},~ L_{\cS_m} = 0. \]
\end{theorem}

\begin{IEEEproof}
Whenever the user stops, $\be_i$ lies in the span of the sampled columns, so the user can recover $x_i$. If the rank at server $2$ reaches $k$, the user stops on that draw because $\theta_{m,k} = 1$. The rank waiting times in Section~\ref{sec:simplex_single_server} therefore guarantee a finite expected download cost.

At server $1$, both the sampled columns and the target rank $m$ are independent of $X$, so $I(X;R^1) = 0$. By the symmetry of the simplex code, $W$ is uniform over all $m$-dimensional subspaces of $\bbF_q^k$.

To analyze the transcript of server $2$, let $Z_1,Z_2,\ldots$ be an infinite sequence of independent uniform draws from the columns of the simplex generator matrix. This sequence is independent of $W$, $X$, and the user's private coins. Each column uniquely identifies its index, so we can represent the transcript by $R^2 = (Z_1,\ldots,Z_{\tau_2})$, with $R^2 = \emptyset$ if $\tau_2 = 0$. For $t \geq 0$, let
\[ V_t = \operatorname{span} (Z_1,\ldots,Z_t),~ r_t = \dim V_t, \]
where $V_0 = \{0\}$. These subspaces are defined even if the user stops before making $t$ queries to server $2$.

We claim that for every $t \geq 0$ and $i \in [k]$,
\begin{equation}\label{eq:two_servers_simplex_continuation} \Pr (\tau_2 > t \mid Z_1,\ldots,Z_t,~ X = x_i) = 1 - \alpha_{m,r_t}. \end{equation}
For $t = 0$, the user queries server $2$ exactly when $\be_i \notin W$, which occurs with probability $1 - \alpha_{m,0}$.

Suppose that~\eqref{eq:two_servers_simplex_continuation} holds for $t - 1$, where $t \geq 1$. The event $\{\tau_2 > t - 1\}$ depends only on $X$, $W$, the private coins, and the first $t - 1$ draws. Since $Z_t$ is independent of these variables, conditioning on it does not change the probability of this event. Hence
\[ \Pr (\tau_2 > t - 1 \mid Z_1,\ldots,Z_t,~ X = x_i) = 1 - \alpha_{m,r_{t - 1}}. \]
If $r_t = r_{t - 1}$, the user cannot stop on the $t$-th draw, so the claim follows. It remains to consider $r_t = r_{t - 1} + 1$.

If $\be_i \notin V_t$, then $\be_i \notin V_j$ for every $0 \leq j \leq t$. The subspaces $W + V_j$ are nested and can change only when the rank increases. Thus $\tau_2 \leq t$ exactly when $\be_i \in W + V_t$, including the case $\be_i \in W$ in which $\tau_2 = 0$. Since $W$ remains uniform conditional on $Z_1,\ldots,Z_t$ and $X = x_i$, this event has probability $\alpha_{m,r_t}$.

If $\be_i \in V_t$, the user stops at the $t$-th response with probability $\theta_{m,r_t}$ upon reaching that response. By independence of the fresh private coin,
\begin{align*}
\Pr (\tau_2 > t \mid Z_1,\ldots,Z_t,~ X = x_i) &= (1 - \alpha_{m,r_t - 1})(1 - \theta_{m,r_t})\\
&= 1 - \alpha_{m,r_t}.
\end{align*}
This completes the induction.

For any nonempty sequence $\bz = (z_1,\ldots,z_t)$ of simplex columns, let $r_j$ denote the rank of its first $j$ columns. The infinite sequence begins with $\bz$ with probability $N_k^{-t}$. Conditional on this prefix and $X = x_i$, the probability of stopping after exactly $t$ queries to server $2$ is the difference between the continuation probabilities at $t - 1$ and $t$. Thus
\begin{align*}
\Pr (R^2 = \bz \mid X = x_i) &= N_k^{-t}\bigl((1 - \alpha_{m,r_{t - 1}}) - (1 - \alpha_{m,r_t})\bigr)\\
&= N_k^{-t}\bigl(\alpha_{m,r_t} - \alpha_{m,r_{t - 1}}\bigr).
\end{align*}
For the empty transcript, $\Pr (R^2 = \emptyset \mid X = x_i) = \alpha_{m,0}$. Neither probability depends on $i$, so $I(X;R^2) = 0$. Together with $I(X;R^1) = 0$, this proves perfect privacy.

It remains to compute the download cost. At rank $r < k$, the current span contains $N_r$ of the $N_k$ projective points. Each new draw increases the rank with probability $(N_k - N_r)/N_k$, so the waiting time for the next rank increase is geometric with mean $N_k/(N_k - N_r)$. Since the user queries server $1$ until the rank reaches $m$,
\[ \bbE[\tau_1] = \sum_{r = 0}^{m - 1} \frac {N_k}{N_k - N_r}. \]

In the infinite sequence for server $2$, each rank $r < k$ is reached almost surely. The number of indices $t$ with $r_t = r$ equals the waiting time for the next rank increase. Taking expectations gives
\[ \sum_{t = 0}^{\infty} \Pr (r_t = r) = \frac {N_k}{N_k - N_r},~ 0 \leq r < k. \]
Averaging~\eqref{eq:two_servers_simplex_continuation} over the first $t$ draws and summing the tail probabilities gives
\begin{align*}
\bbE[\tau_2 \mid X = x_i] &= \sum_{t = 0}^{\infty} \Pr (\tau_2 > t \mid X = x_i)\\
&= \sum_{t = 0}^{\infty} \sum_{r = 0}^{k - 1} (1 - \alpha_{m,r})\Pr (r_t = r)\\
&= \sum_{r = 0}^{k - 1} (1 - \alpha_{m,r})\sum_{t = 0}^{\infty} \Pr (r_t = r)\\
&= \sum_{r = 0}^{k - 1} (1 - \alpha_{m,r})\frac {N_k}{N_k - N_r}.
\end{align*}
The term with $r = k$ vanishes because $\alpha_{m,k} = 1$, and the interchange of sums is valid because all terms are nonnegative. The resulting expectation is independent of $i$. Adding the expected numbers of queries to the two servers gives the stated download cost.
\end{IEEEproof}

When $m = 1$, the user obtains a single projective point from server $1$. In this case, we can compute exactly how much $\cS_1$ reduces the download cost relative to the full-recovery scheme $\cS_f$.

\begin{corollary}\label{cor:two_servers_simplex_one_read}
For every prime power $q$ and every integer $k \geq 2$, the perfectly private scheme $\cS_1$ satisfies
\[ E_{\cS_1} = E_{\cS_f} - \sum_{j = 2}^{k} \frac {q - 1}{q^j - 1} < E_{\cS_f}. \]
In particular, $E_{\cS_1} = 2 + 1/[q(q + 1)]$ when $k = 2$.
\end{corollary}

\begin{IEEEproof}
Fix an $r$-dimensional subspace $V \leq \bbF_q^k$ with $0 \leq r < k$ and a vector $\bu \notin V$. Since $\dim W = 1$, we have $\bu \in W + V$ if and only if $W + V = V + \operatorname{span} (\bu)$. This equality holds precisely for the $N_{r + 1} - N_r = q^r$ projective points in $V + \operatorname{span} (\bu)$ that lie outside $V$. Since $W$ is uniformly distributed over all $N_k$ projective points,
\[ \alpha_{1,r} = \frac {q^r}{N_k},~ 0 \leq r < k. \]
Substituting this expression into the definition of the stopping probabilities gives
\[ \theta_{1,r} = \frac {q^r - q^{r - 1}}{N_k - q^{r - 1}}~(1 \leq r < k),~ \theta_{1,k} = 1. \]

By Theorem~\ref{thm:two_servers_simplex_privacy_cost} and~\eqref{eq:all_costs},
\begin{align*}
E_{\cS_1} &= 1 + \sum_{r = 0}^{k - 1} \left(1 - \frac {q^r}{N_k}\right)\frac {N_k}{N_k - N_r}\\
&= 1 + E_{\cS_f} - \sum_{r = 0}^{k - 1} \frac {(q - 1)q^r}{q^k - q^r}\\
&= 1 + E_{\cS_f} - \sum_{j = 1}^{k} \frac {q - 1}{q^j - 1}\\
&= E_{\cS_f} - \sum_{j = 2}^{k} \frac {q - 1}{q^j - 1}.
\end{align*}
Here we used $j = k - r$ and the fact that the term with $j = 1$ equals $1$. The remaining sum is positive since $k \geq 2$. For $k = 2$, we have $E_{\cS_f} = 2 + 1/q$, so
\[ E_{\cS_1} = 2 + \frac {1}{q} - \frac {1}{q + 1} = 2 + \frac {1}{q(q + 1)}. \]
\end{IEEEproof}

The next theorem shows that $\cS_m$ improves on full recovery for every $1 \leq m \leq k - 1$. It also gives a choice of $m$ for which the download cost approaches $k$ under perfect privacy.

\begin{theorem}\label{thm:two_servers_simplex_asymptotic}
For every integer $1 \leq m \leq k - 1$, the scheme $\cS_m$ satisfies $k \leq E_{\cS_m} < E_{\cS_f}$ and
\[ 0 \leq E_{\cS_m} - k \leq \frac {q^{m - k + 1}}{(q - 1)^2} + \frac {kq^{-m}}{q - 1}. \]
In particular, setting $m = \lceil k/2\rceil$ gives
\[ 0 \leq E_{\cS_m} - k \leq \left(\frac {q}{(q - 1)^2} + \frac {k}{q - 1}\right)q^{-\lfloor k/2\rfloor}. \]
Consequently, for each fixed $q$,
\[ E_{\cS_{\lceil k/2\rceil}} = k + O_q(kq^{-k/2}) = k + o(1)~\text{as }k \to \infty. \]
\end{theorem}

\begin{IEEEproof}
By Lemma~\ref{lem:two_servers_simplex_incidence}, $\sum_{r = 0}^{k - 1} \alpha_{m,r} = m$ and $0 < \alpha_{m,r} < 1$ for $0 \leq r < k$. Hence
\[ \sum_{r = m}^{k - 1} \alpha_{m,r} = m - \sum_{r = 0}^{m - 1} \alpha_{m,r} = \sum_{r = 0}^{m - 1} (1 - \alpha_{m,r}) > 0. \]
The expected number of queries needed to increase the rank from $r$ to $r + 1$ is $N_k/(N_k - N_r)$, which is strictly increasing in $r$. Using~\eqref{eq:all_costs} and Theorem~\ref{thm:two_servers_simplex_privacy_cost}, we obtain
\begin{align*}
E_{\cS_f} - E_{\cS_m} &= \sum_{r = m}^{k - 1} \alpha_{m,r} \frac {N_k}{N_k - N_r} - \sum_{r = 0}^{m - 1} (1 - \alpha_{m,r}) \frac {N_k}{N_k - N_r}\\
&\geq \left(\frac {N_k}{N_k - N_m} - \frac {N_k}{N_k - N_{m - 1}}\right)\sum_{r = m}^{k - 1} \alpha_{m,r} > 0.
\end{align*}

At rank $r$, the expected number of queries before the first query that increases the rank is
\[ \frac {N_k}{N_k - N_r} - 1 = \frac {N_r}{N_k - N_r} = \frac {q^r - 1}{q^k - q^r} \leq \frac {q^{r - k + 1}}{q - 1}, \]
where the inequality follows from $q^k - q^r \geq q^{k - 1}(q - 1)$ for $r < k$. Since $m + \sum_{r = 0}^{k - 1} (1 - \alpha_{m,r}) = k$, Theorem~\ref{thm:two_servers_simplex_privacy_cost} gives
\[ E_{\cS_m} - k = \sum_{r = 0}^{m - 1} \frac {N_r}{N_k - N_r} + \sum_{r = 0}^{k - 1} (1 - \alpha_{m,r}) \frac {N_r}{N_k - N_r} \geq 0. \]
The two sums give the expected numbers of queries that leave the rank unchanged at servers $1$ and $2$, respectively. For server $1$, summing the bound over $0 \leq r < m$ yields
\[ \sum_{r = 0}^{m - 1} \frac {N_r}{N_k - N_r} \leq \frac {q^{1 - k}}{q - 1} \sum_{r = 0}^{m - 1} q^r = \frac {q^{1 - k}(q^m - 1)}{(q - 1)^2} \leq \frac {q^{m - k + 1}}{(q - 1)^2}. \]

For server $2$, we also need an upper bound on $1 - \alpha_{m,r}$. Fix an $r$-dimensional subspace $V \leq \bbF_q^k$ with $0 \leq r < k$ and a vector $\bu \notin V$. Consider the linear maps from $\bbF_q^k$ to $\bbF_q$ that vanish on $V$ and map $\bu$ to $1$. Extend a basis of $V$ by $\bu$ and then to a basis of $\bbF_q^k$. The values of each map on the remaining $k - r - 1$ basis vectors can be chosen freely, so there are $q^{k - r - 1}$ such maps.

If $\bu \notin W + V$, the same argument with $W + V$ in place of $V$ shows that at least one of these maps vanishes on $W$. For each fixed map, its kernel $H$ has dimension $k - 1$ because the map sends $\bu$ to $1$. The map vanishes on $W$ exactly when $W \leq H$. Since $W$ is uniformly distributed over all $m$-dimensional subspaces of $\bbF_q^k$,
\[ \Pr (W \leq H) = \frac {\qbin {k - 1}{m}}{\qbin {k}{m}} = \frac {q^{k - m} - 1}{q^k - 1} \leq q^{-m}. \]
Applying the union bound over all $q^{k - r - 1}$ maps gives
\[ 1 - \alpha_{m,r} = \Pr (\bu \notin W + V) \leq q^{k - r - m - 1}. \]
It follows that
\begin{align*}
\sum_{r = 0}^{k - 1} (1 - \alpha_{m,r}) \frac {N_r}{N_k - N_r} &\leq \sum_{r = 0}^{k - 1} q^{k - r - m - 1} \frac {q^{r - k + 1}}{q - 1}\\
&= \frac {kq^{-m}}{q - 1}.
\end{align*}
Adding the bounds for the two servers gives the claimed upper bound on $E_{\cS_m} - k$. For $m = \lceil k/2\rceil$, we have $k - m = \lfloor k/2\rfloor$ and $q^{-m} \leq q^{-\lfloor k/2\rfloor}$, so the gap is $O_q(kq^{-k/2}) = o(1)$ for fixed $q$.
\end{IEEEproof}

For the binary simplex code in the last row of Table~\ref{tab:coding_gain}, we have $q = 2$ and $k = 50$. Taking $m = 25$ in Theorem~\ref{thm:two_servers_simplex_asymptotic} gives
\[ E_{\cS_{25}} \leq 50 + 52 \cdot 2^{-25} < 51. \]
By Theorem~\ref{thm:single_full} and~\eqref{eq:all_costs}, the minimum download cost under perfect privacy with one server is approximately $51.61$.

\begin{remark}\label{rem:two_servers_simplex_additional_queries}
By~\eqref{eq:ave_costs}, each information file of the simplex code has expected recovery time $k$. As shown in Section~\ref{sec:preliminaries}, the sampled indices form a prefix of a sequence of independent uniform draws, even when the user selects the servers adaptively. Since the user cannot stop before the desired file becomes recoverable, $k$ is a lower bound on the download cost for any number of servers, even without privacy. For each fixed $q$, Theorem~\ref{thm:two_servers_simplex_asymptotic} shows that $E_{\cS_{\lceil k/2\rceil}} - k = o(1)$ as $k \to \infty$. Thus, for the simplex code, the two-server scheme $\cS_{\lceil k/2\rceil}$ achieves an asymptotically optimal download cost under perfect privacy.

With one server, the minimum download cost under perfect privacy is $E_{\cS_f}$ by Theorem~\ref{thm:single_full}. Since $E_{\cS_1} \geq k$, Corollary~\ref{cor:two_servers_simplex_one_read} implies
\[ E_{\cS_f} - k \geq E_{\cS_f} - E_{\cS_1} = \sum_{j = 2}^{k} \frac {q - 1}{q^j - 1} \geq \frac {1}{q + 1}. \]
The last inequality follows by retaining only the term with $j = 2$. Hence, for fixed $q$, two servers are necessary and sufficient to achieve a download cost of $k + o(1)$ under perfect privacy for the simplex code.
\end{remark}

\section{Conclusion}\label{sec:conclusion}

We studied private retrieval by sequential random sampling from identical copies of a coded database. For a single server, perfect privacy requires full recovery. At positive leakage, the number of recoverable files gives a general lower bound on download cost. For systematic MDS and simplex codes, we computed the leakage at minimum cost and obtained achievable tradeoffs. For two information files, we determined the entire optimal boundary over sampling distributions with spanning support. Finite matrices approach this boundary, but none attains the minimum-cost endpoint.

For fixed $G$, the optimal download cost under perfect privacy converges to $E_{\max}[G]$ as $s \to \infty$. This limit equals the minimum cost without privacy exactly when all information files have the same expected recovery time. For systematic MDS codes, we determine the asymptotic number of servers required by our scheme at all code rates. For simplex codes over any fixed finite field, two servers are necessary and sufficient to achieve perfect privacy at cost $k + o(1)$.

Several questions remain open.
\begin{itemize}
\item \textbf{Single-server retrieval.} For $k \geq 3$, determine $L(G,E)$, $L(q,n,k,1,E)$, and $L(q,k,1,E)$. Even for systematic MDS and simplex codes, the converse and achievable bounds generally leave a gap.
\item \textbf{Multiple servers.} For a fixed $s \geq 2$, characterize $L(G,s,E)$ and the corresponding code-optimized boundaries when positive leakage is allowed. For perfect privacy, how many servers are necessary to achieve cost within $\varepsilon$ of $E_{\max}[G]$ for a given $G$ and $\varepsilon > 0$?
\item \textbf{Storage and server count.} For constant-rate MDS codes, is a linear number of servers necessary for perfect privacy at cost $k + o(1)$? The two-server simplex construction has exponential length for fixed $q$. Over a fixed finite field, can a family of codes of length polynomial in $k$ achieve perfect privacy with download cost $k + o(1)$ using a constant number of servers?
\item \textbf{Collusion.} In the partitioned uncoded model, several servers may share their observations~\cite{wang2026sequentialcolluding}. For replicated coded storage, how does the tradeoff change if every group of at most $t$ servers can pool its local transcripts?
\end{itemize}

\appendices

\section{Leakage Formulas for Single-Server Schemes}\label{app:single_server_leakage}
We compute the posterior entropy for a complete terminal transcript in each scheme. For MDS codes, the relevant information is the order in which systematic columns first appear. For simplex codes, we count the standard basis vectors that enter the span on the last read.

\subsection{Proof of Theorem~\ref{thm:randomized_mds_cost_leakage}}
\begin{IEEEproof}
The least-cost scheme uses $k$ reads on average. For each $1 \leq a < k$, the desired systematic column is the $a$-th distinct sampled column with probability $1/n$. Given that event and the chosen delay $b$, the mean number of further reads is $\sum_{j = 0}^{b - 1} n/(n - a - j) = n(H_{n - a} - H_{n - a - b})$. The sum is zero for $b = 0$. If the file first becomes recoverable at rank $k$, the scheme stops because $p_{k,0} = 1$. Averaging over $a$ and $b$ gives the cost in the theorem.

Fix a possible terminal transcript $R = \br$ of length $t$. Let $j_1,\ldots,j_m$ be its distinct column indices in order of first appearance. The last read is the first occurrence of index $j_m$. Let $\cJ \subseteq [m]$ record the positions of the systematic columns. If $X = x_{j_a}$ for some $a \in \cJ$, the desired file first becomes recoverable after $a$ distinct indices. Given this virtual sample prefix, the scheme terminates at its end with probability $p_{a,m - a}$. If the desired systematic column is absent from the list, the scheme terminates at its end exactly when $m = k$. The probability of the virtual prefix itself is $n^{-t}$ for every target. Thus the likelihoods are proportional to $p_{a,m - a}$ for $a \in \cJ$, with weight $1$ for each of the $k - |\cJ|$ absent indices when $m = k$ and weight $0$ otherwise.

The sum of these unnormalized weights is $W_{m,\cJ} = \sum_{a \in \cJ} p_{a,m - a} + (k - |\cJ|) \mathbf{1}_{\{m = k\}}$. For a terminal transcript with $W_{m,\cJ} > 0$, Bayes' rule gives posterior probability $p_{a,m - a}/W_{m,\cJ}$ to the index $j_a$ for each $a \in \cJ$. If $m = k$, each of the $k - |\cJ|$ targets whose systematic columns have not appeared has posterior probability $1/W_{m,\cJ}$. These targets first become recoverable at the $k$-th distinct column, so their stopping weight is $p_{k,0} = 1$. If $m < k$, their posterior probabilities are zero.

Including both types of targets, the conditional entropy is
\begin{align*}
H(X \mid R = \br) &= -\sum_{a \in \cJ} \frac {p_{a,m - a}}{W_{m,\cJ}} \log \left(\frac {p_{a,m - a}}{W_{m,\cJ}}\right) - \mathbf{1}_{\{m = k\}} \frac {k - |\cJ|}{W_{m,\cJ}} \log \left(\frac {1}{W_{m,\cJ}}\right)\\
&= \frac {\sum_{a \in \cJ} p_{a,m - a} + (k - |\cJ|) \mathbf{1}_{\{m = k\}}}{W_{m,\cJ}} \log W_{m,\cJ} - \frac {1}{W_{m,\cJ}}\sum_{a \in \cJ} p_{a,m - a} \log p_{a,m - a}\\
&= \log W_{m,\cJ} - \frac {1}{W_{m,\cJ}}\sum_{a \in \cJ} p_{a,m - a} \log p_{a,m - a}.
\end{align*}
When $m = k$, each absent index has weight $1$ and contributes $1 \log 1 = 0$ to the sum of weights times their logarithms. These indices still affect the entropy through $W_{m,\cJ}$. Thus the entropy depends only on $(m,\cJ)$ even though the posterior support depends on the actual column indices.

Let $A_{m,\cJ}$ be the event that the terminal transcript has this pattern. In a virtual infinite sampling sequence, each ordered list of $m$ distinct column indices occurs as the first such list with probability $1/(n)_m$. There are $(k)_{|\cJ|}(n - k)_{m - |\cJ|}$ such lists with systematic positions $\cJ$. For each list, averaging the termination probabilities over the desired files gives $W_{m,\cJ}/k$. In total, the probability of observing this pattern is
\[ \Pr (A_{m,\cJ}) = \frac {(k)_{|\cJ|}(n - k)_{m - |\cJ|}}{k(n)_m}W_{m,\cJ}. \]
Multiplying this probability by the conditional entropy and summing over $m$ and $\cJ$ yields
\[ H(X \mid R) = \sum_{m = 1}^{k} \sum_{\cJ \subseteq [m]} \frac {(k)_{|\cJ|}(n - k)_{m - |\cJ|}}{k(n)_m}\left(W_{m,\cJ} \log W_{m,\cJ} - \sum_{a \in \cJ} p_{a,m - a} \log p_{a,m - a}\right). \]
When $W_{m,\cJ} = 0$, every term in its defining sum is zero, yielding a zero contribution under the convention $0 \log 0 = 0$. Subtracting the expected conditional entropy from the prior entropy $\log k$ proves the leakage formula.
\end{IEEEproof}

\subsection{Proof of Lemma~\ref{lem:simplex_least_leakage}}
\begin{IEEEproof}
Extend the simplex draws to an infinite independent sequence. Let $t_i$ be the first time its span has dimension $i$, and let $U_i$ denote the span at that time. Set $t_0 = 0$ and $U_0 = \{0\}$. An invertible linear map preserves the uniform law on projective points. For each nested pair of dimensions $i - 1$ and $i$, extend a basis of the smaller space to one of the larger space and then to one of $\bbF_q^k$. Mapping the resulting basis for one pair to that for another gives an invertible map taking the first pair to the second. Hence $(U_{i - 1},U_i)$ is uniform among all such pairs.

Fix an arbitrary desired index. By permuting coordinates we may take $X = x_1$. Because the probability that a fixed nonzero vector belongs to $U_i$ is $(q^i - 1)/(q^k - 1)$, the target first enters the span at rank $i$ with probability
\[ \Pr (\be_1 \in U_i \setminus U_{i - 1}) = \frac {q^i - q^{i - 1}}{q^k - 1} = \frac {q^{i - 1}(q - 1)}{q^k - 1}. \]
The $i$-dimensional subspaces containing $\be_1$ correspond to the $(i - 1)$-dimensional subspaces of $\bbF_q^k/\operatorname{span} (\be_1)$, so there are $\qbin {k - 1}{i - 1}$ choices. Conditional on the target entering at rank $i$, $U_i$ is uniform among them. To see this, note that each such subspace has exactly $q^{i - 1}$ hyperplanes avoiding $\be_1$. Each is the kernel of a unique linear functional taking value $1$ at $\be_1$, and the values on the remaining $i - 1$ vectors of a basis extending $\be_1$ are arbitrary. Thus each possible $U_i$ occurs in the same number of admissible pairs.

To count $B_{i,r}$, first choose the $r - 1$ standard basis vectors other than $\be_1$ that belong to $U_i$. Their span together with $\be_1$ has dimension $r$. For any additional specified set of $j$ standard basis vectors, we count the $i$-dimensional subspaces containing all $r + j$ chosen vectors. For $r + j \leq i$, taking the quotient by their span gives a bijection with the $(i - r - j)$-dimensional subspaces of a space of dimension $k - r - j$. The count is therefore $\qbin {k - r - j}{i - r - j}$, which also gives zero when $r + j > i$. Inclusion--exclusion over the remaining $k - r$ standard basis vectors gives
\[ B_{i,r} = \binom {k - 1}{r - 1} \sum_{j = 0}^{k - r} (-1)^j \binom {k - r}{j} \qbin {k - r - j}{i - r - j}. \]
Thus, conditional on the target entering at rank $i$, the probability that $U_i$ contains exactly $r$ information-file directions is $B_{i,r}/\qbin {k - 1}{i - 1}$.

Fix such a space $U_i$ with exactly $r$ standard basis vectors. The previous space $U_{i - 1}$ is uniform over the hyperplanes of $U_i$ avoiding $\be_1$. Extend the $r$ standard basis vectors to a basis of $U_i$, with $\be_1$ first. Write $U_{i - 1}$ as the kernel of the linear functional on $U_i$ that takes value $1$ at $\be_1$ and vanishes on $U_{i - 1}$. Choose the $h - 1$ vectors among the other $r - 1$ standard basis vectors on which this functional vanishes. Choose a nonzero value for each of the remaining $r - h$ standard basis vectors. The values on the last $i - r$ basis vectors are arbitrary. The number of choices is
\[ \binom {r - 1}{h - 1}(q - 1)^{r - h}q^{i - r},~ 1 \leq h \leq r. \]
Dividing by $q^{i - 1}$ gives the conditional probability that $U_{i - 1}$ contains $h - 1$ standard basis vectors.

For a fixed terminal transcript, the least-cost scheme stops at its final rank increase exactly for those desired indices whose basis vectors lie in $U_i \setminus U_{i - 1}$. Every such index gives the same likelihood for the observed sequence. The posterior distribution is therefore uniform on the $r - h + 1$ newly recoverable indices, with entropy $\log (r - h + 1)$.

A coordinate permutation gives the same counts for every desired index. Averaging over the entry rank $i$, the number $r$ of basis vectors in $U_i$, and the number $h - 1$ in $U_{i - 1}$ gives
\[ H(X \mid R) = \sum_{i = 1}^{k} \sum_{r = 1}^{i} \sum_{h = 1}^{r} \frac {q^{i - 1}(q - 1)}{q^k - 1} \frac {B_{i,r}}{\qbin {k - 1}{i - 1}} \frac {\binom {r - 1}{h - 1}(q - 1)^{r - h}}{q^{r - 1}} \log (r - h + 1). \]
Combining the powers of $q$ and $q - 1$ and using $L_{\cS_\ell} = \log k - H(X \mid R)$ gives the leakage formula.
\end{IEEEproof}

\section{Proof of the Optimal Two-File Tradeoff}\label{app:two_file_symmetry}
We minimize a weighted sum of leakage and cost. The fixed-distribution result reduces the stopping rule to two continuation probabilities. After minimizing over them, we prove that the optimal sampling distribution is unique and symmetric. We then vary the weight to obtain every intermediate cost.

\begin{IEEEproof}[Proof of Theorem~\ref{thm:two_file_optimal_tradeoff}]
Fix $\lambda > 0$. We minimize $L + \lambda E$ over sampling distributions with spanning support and over single-server schemes. At any feasible cost up to $E_f(\bp)$, Lemma~\ref{lem:lower_bound_coding_n_2} gives an optimal first-read rule. Above $E_f(\bp)$, stopping at full recovery gives zero leakage at a smaller cost. Thus it suffices to optimize over $\bp$ and $r_1,r_2 \in [0,1]$.

Substituting the cost and leakage from Lemma~\ref{lem:lower_bound_coding_n_2} gives
\[ L + \lambda E = \lambda + \sum_{i = 1}^{2} \left[p_i + \frac {\lambda p_i(1 + r_i)}{2(1 - p_i)} - \frac {p_i}{2}f(r_i)\right] + \lambda \sum_{y \in \cY \setminus \{\be_1,\be_2\}} \frac {p_y}{1 - p_y}. \]
For each probability $0 \leq p < 1$, let $h_\lambda(p)$ denote the minimal contribution of a single target, defined as
\[ h_\lambda(p) = \min_{0 \leq r \leq 1} \left\{p + \frac {\lambda p(1 + r)}{2(1 - p)} - \frac {p}{2}f(r)\right\}. \]
For $p > 0$, the derivative of the expression in braces with respect to $r$ is $p(\lambda/(1 - p) - f'(r))/2$. The derivative $f'(r) = \log ((1 + r)/r)$ decreases from $+\infty$ to $1$ on $(0,1]$. The minimizing continuation probability is therefore
\[ r_\lambda(p) = \min \left\{1,~ \frac {1}{2^{\lambda/(1 - p)} - 1}\right\}. \]
When $p = 0$ we use the same formula, since the objective then does not depend on $r$. If $\lambda \leq 1 - p$, substitute $r = 1$. Otherwise, use $\log ((1 + r)/r) = \lambda/(1 - p)$ in the definition of $f$ to obtain
\[
h_\lambda(p) =
\begin{cases}
\dfrac {\lambda p}{1 - p}, & \lambda \leq 1 - p, \\
\noalign{\smallskip}
p + \dfrac {p}{2} \log \left(2^{\lambda/(1 - p)} - 1\right), & \lambda > 1 - p.
\end{cases}
\]

We verify strict convexity on $[0,1)$. In the interior of the first branch, $h_\lambda''(p) = 2\lambda/(1 - p)^3 > 0$. In the interior of the second branch, put $z = \lambda \ln 2/(1 - p)$ and $r = (e^z - 1)^{-1}$. Differentiation gives
\[ h_\lambda''(p) = \frac {\lambda(1 + r)}{(1 - p)^3}\left(1 - \frac {pzr}{2}\right) > 0. \]
Indeed, $zr = z/(e^z - 1) < 1$ for $z > 0$. At an interior junction $p = 1 - \lambda$, both formulas give $h_\lambda(p) = p$ and both one-sided derivatives equal $1/(1 - p)$. Thus the derivative is strictly increasing across the junction as well, which proves strict convexity.

After minimization over the continuation probabilities, the objective is
\[ \lambda + h_\lambda(p_1) + h_\lambda(p_2) + \lambda \sum_{y \in \cY \setminus \{\be_1,\be_2\}} \frac {p_y}{1 - p_y}. \]
This function is strictly convex on the probability simplex with its vertices removed. As any coordinate tends to one, its contribution tends to infinity. Hence a sublevel set containing the uniform distribution is compact, and the minimum exists. Strict convexity makes the minimizer unique. Exchanging the two target probabilities or permuting the remaining probabilities leaves the objective unchanged. Uniqueness therefore forces
\[ p_1 = p_2 = p_\lambda,~ p_y = \frac {1 - 2p_\lambda}{q - 1}~\text{for } y \in \cY \setminus \{\be_1,\be_2\}. \]
We claim that $p_\lambda > 0$. If $q = 2$ and $p_\lambda = 0$, only one point has positive probability, contradicting the support condition. If $q > 2$ and $p_\lambda = 0$, the distribution is uniform on the $q - 1$ other points. The user must wait for two different points under either target, so the cost is $2 + 1/(q - 2)$ and the leakage is zero. The uniform distribution on all $q + 1$ points also gives zero leakage under full recovery and has smaller cost $2 + 1/q$. This contradicts optimality for $\lambda > 0$.

Write $E_\lambda$ and $L_\lambda$ for the cost and leakage at this minimizer. Both are continuous for $\lambda > 0$. Indeed, on any compact interval $[a,b] \subset (0,\infty)$, comparison with uniform full recovery bounds the minimum by $b(2 + 1/q)$. The objective is at least $aE_\ell(\bp)$, which tends to infinity at each vertex. Thus all minimizers on this interval lie in a common compact set away from the vertices. If $\lambda_j \to \lambda$, any limit of a convergent subsequence of the minimizing distributions minimizes the limiting objective by continuity. Uniqueness forces every such limit to equal the minimizer for $\lambda$. The formula for $r_\lambda(p)$ is continuous as well, so the costs and leakages converge.

For $0 < \lambda \leq 1/2$, every feasible symmetric distribution has $\lambda/(1 - p) \leq 1$. The two minimizing continuation probabilities are then one. The objective reduces to $\lambda E_f(p)$, which is minimized by the uniform distribution. Hence $E_\lambda = 2 + 1/q$ throughout this interval. For large $\lambda$, compare the minimizer with the least-cost scheme at $p^*$ in Proposition~\ref{prop:two_file_endpoints}. Its leakage is $2p^*$, so
\[ L_\lambda + \lambda E_\lambda \leq 2p^* + \lambda E_*(q),~ 0 \leq E_\lambda - E_*(q) \leq \frac {2p^*}{\lambda}. \]
Thus $E_\lambda \to E_*(q)$ as $\lambda \to \infty$.

By continuity, every expected cost $E \in (E_*(q), 2 + 1/q]$ equals $E_\lambda$ for some finite $\lambda > 0$. For any other scheme with that same expected cost, optimality of the weighted objective guarantees
\[ L + \lambda E \geq L_\lambda + \lambda E_\lambda, \]
and therefore $L \geq L_\lambda$. Consequently, a symmetric distribution with equal continuation probabilities attains the optimal leakage at every such cost. Since $p_\lambda > 0$ and $r_\lambda(p_\lambda) > 0$, the least-cost scheme for this distribution has cost strictly below $E_\lambda$.

At the boundary cost $E = E_*(q)$, the strict convexity used in Proposition~\ref{prop:two_file_endpoints} forces the symmetric distribution with $p = p^*$. Lemma~\ref{lem:lower_bound_coding_n_2} then forces both continuation probabilities to be zero. This establishes the minimum-cost endpoint. Corollary~\ref{cor:two_file_equalization} provides the stated one-dimensional formula throughout the interval. Finally, for costs $E \geq 2 + 1/q$, the uniform full-recovery scheme followed by independent additional reads delivers zero leakage.
\end{IEEEproof}

\section{DNA PIR Schemes for General Generator Matrices}\label{app:perfect_private_multiple_servers_general}
We prove Theorem~\ref{thm:general_many_servers_optimal_cost}. First, perfect privacy forces the expected total number of queries to be the same for every desired index. We then construct a scheme whose cost approaches the resulting lower bound.

\begin{lemma}\label{lem:lower_bound_expectation_multiple_servers}
For every rank-$k$ matrix $G \in \bbF_q^{k \times n}$, any perfectly private scheme with $s \geq 1$ servers satisfies
\[ E_{\cS} \geq E_{\max}[G] = \max_{i \in [k]} \bbE[\tau_{\be_i}]. \]
\end{lemma}

\begin{IEEEproof}
Fix $X = x_i$. By the sampling model in Section~\ref{subsec:privacy}, we may couple the global responses to a prefix of an infinite sequence of independent uniform draws. No choice of servers changes this sampling law. The scheme can stop only after the sampled span contains $\be_i$. Therefore,
\[ \sum_{w = 1}^{s} \bbE[|R^w| \mid X = x_i] \geq \bbE[\tau_{\be_i}]. \]
Since $I(X;R^w) = 0$, each conditional expectation on the left equals $\bbE[|R^w|]$. Their sum is $E_{\cS}$ for every $i$. Maximizing the right-hand side over $i$ proves the bound.
\end{IEEEproof}

Fix integers $s \geq 2$ and $d \geq 1$. As in Construction~\ref{cons:perfect_private_multiple_servers_recovery_balanced}, each active preliminary server supplies $d$ reads. An active final server supplies reads until its own span has rank $k$. First consider the scheme without extra queries, conditional on $X = x_i$. Let $a_i(G)$ be the expected number of active preliminary servers. Let $p_i(G)$ be the probability that their responses fail to determine $x_i$. We use the maximum of each quantity over the desired indices.
\[
\begin{aligned}
a_i(G)&= \bbE\left[\min \left\{\left\lceil\frac {\tau_{\be_i}}{d}\right\rceil,s - 1\right\}\right],~ &a(G)&= \max_{i \in [k]} a_i(G),\\
p_i(G)&= \Pr (\tau_{\be_i} > (s - 1)d),~ &p(G)&= \max_{i \in [k]} p_i(G).
\end{aligned}
\]
These quantities also depend on $s$ and $d$. To raise the two values for index $i$ to their respective maxima, use the probabilities
\[
u_i(G) = \begin{cases}
\dfrac {a(G) - a_i(G)}{s - 1 - a_i(G)}, & a_i(G) < s - 1,\\
0, & a_i(G) = s - 1
\end{cases},~
v_i(G) = \begin{cases}
\dfrac {p(G) - p_i(G)}{1 - p_i(G)}, & p_i(G) < 1,\\
1, & p_i(G) = 1.
\end{cases}
\]
Both probabilities lie in $[0,1]$ because $a_i(G) \leq a(G) \leq s - 1$ and $p_i(G) \leq p(G) \leq 1$. The coin with probability $u_i(G)$ controls the remaining preliminary batches. A second coin with probability $v_i(G)$ controls activation of the final server.

\begin{construction}\label{cons:perfect_private_multiple_servers_general}
Given $X = x_i$, the user follows these steps.
\begin{enumerate}
\item Choose a uniform random permutation of the $s$ physical servers, independently of the desired index and all samples. Keep it private. The numbers $1,\ldots,s$ now refer to positions in this permutation.
\item Visit positions $1,\ldots,s - 1$ in order. Before querying position $w$, check whether the responses so far determine $x_i$. If they do not, take all $d$ reads at position $w$ and advance to the next position. Otherwise, toss one independent coin with success probability $u_i(G)$. On success, query each server in positions $w,\ldots,s - 1$ exactly $d$ times. On failure, skip all these positions. Either outcome ends the preliminary stage.
\item If $x_i$ remains unrecoverable, activate the server in position $s$. Otherwise activate it with probability $v_i(G)$ using an independent coin. If activated, query it until its own sampled columns span $\bbF_q^k$.
\end{enumerate}
\end{construction}

The common coin in the preliminary stage equalizes the expected number of active preliminary servers. A private permutation converts this equality into equal activation probabilities for each physical server. Example~\ref{ex:general_multiple_servers_balancing} illustrates both random decisions and the role of the permutation.

\begin{example}\label{ex:general_multiple_servers_balancing}
Let $q = 2$, $k = 2$, $n = 3$, $s = 3$, $d = 1$, and $G = [\be_1,\be_1,\be_2]$. Each sample gives file $1$ with probability $2/3$ and file $2$ with probability $1/3$. With two preliminary positions, $p_i(G)$ is the probability of missing file $i$ twice. The expected number $a_i(G)$ is one plus the probability of missing file $i$ on the first draw. Hence
\[ p_1(G) = \frac {1}{9},~ p_2(G) = \frac {4}{9},~ p(G) = \frac {4}{9},~ a_1(G) = \frac {4}{3},~ a_2(G) = \frac {5}{3},~ a(G) = \frac {5}{3}. \]
Thus
\[ u_1(G) = \frac {1}{2},~ u_2(G) = 0,~ v_1(G) = \frac {3}{8},~ v_2(G) = 0. \]
Refer to servers by position in the permutation. When $X = x_1$, the second server is active with probability $(2/3)(1/2) + 1/3 = 2/3$. When $X = x_2$, it is active exactly when the first read gives $x_1$, also with probability $2/3$. The table lists the preliminary responses conditional on the desired index. Its last column gives the probability of activating the final server given that index and those responses. The symbol $\emptyset$ denotes an inactive server.
\begin{center}
\renewcommand{\arraystretch}{1.15}
\begin{tabular}{@{}cccc@{}}
\hline
Desired index & Preliminary responses & Probability & Final activation probability\\
\hline
$1$ & $(x_1,\emptyset)$ & $1/3$ & $3/8$\\
$1$ & $(x_1,x_1)$ & $2/9$ & $3/8$\\
$1$ & $(x_1,x_2)$ & $1/9$ & $3/8$\\
$1$ & $(x_2,x_1)$ & $2/9$ & $3/8$\\
$1$ & $(x_2,x_2)$ & $1/9$ & $1$\\
\hline
$2$ & $(x_1,x_1)$ & $4/9$ & $1$\\
$2$ & $(x_1,x_2)$ & $2/9$ & $0$\\
$2$ & $(x_2,\emptyset)$ & $1/3$ & $0$\\
\hline
\end{tabular}
\end{center}
For $X = x_1$, the final activation probability is $(8/9)(3/8) + 1/9 = 4/9$. For $X = x_2$ it is again $4/9$. The two indices representing $x_1$ are conditionally uniform given that a read gives file $1$, and the scheme ignores their distinction. Retaining their identities therefore does not affect privacy. Full recovery requires at least one draw of each of $x_1$ and $x_2$. For $t \geq 1$, the first $t$ draws fail to give both files exactly when all $t$ draws give the same file. Thus
\[ E_{\mathrm{all}}[G] = 1 + \sum_{t = 1}^{\infty} \left(\left(\frac {2}{3}\right)^t + \left(\frac {1}{3}\right)^t\right) = \frac {7}{2},~ E_{\cS} = \frac {5}{3} + \frac {4}{9} \cdot \frac {7}{2} = \frac {29}{9}. \]
To see the effect of the permutation, keep the same $G$ and $d$ but take $s = 4$. Before the optional batches, the expected numbers of active preliminary servers are $a_1(G) = 1 + 1/3 + 1/9 = 13/9$ and $a_2(G) = 1 + 2/3 + 4/9 = 19/9$. Thus $u_1(G) = 3/7$ and $u_2(G) = 0$. For $X = x_1$ the second position is active if the first read misses file $1$ or if it recovers file $1$ and the extra batches are selected. Its activation probability is $1/3 + (2/3)(3/7) = 13/21$. For $X = x_2$ the probability is $2/3 = 14/21$. A server assigned permanently to this position could distinguish the two targets.
\end{example}

We now show that each physical server has the same distribution of complete local transcripts for every desired index.

\begin{theorem}\label{thm:perfect_private_multiple_servers_general}
For every rank-$k$ generator matrix $G$, Construction~\ref{cons:perfect_private_multiple_servers_general} is perfectly private and satisfies
\[ E_{\cS} = da(G) + p(G)E_{\mathrm{all}}[G] \leq E_{\max}[G] + d - 1 + p(G)E_{\mathrm{all}}[G]. \]
\end{theorem}

\begin{IEEEproof}
If the preliminary responses fail to recover the target, the scheme always activates the final server. Its full-recovery rule ensures zero-error recovery and a finite expected cost.

Fix $X = x_i$. Before the optional batches, the number of preliminary servers used is $\min \{\lceil\tau_{\be_i}/d\rceil,s - 1\}$ on the infinite sample sequence. Its mean is $a_i(G)$. If this number is $m < s - 1$, the common coin activates all $s - 1 - m$ remaining preliminary servers with probability $u_i(G)$. When $m = s - 1$, no positions remain. Taking expectations gives the mean number of active preliminary servers as
\[ a_i(G) + u_i(G)(s - 1 - a_i(G)) = a(G). \]
This identity remains valid even when $a_i(G) = s - 1$, because in that case $a(G) = s - 1$ and no additional batches are needed.

The user fails to recover $x_i$ in the preliminary stage exactly when the first $(s - 1)d$ virtual responses fail to determine it. On this event the user takes every preliminary batch. If recovery occurs earlier, additional batches cannot undo it. Thus failure has probability $p_i(G)$, and the final activation probability is
\[ p_i(G) + v_i(G)(1 - p_i(G)) = p(G). \]
If $p_i(G) = 1$, then $p(G) = 1$ and the final server is always active.

Fix a physical server $w$. The sampling law is the same at every server, and the choice of active positions depends only on the virtual draws, the desired index, and the two coins. It is independent of the private permutation. Hence, given $X = x_i$, server $w$ receives a preliminary batch with probability $a(G)/s$ and is active in the final position with probability $p(G)/s$. Otherwise its transcript is empty.

Both activation decisions precede the first draw from server $w$. In a preliminary position it supplies $d$ fresh uniform samples. In the final position it supplies fresh samples until full recovery from that server alone. Neither conditional response law depends on $i$, and the mixing probabilities are also independent of $i$. Thus $I(X;R^w) = 0$ for every physical server $w$.

The expected preliminary cost is $da(G)$, and the final server contributes $p(G)E_{\mathrm{all}}[G]$ in expectation. This gives the cost identity. For every $i \in [k]$,
\[ da_i(G) \leq d\bbE\left[\left\lceil\frac {\tau_{\be_i}}{d}\right\rceil\right] \leq \bbE[\tau_{\be_i}] + d - 1. \]
Taking the maximum over $i$ yields the stated upper bound.
\end{IEEEproof}

\begin{IEEEproof}[Proof of Theorem~\ref{thm:general_many_servers_optimal_cost}]
Use Construction~\ref{cons:perfect_private_multiple_servers_general} with $d = 1$. Lemma~\ref{lem:lower_bound_expectation_multiple_servers} and Theorem~\ref{thm:perfect_private_multiple_servers_general} give
\[ E_{\max}[G] \leq E_{\cS} \leq E_{\max}[G] + p(G)E_{\mathrm{all}}[G]. \]
For fixed $G$, $E_{\mathrm{all}}[G]$ is finite. Each of the $k$ tail probabilities $\Pr (\tau_{\be_i} > s - 1)$ tends to zero as $s \to \infty$. Their maximum $p(G)$ therefore tends to zero, which proves the claim.
\end{IEEEproof}

\section{Asymptotic Server Counts for Systematic MDS Codes}\label{app:systematic_mds_asymptotic_server_count}

We prove Theorem~\ref{thm:systematic_mds_asymptotic_server_count} by deriving matching asymptotic upper and lower bounds on the number of servers in each of the three rate regimes. For fixed redundancy, we also account for the expected number of additional reads needed to complete the last batch.

\begin{IEEEproof}[Proof of Theorem~\ref{thm:systematic_mds_asymptotic_server_count}]
Fix an integer $d \geq 1$. Recall that $c = n - k$ and $P_t = \Pr (\tau_{\be_1} > t)$. For $s \geq 2$ servers, let $t = (s - 1)d$ be the maximum number of preliminary reads. By Theorem~\ref{thm:systematic_mds_single_read_server_bound},
\[ \bigl(n(H_n - H_c) - k\bigr)P_t \leq E_{\cS} - k \leq d - 1 + n(H_n - H_c)P_t. \]
Thus a sufficient condition for $E_{\cS} \leq k + d - 1 + 1/n$ is
\[ n(H_n - H_c)P_t \leq \frac {1}{n}, \]
whereas a necessary condition is
\[ \bigl(n(H_n - H_c) - k\bigr)P_t \leq d - 1 + \frac {1}{n}. \]

We first derive a lower bound on $P_t$. Recall that $M_t$ denotes the number of distinct indices among the first $t$ reads. Conditional on $M_t = m$, the set of observed indices is uniform among all $m$-subsets of $[n]$. Hence the conditional probability that column $1$ has not appeared is $(n - m)/n$. Since file $x_1$ becomes recoverable as soon as column $1$ appears or $k$ distinct indices have appeared,
\begin{align*}
P_t &= \left(1 - \frac {1}{n}\right)^t - \sum_{m = k}^{n} \frac {n - m}{n}\Pr (M_t = m)\\
&\geq \left(1 - \frac {1}{n}\right)^t - \frac {c}{n}.
\end{align*}
We will also use the bound
\[ n(H_n - H_c) - k = \sum_{j = 0}^{k - 1} \frac {j}{n - j} \geq \frac {k(k - 1)}{2n}. \]

For the upper bounds in the high-rate and low-rate regimes, taking $r = c$ in Lemma~\ref{lem:systematic_mds_recovery_tail} gives
\[ P_t \leq \binom {n - 1}{c}\left(\frac {k - 1}{n}\right)^t. \]
Consequently, Theorem~\ref{thm:systematic_mds_single_read_server_bound} with $\varepsilon = 1/n$ yields
\[ s_{\min}(d) \leq 1 + \left\lceil\frac {\ln \binom {n - 1}{c} + \ln \bigl(n^2(H_n - H_c)\bigr)}{d\ln (n/(k - 1))}\right\rceil. \]
To estimate the binomial coefficient, we use the inequality $\binom {N}{j} \leq (eN/j)^j$ for integers $1 \leq j \leq N$, which follows from
\[ \binom {N}{j}\left(\frac {j}{N}\right)^j \leq \left(1 + \frac {j}{N}\right)^N \leq e^j. \]

We now consider the three rate regimes separately.

\emph{Case 1. The high-rate regime $c = o(k)$.}

Comparing the harmonic sum with the integral of $1/x$ gives
\[ \ln \left(\frac {n}{c + 1}\right) \leq H_n - H_c \leq \ln \left(\frac {n}{c + 1}\right) + \frac {1}{c + 1}. \]
Since $c = o(k)$, we have $n \sim k$ and $H_n - H_c \to \infty$. The necessary condition
\[ \bigl(n(H_n - H_c) - k\bigr)P_t \leq d - 1 + \frac {1}{n} \]
therefore implies $P_t \leq 1/n$ for all sufficiently large $n$. Combining this estimate with the lower bound on $P_t$, we obtain
\[ \left(1 - \frac {1}{n}\right)^t \leq \frac {c + 1}{n}. \]
Taking logarithms and using $t = (s - 1)d$ gives
\begin{align*}
s_{\min}(d) &\geq 1 + \frac {\ln (n/(c + 1))}{-d\ln (1 - 1/n)}\\
&= (1 + o(1))\frac {n}{d}\ln \left(\frac {n}{c + 1}\right).
\end{align*}

Suppose first that $c \to \infty$. Using the binomial coefficient bound established above, we have
\begin{align*}
\ln \binom {n - 1}{c} &\leq c \ln \left(\frac {n}{c}\right) + c\\
&= c \ln \left(\frac {n}{c + 1}\right) + c \ln \left(1 + \frac {1}{c}\right) + c\\
&\leq c \ln \left(\frac {n}{c + 1}\right) + c + 1.
\end{align*}
Moreover, since $H_n \leq 1 + \ln n$,
\[ \ln \bigl(n^2(H_n - H_c)\bigr) = O(\ln n). \]
Both $c$ and $n/(c + 1)$ tend to infinity, so
\[ \ln n = \ln (c + 1) + \ln \left(\frac {n}{c + 1}\right) = o\left(c \ln \left(\frac {n}{c + 1}\right)\right). \]
Using
\[ \ln \left(\frac {n}{k - 1}\right) = -\ln \left(1 - \frac {c + 1}{n}\right) \geq \frac {c + 1}{n}, \]
we obtain
\begin{align*}
s_{\min}(d) &\leq 1 + \left\lceil\frac {\ln \binom {n - 1}{c} + \ln \bigl(n^2(H_n - H_c)\bigr)}{d\ln (n/(k - 1))}\right\rceil\\
&\leq (1 + o(1))\frac {n}{d}\ln \left(\frac {n}{c + 1}\right).
\end{align*}
This matches the preceding lower bound. Since $1/(c + 1) \to 0$, the first assertion follows in this case for every fixed $d \geq 1$.

Suppose next that $c \geq 0$ is fixed and $d = 1$. We have
\begin{align*}
\ln \binom {n - 1}{c} &= c \ln n + O(1),\\
\ln \bigl(n^2(H_n - H_c)\bigr) &= 2\ln n + O(\ln \ln n),\\
\ln \left(\frac {n}{k - 1}\right) &= \frac {c + 1}{n} + O(n^{-2}).
\end{align*}
Substituting these estimates into the upper bound on $s_{\min}(1)$ gives
\[ s_{\min}(1) \leq \left(\frac {c + 2}{c + 1} + o(1)\right)n \ln n. \]

To obtain a matching lower bound, set
\[ t_0 = \left\lfloor\frac {c + 2}{c + 1}n \ln n\right\rfloor. \]
Consider any set of $c + 1$ column indices containing index $1$. The probability that none of these indices appears in the first $t_0$ reads is $(1 - (c + 1)/n)^{t_0}$. Conditional on this event, the reads are independent and uniform over the remaining $k - 1$ indices. By the union bound, the conditional probability that at least one of these remaining indices has not appeared is at most
\begin{align*}
(k - 1)\left(1 - \frac {1}{k - 1}\right)^{t_0} &\leq (k - 1)\exp \left(-\frac {t_0}{k - 1}\right)\\
&= O\bigl(n^{-1/(c + 1)}\bigr)\\
&= o(1).
\end{align*}

There are $\binom {n - 1}{c}$ possible sets of $c + 1$ missing indices containing index $1$. The events that these sets are exactly the missing indices are pairwise disjoint, and each implies that file $x_1$ remains unrecoverable. Summing their probabilities gives
\begin{align*}
P_{t_0} &\geq (1 - o(1))\binom {n - 1}{c}\left(1 - \frac {c + 1}{n}\right)^{t_0}\\
&= (1 + o(1))\frac {n^c}{c!}\exp \left(-\frac {(c + 1)t_0}{n}\right)\\
&= \frac {1 + o(1)}{c!n^2},
\end{align*}
where the second step uses $\binom {n - 1}{c} \sim n^c/c!$ and $\ln (1 - (c + 1)/n) = -(c + 1)/n + O(n^{-2})$. Since $n(H_n - H_c) - k \sim n \ln n$, it follows that
\[ n\bigl(n(H_n - H_c) - k\bigr)P_{t_0} \geq (1 + o(1))\frac {\ln n}{c!} \to \infty. \]
As $P_t$ is nonincreasing in $t$, the necessary condition $\bigl(n(H_n - H_c) - k\bigr)P_t \leq 1/n$ fails for every $t \leq t_0$ when $n$ is sufficiently large. Therefore,
\[ s_{\min}(1) \geq t_0 + 2 = \left(\frac {c + 2}{c + 1} + o(1)\right)n \ln n. \]
Together with the upper bound, this proves
\[ s_{\min}(1) \sim \frac {c + 2}{c + 1}n \ln \left(\frac {n}{c + 1}\right). \]

Finally, suppose that $c \geq 0$ is fixed and $d \geq 2$. In this case, we obtain a sharper upper bound by estimating the expected number of additional reads needed to complete the last batch. If $\tau_{\be_1}$ is a multiple of $d$, the desired file becomes recoverable at the end of a batch, so completing that batch requires no additional reads. Otherwise, at most $d - 1$ additional reads are needed.

For every $1 \leq j \leq k$, the first appearance of column $1$ on the $j$-th read implies $\tau_{\be_1} = j$, since fewer than $k$ distinct indices have appeared before that read. Hence
\[ \Pr (\tau_{\be_1} = j) \geq \frac {1}{n}\left(1 - \frac {1}{n}\right)^{j - 1}. \]
Summing over the multiples of $d$ that do not exceed $k$ gives
\begin{align*}
\sum_{j = 1}^{\lfloor k/d\rfloor} \Pr (\tau_{\be_1} = jd) &\geq \sum_{j = 1}^{\lfloor k/d\rfloor} \frac {1}{n}\left(1 - \frac {1}{n}\right)^{jd - 1}\\
&\geq \frac {\lfloor k/d\rfloor}{n}\left(1 - \frac {1}{n}\right)^{k - 1}\\
&= \frac {1}{ed} + o(1),
\end{align*}
where the last equality follows from $k/n \to 1$ and the assumption that $d$ is fixed. Consequently,
\begin{align*}
\bbE\left[d\left\lceil\frac {\tau_{\be_1}}{d}\right\rceil - \tau_{\be_1}\right] &\leq (d - 1)\left(1 - \sum_{j = 1}^{\lfloor k/d\rfloor} \Pr (\tau_{\be_1} = jd)\right)\\
&\leq d - 1 - \frac {d - 1}{ed} + o(1).
\end{align*}
By Theorem~\ref{thm:perfect_private_multiple_servers_recovery_balanced},
\begin{align*}
E_{\cS} &\leq \bbE\left[d\left\lceil\frac {\tau_{\be_1}}{d}\right\rceil\right] + n(H_n - H_c)P_t\\
&\leq k + d - 1 - \frac {d - 1}{ed} + n(H_n - H_c)P_t + o(1).
\end{align*}
Since $(d - 1)/(ed) > 0$, it suffices to choose $t$ such that $n(H_n - H_c)P_t = o(1)$.

Taking $r = 0$ in Lemma~\ref{lem:systematic_mds_recovery_tail} gives
\[ P_t \leq \left(1 - \frac {1}{n}\right)^t \leq \exp \left(-\frac {t}{n}\right). \]
Choose
\[ s = 1 + \left\lceil\frac {n}{d}\bigl(\ln n + 2\ln \ln n\bigr)\right\rceil. \]
Then $t \geq n(\ln n + 2\ln \ln n)$, so
\begin{align*}
n(H_n - H_c)P_t &\leq n(H_n - H_c)\exp \left(-\frac {t}{n}\right)\\
&\leq \frac {H_n - H_c}{(\ln n)^2}\\
&\leq \frac {1 + \ln n}{(\ln n)^2}\\
&= o(1).
\end{align*}
Thus the chosen number of servers satisfies the download cost constraint for all sufficiently large $n$. Since $c$ is fixed,
\[ s_{\min}(d) \leq (1 + o(1))\frac {n}{d}\ln n = (1 + o(1))\frac {n}{d}\ln \left(\frac {n}{c + 1}\right). \]
This matches the lower bound established at the beginning of Case~1.

Combining the results for fixed $c$ and for $c \to \infty$ gives
\[ s_{\min}(d) \sim \left(1 + \frac {\mathbf{1}_{\{d = 1\}}}{c + 1}\right)\frac {n}{d}\ln \left(\frac {n}{c + 1}\right). \]
The equivalence holds for every sequence with $c = o(k)$, since every subsequence contains a further subsequence along which $c$ is constant or tends to infinity.

\emph{Case 2. The constant-rate regime $k/n \to \rho \in (0,1)$.}

In this case, $c = \Theta(n)$ and $H_n - H_c = \Theta(1)$. Hence
\[ \ln \bigl(n^2(H_n - H_c)\bigr) = O(\ln n) \leq \frac {c}{4} \]
for all sufficiently large $n$. Applying Corollary~\ref{cor:systematic_mds_explicit_server_count} with $\varepsilon = 1/n$ gives
\begin{align*}
s_{\min}(d) &\leq 1 + \left\lceil\frac {n}{d}\left(\ln \left(\frac {n}{c}\right) + 2\sqrt{\frac {\ln \bigl(n^2(H_n - H_c)\bigr)}{c}}\right)\right\rceil\\
&= \frac {n}{d}\ln \left(\frac {n}{c}\right) + O\bigl(\sqrt{n \ln n}\bigr)\\
&= \left(\frac {-\ln (1 - \rho)}{\rho} + o(1)\right)\frac {k}{d}.
\end{align*}

For the lower bound, since
\[ n(H_n - H_c) - k \geq \frac {k(k - 1)}{2n} = \Theta(n) \]
and $d$ is fixed, the necessary condition $\bigl(n(H_n - H_c) - k\bigr)P_t \leq d - 1 + 1/n$ gives $P_t = O(1/n)$. It follows that
\[ \left(1 - \frac {1}{n}\right)^t \leq \frac {c}{n} + P_t = 1 - \rho + o(1). \]
Taking logarithms and using $t = (s - 1)d$, we obtain
\begin{align*}
s_{\min}(d) &\geq 1 + \frac {-\ln (1 - \rho + o(1))}{-d\ln (1 - 1/n)}\\
&= \left(\frac {-\ln (1 - \rho)}{\rho} + o(1)\right)\frac {k}{d}.
\end{align*}
Combining the upper and lower bounds proves the second assertion.

\emph{Case 3. The low-rate regime $k = o(n)$.}

Since
\[ k \leq n(H_n - H_c) = \sum_{j = 0}^{k - 1} \frac {n}{n - j} \leq \frac {nk}{n - k + 1}, \]
we have $n(H_n - H_c) \sim k$. Using $\binom {n - 1}{c} = \binom {n - 1}{k - 1}$ and the binomial coefficient bound established at the beginning of the proof, we obtain
\begin{align*}
\ln \binom {n - 1}{c} &\leq (k - 1)\left(\ln \left(\frac {n}{k - 1}\right) + 1\right),\\
\ln \bigl(n^2(H_n - H_c)\bigr) &= \ln \left(\frac {n}{k - 1}\right) + \ln \bigl((k - 1)n(H_n - H_c)\bigr)\\
&= \ln \left(\frac {n}{k - 1}\right) + O(\ln k).
\end{align*}
Substituting these estimates into the upper bound obtained by taking $r = c$ gives
\begin{align*}
s_{\min}(d) &\leq 1 + \left\lceil\frac {\ln \binom {n - 1}{c} + \ln \bigl(n^2(H_n - H_c)\bigr)}{d\ln (n/(k - 1))}\right\rceil\\
&\leq \frac {k}{d} + O\left(1 + \frac {k}{\ln (n/(k - 1))}\right)\\
&= (1 + o(1))\frac {k}{d},
\end{align*}
where the last equality follows from $\ln (n/(k - 1)) \to \infty$ and the assumption that $d$ is fixed.

For the lower bound, suppose $t < k$. Since fewer than $k$ distinct indices have appeared after $t$ reads, file $x_1$ is recoverable only if column $1$ has appeared. Thus
\[ P_t = \left(1 - \frac {1}{n}\right)^t \geq 1 - \frac {t}{n}. \]
On the event $\tau_{\be_1} > t$, the user makes all $t$ preliminary reads and then activates the final server, which supplies $n(H_n - H_c)$ additional reads on average. Since $n(H_n - H_c) \geq k$ and $d \leq t < k$, we obtain
\begin{align*}
E_{\cS} &\geq \bigl(t + n(H_n - H_c)\bigr)P_t\\
&\geq (k + t)\left(1 - \frac {t}{n}\right)\\
&= k + t\left(1 - \frac {k + t}{n}\right)\\
&\geq k + t\left(1 - \frac {2k}{n}\right)\\
&\geq k + d\left(1 - \frac {2k}{n}\right)
\end{align*}
for all sufficiently large $n$. Since $d$ is fixed and $k/n \to 0$, the last expression exceeds $k + d - 1 + 1/n$ for all sufficiently large $n$. This contradicts the download cost constraint. Hence $t \geq k$, which gives
\[ s_{\min}(d) \geq 1 + \left\lceil\frac {k}{d}\right\rceil. \]
Combining the upper and lower bounds yields $s_{\min}(d) \sim k/d$, completing the proof.
\end{IEEEproof}

\section*{Acknowledgments}
\noindent\textbf{AI statement.} ChatGPT and Gemini assisted with the language and readability of the conference manuscript. ChatGPT also helped generate the plotting code for the conference versions of Figures~\ref{fig:illustration}, \ref{fig:mds_n5_k3} and~\ref{fig:q2_3_5_7}. The authors independently verified the arguments and numerical results in the conference manuscript and reviewed and revised the generated text. ChatGPT assisted with revising the exposition and checking mathematical arguments and numerical examples in this version.

\bibliographystyle{IEEEtran}
\bibliography{ref}

\end{document}